# New Generalization of the Median Based Unit Rayleigh (Moment MBUR): Properties and Applications

Iman M. Attia *

imanattiathesis1972@gmail.com ,imanattia1972@gmail.com

**Department of Mathematical Statistics, Faculty of Graduate Studies for Statistical Research, Cairo University, Egypt*

**Abstract:** Weighted distribution is crucial in the field of applied statistics and distributional theory. It was first tackled with great contributions by Fisher, Rao and Cox. Following their imminent work, Dara developed the moment exponential distribution, Hasnain created exponentiated moment exponential. Building on these efforts, the author introduced the moment Median Based Unit Rayleigh (MBUR). What is new in this paper is that to the best of the author knowledge it is the first time to apply the moment distribution concept on a unit interval distribution and for the first time to use the general $r^{th}$ moment distribution, not restricting it to the length biased moment distribution. The author derived the PDF, CDF, Hazard rate function, and the raw moments for the new generalized moment MBUR distribution. Real data analysis was conducted to evaluate the difference between fitting the data achieved by the original distribution and the new one.

# Introduction

The theory of weighted distributions delivers a mathematical scaffold for modeling data samples recorded with unequal probabilities where these data are generated from stochastic processes. Firstly, hypothesized by Fisher [1] (1934) to test how methods of ascertainment impact frequency estimation, and subsequently formalized by Rao (1965) [2], weighted distributions adjust standard probability models using a non-negative weight function, w(x). When the weight function is proportional to the length or magnitude of the observed random variable, specifically $w(x) = x$ , the resulting model is known as a length-biased or moment distribution. Such models are vital in fields such as ecology, biomedicine, reliability analysis, econometrics, and life-testing, where larger or longer-lasting units have a higher probability of being sampled.

Rao elaborated a general class of weighted distribution with the pdf

$f^w(x) = \frac{w(x)f(x)}{W}$ where $W = E(X) = \int_{-\infty}^{+\infty} xf(x)\,dx$ . When $w(x) = x$ , the resulting distribution is called length-biased distribution with pdf , $f_L(x) = \frac{xf(x)}{\mu^*}$

Cox 1962 [3] was the first to interpret the length-biased distributions in the perspective of renewal theory and in the background of the unequal probability sampling. The weighted distribution had been revealed by many researchers like [4] , [5] , [6], [7] , [8], [9], [10] , [11], [12], [13], [14], [15], [16] ,[17].

Dara and Ahmad following the idea of Fisher and Rao as previously mentioned, proposed a new extension of exponential distribution calling it as (moment exponential distribution)

Building upon this framework, Dara and Ahmad (2012) [18] introduced the Moment Exponential (ME) distribution by assigning linear weights to the classical one-parameter exponential distribution. Dara and Ahmad (2012) established the fundamental structural properties of the ME model, including its raw moments, skewness, kurtosis, and moment-generating function, and demonstrated that it offers greater flexibility than the standard exponential distribution for modeling skewed lifetime data. However, because the ME distribution possesses a monotonically increasing hazard rate function, it remains limited when modeling complex failure data exhibiting non-monotonic (such as bathtub-shaped or unimodal) hazard behaviors

To trample upon these limitations and boost the shape flexibility of the baseline model, Hasnain (2013) [19] advised the Exponentiated Moment Exponential (EME) distribution. He proposed an additional positive shape parameter $\alpha > 0$ through exponentiation of the ME cumulative distribution function.

The addition of the shape parameter $\alpha$ drastically extends the applicability of the moment exponential family. This permits the EME distribution to adapt diverse skewness levels, tail behaviors, and varied hazard rate shapes. Consequently, the foundational works of Dara and Ahmad (2012) [18] and Hasnain (2013)[19] have inspired numerous subsequent generalizations in statistical literature, including the Generalized Exponentiated Moment Exponential (GEME) [20], Weibull-Moment Exponential [21], and Burr XII-Moment Exponential distributions [22], Marshall-Olkin length biased exponential distribution [23], solidifying the ME family as a adaptable tool for modern survival and reliability modeling to achieve non-monotonic hazard rates and greater tail flexibility.

While the baseline ME model (Dara & Ahmad, 2012)[18] and the Exponentiated ME (EME) model (Hasnain, 2013) [19] improved upon the classical exponential distribution, their hazard rate functions remain restricted primarily to monotonic shapes. To model complex empirical data exhibiting bathtub, upside-down bathtub (unimodal), or J-shaped failure rates, the following literature has inserted the ME distribution, $G(x)$, as a baseline inside broader continuous distribution generators [24]

Iqbal et al. (2014) [20] broadened Hasnain’s (2013) [19] two-parameter EME model by embedding a third shape parameter via dual exponentiation, ascertaining characterizations via conditional expectations and outperforming three-parameter Weibull and gamma models on lifetime datasets.

Exponentiated moment exponential distribution was further discussed by Ahmed et al. 2024, [25]. Moreover, the moment exponential was further illustrated by Akhter et al. 2022, [26] demonstrating the recurrence relationship between the moments of its order statistics. Additionally, Abbas et al. (2020) [27] applied the continuous Topp–Leone generator to the ME baseline, demonstrating superior goodness-of-fit for right-skewed reliability and engineering data,

The paper is structures as follows: In section 1, materials and methods, the author explains the mathematical derivation of the distribution and its statistical properties. In section 2, real data analysis and discussion, the author analyzed two datasets to compare fitting the data with MBUR distribution and with Moment MBUR distribution to evaluate the benefit of adding an extra parameter. Conclusion and future work, the author summarizes the results and suggests the upcoming work.

# Section 1: Materials and Methods

## Methodology and Derivation

The Median Based Unit Rayleigh (MBUR), discussed by Attia 2025 [28], has the following PDF, CDF, and quantile function

$$f_Y(y) = \frac{6}{\alpha^2} (y)^{\frac{2}{\alpha^2}-1} \left(1 - (y)^{\frac{1}{\alpha^2}}\right), \qquad 0 < y < 1 \;\; \& \; \alpha > 0$$

$$F_Y(y) = 3(y)^{\frac{2}{\alpha^2}} - 2(y)^{\frac{3}{\alpha^2}}$$

$$y = \left\{-.5\left(cos\left[\frac{cos^{-1}(1-2u)}{3}\right] - \sqrt{3}\, sin\left[\frac{cos^{-1}(1-2u)}{3}\right]\right) + .5\right\}^{\alpha^2}$$

$$E(y^r) = \frac{6}{(2 + r\alpha^2)(3 + r\alpha^2)}$$

The $r^{th}$ moment distribution has the following PDF: $f_r(x) = \frac{x^r f(x)}{E(x^r)}$

**Theorem 1**: The moment MBUR has the following PDF:

$$f_r(y) = \frac{y^r \frac{6}{\alpha^2}(y)^{\frac{2}{\alpha^2}-1}\left(1-(y)^{\frac{1}{\alpha^2}}\right)}{E(y^r)} \quad \text{where} \quad E(y^r) = \frac{6}{(2+r\alpha^2)(3+r\alpha^2)}$$

$$f_r(y) = \frac{(2 + r\alpha^2)(3 + r\alpha^2)\,(y)^{\frac{2}{\alpha^2}+r-1}\left(1 - (y)^{\frac{1}{\alpha^2}}\right)}{\alpha^2}$$

Let’s call $r = \theta$ so

$$f_{M_MBUR}(y) = \frac{(2 + \theta\alpha^2)(3 + \theta\alpha^2)\,(y)^{\frac{2}{\alpha^2}+\theta-1}\left(1 - (y)^{\frac{1}{\alpha^2}}\right)}{\alpha^2}, 0 < y < 1, \alpha > 0, \theta > 0$$

**Proof**: direct substitution of the PDF and the $r^{th}$ moment of the MBUR into the moment distribution equation gives the PDF.

**Theorem 2:** The CDF can be defined as

$$F_{M_MBUR}(y) = (3 + \theta\alpha^2)(y)^{\frac{2}{\alpha^2} + \theta} - (2 + \theta\alpha^2)(y)^{\frac{3}{\alpha^2} + \theta}$$

**Proof:**

$$F_{M_MBUR}(y) = \int_0^y f_{M_MBUR}(y)dy$$

$$F_{M_MBUR}(y) = \frac{(2 + \theta\alpha^2)(3 + \theta\alpha^2)}{\alpha^2} \int_0^y (y)^{\frac{2}{\alpha^2} + \theta - 1} \left(1 - (y)^{\frac{1}{\alpha^2}}\right) \quad dy$$

$$F_{M_MBUR}(y) = (2 + \theta\alpha^2)(3 + \theta\alpha^2) \left\{ \frac{(y)^{\frac{2}{\alpha^2} + \theta}}{(2 + \theta\alpha^2)} - \frac{(y)^{\frac{3}{\alpha^2} + \theta}}{(3 + \theta\alpha^2)} \right\}$$

$$F_{M_MBUR}(y) = (3 + \theta\alpha^2)(y)^{\frac{2}{\alpha^2} + \theta} - (2 + \theta\alpha^2)(y)^{\frac{3}{\alpha^2} + \theta}$$

## 1.1 The Quantile Function

It can be obtained by finding the root of the CDF numerically.

$$0 = (3 + \theta\alpha^2)(y)^{\frac{2}{\alpha^2} + \theta} - (2 + \theta\alpha^2)(y)^{\frac{3}{\alpha^2} + \theta} - F_{M_MBUR}(y)$$

## 1.2 The Hazard Function

$$hr = \frac{f_{M_MBUR}(y)}{1 - F_{M_MBUR}(y)}$$

$$hr = \frac{\dfrac{(2 + \theta\alpha^2)(3 + \theta\alpha^2) \, (y)^{\frac{2}{\alpha^2} + \theta - 1} \left(1 - (y)^{\frac{1}{\alpha^2}}\right)}{\alpha^2}}{1 - (3 + \theta\alpha^2)(y)^{\frac{2}{\alpha^2} + \theta} + (2 + \theta\alpha^2)(y)^{\frac{3}{\alpha^2} + \theta}}$$

## 1.3 The $k^{th}$ moment:

$$E(y^k) = \int_0^1 y^k \frac{(2 + \theta\alpha^2)(3 + \theta\alpha^2) \, (y)^{\frac{2}{\alpha^2} + \theta - 1} \left(1 - (y)^{\frac{1}{\alpha^2}}\right)}{\alpha^2} dy$$

$$E(y^k) = \frac{(2 + \theta\alpha^2)(3 + \theta\alpha^2)}{(2 + \theta\alpha^2 + \theta\alpha^2)(3 + \theta\alpha^2 + \theta\alpha^2)}$$

## 1.4 The mode

**Theorem 3:** the mode is $y = \left[\frac{2 + \theta\alpha^2 - \alpha^2}{3 + \theta\alpha^2 - \alpha^2}\right]^{\alpha^2}$

**Proof:**

$$f_{M_MBUR}(y) = \frac{(2+\theta\alpha^2)(3+\theta\alpha^2)\,(y)^{\frac{2}{\alpha^2}+\theta-1}\left(1-(y)^{\frac{1}{\alpha^2}}\right)}{\alpha^2}$$

$$\frac{d\, f_{M_MBUR}(y)}{dy} = c\left\{\left(\frac{2}{\alpha^2}+\theta-1\right)(y)^{\frac{2}{\alpha^2}+\theta-2} - \left(\frac{3}{\alpha^2}+\theta-1\right)(y)^{\frac{3}{\alpha^2}+\theta-2}\right\} = 0$$

where $c = \frac{(2+\theta\alpha^2)(3+\theta\alpha^2)}{\alpha^2}$ So $y = \left[\frac{2+\theta\alpha^2-\alpha^2}{3+\theta\alpha^2-\alpha^2}\right]^{\alpha^2}$

## 1.5 Renyi Entropy

It is a measure of uncertainty. Renyi defined this measure by

$$R_\varphi = \frac{1}{1-\varphi}\log\left(\int_0^1 \left[f_{M_MBUR}(y)\right]^\varphi dy\right)$$

$$\left[\frac{(2+\theta\alpha^2)(3+\theta\alpha^2)\,(y)^{\frac{2}{\alpha^2}+\theta-1}\left(1-(y)^{\frac{1}{\alpha^2}}\right)}{\alpha^2}\right]^\varphi = \frac{(2+\theta\alpha^2)^\varphi(3+\theta\alpha^2)^\varphi}{\alpha^{2\varphi}}\left[(y)^{\frac{2}{\alpha^2}+\theta-1}\left(1-(y)^{\frac{1}{\alpha^2}}\right)\right]^\varphi$$

$$= \frac{(2+\theta\alpha^2)^\varphi(3+\theta\alpha^2)^\varphi}{\alpha^{2\varphi}}\,(y)^{\frac{2\varphi}{\alpha^2}+\varphi\theta-\varphi}\left(1-(y)^{\frac{1}{\alpha^2}}\right)^\varphi$$

$$= \frac{(2+\theta\alpha^2)^\varphi(3+\theta\alpha^2)^\varphi}{\alpha^{2\varphi}}\,(y)^{\frac{2\varphi}{\alpha^2}+\varphi\theta-\varphi}\sum_{m=0}^{\infty}(-1)^m\binom{\varphi}{m}\,y^{\frac{m}{\alpha^2}}$$

$$\int_0^1 \frac{(2+\theta\alpha^2)^\varphi(3+\theta\alpha^2)^\varphi}{\alpha^{2\varphi}}\,(y)^{\frac{2\varphi}{\alpha^2}+\varphi\theta-\varphi}\sum_{m=0}^{\infty}(-1)^m\binom{\varphi}{m}\,(y)^{\frac{m}{\alpha^2}}\,dy$$

$$= \frac{(2+\theta\alpha^2)^\varphi(3+\theta\alpha^2)^\varphi}{\alpha^{2\varphi}}\sum_{m=0}^{\infty}(-1)^m\binom{\varphi}{m}\int_0^1 (y)^{\frac{2\varphi+\alpha^2\varphi\theta-\alpha^2\varphi+m}{\alpha^2}}\,dy$$

$$= (2+\theta\alpha^2)^\varphi(3+\theta\alpha^2)^\varphi\sum_{m=0}^{\infty}(-1)^m\binom{\varphi}{m}\,\frac{\alpha^{2(1-\varphi)}}{2\varphi+\alpha^2\varphi\theta-\alpha^2\varphi+m+\alpha^2}$$

$$R_\varphi = \frac{1}{1-\varphi}\log\left((2+\theta\alpha^2)^\varphi(3+\theta\alpha^2)^\varphi\,\frac{(W_m)\;\alpha^{2(1-\varphi)}}{2\varphi+\alpha^2\varphi\theta-\alpha^2\varphi+m+\alpha^2}\right)$$

where $W_m = \sum_{m=0}^{\infty}(-1)^m\binom{\varphi}{m}$

Figure (1) illustrates the PDF, CDF, and hazard function. The PDF can be upside down, decreasing, right skewed or left skewed. The hazard can attain bathtub and increasing shapes. More figures are shown at the end of the paper.

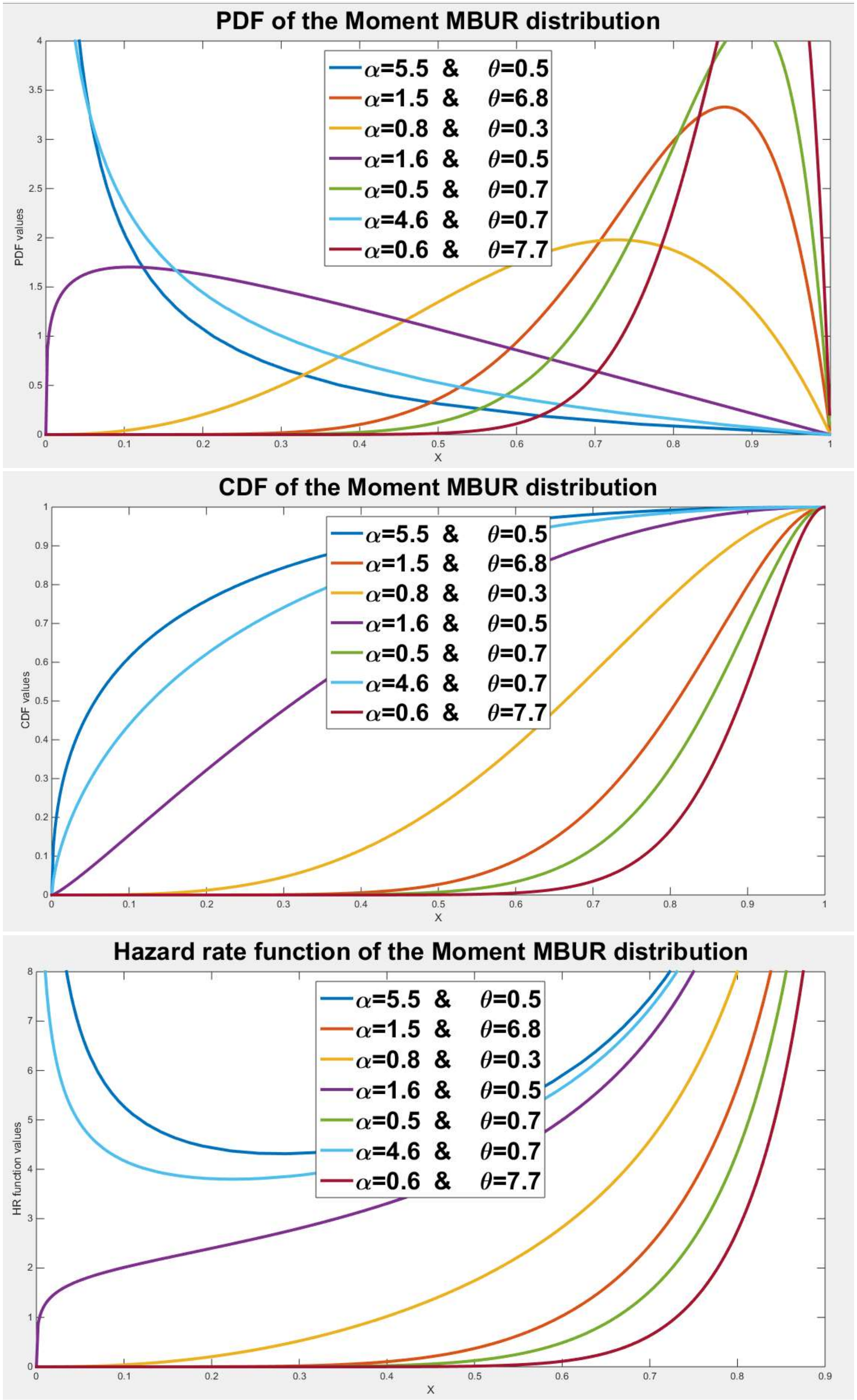

**Fig. 1 shows the PDF, CDF, and hazard of Moment MBUR distribution**

# Section 2: Real Data Analysis and Discussion

## First dataset: water quality dataset

### 2.1.1 descriptive statistics

The dataset is from the OECD, or Organization for Economic Co-operation and Development. It provides information on the economy, social events, education, health, labor, and the environment in the member countries. https://stats.oecd.org/index.aspx?DataSetCode=BLI . Water quality indicator: this is often presented as the percentage of people who report being satisfied with the quality of their water. This measurement is based on subjective perceptions of water safety and cleanliness. It is also presented as access to safe drinking water: the proportion of the population with access to safely managed drinking water services (water that is free from contamination) and available when needed. How to interpret the water quality index high level of satisfaction with water quality suggest that the population has reliable access to clean and safe drinking water, often reflecting well-maintained water infrastructure and strong regulatory standards for water safety. The real observations were divided by 100 to change them into ratios. The observations are: 92, 92, 79, 90, 62, 82, 87, 89, 93, 86, 97, 78, 91, 67, 81, 97, 80,77, 77, 87, 82, 83, 83, 85, 75, 91,85, 98, 82, 89, 81, 93, 76, 97, 96, 62, 82,88. Figure (2) shows the Box Plot of the data, the data are left skewed with one outlier at the lower left tail. The mean is 0.8453, the minimum is 0.6200, the maximum is 0.9800, the standard deviation is 0.0895, the skewness is -0.7358, the kurtosis is 3.5949, the $25^{th}$ quantile is 0.8, the median is 0.85 and the $75^{th}$ quantile is 0.91.

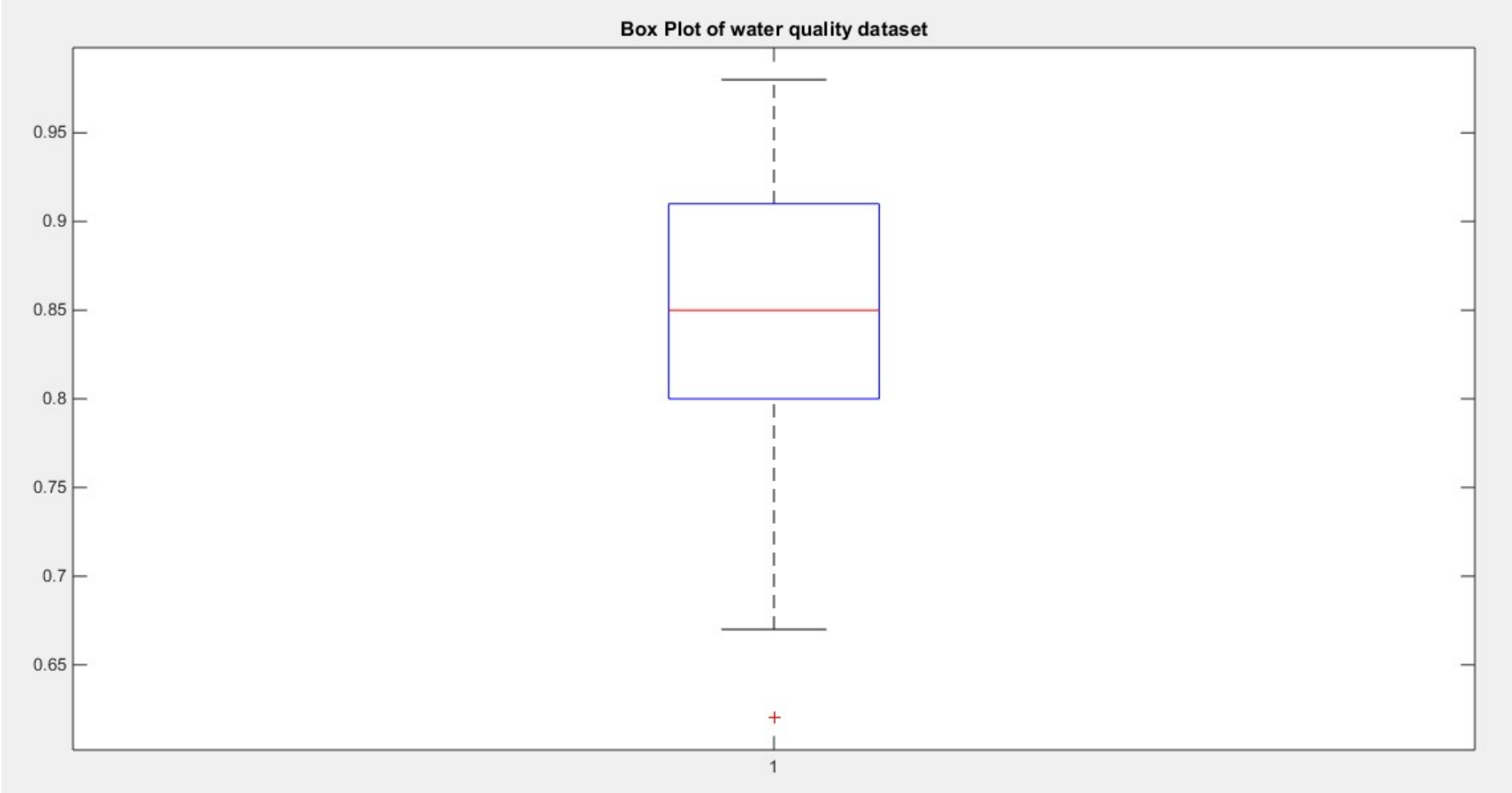

**Fig. 2 shows the Box plot of the water quality dataset.**

### 2.1.2 Distributional Analysis

Table (1): results of the MBUR and Moment MBUR for the water quality dataset

| | MBUR | Moment MBUR | |
|---|---|---|---|
| Theta | $\hat{\alpha} = 0.4575$<br>$SE = 0.0267$ | $\hat{\alpha} = 27.4268$<br>$SE = 5.3345$ | |
| | | $\hat{\theta} = 11.4941$<br>$SE = 0.3321$ | |
| Variance | $7.1423e - 4$ | 28.4567 | -0.9876 |
| | | -0.9876 | 0.1103 |
| AIC | -79.2480 | -77.4585 | |
| CAIC | -79.1369 | -77.1157 | |
| BIC | -77.6105 | -74.1833 | |
| HQIC | -78.6654 | -76.2932 | |
| LL | 40.6240 | 40.7293 | |
| K-S Value | 0.1064 | 0.1048 | |
| $H_0$ | Fail to reject | Fail to reject | |
| P-value | 0.7435 | 0.7589 | |
| Determ. | - | 2.1628 | |
| Correlation matrix | | 1 | -0.5575 |
| | | -0.5575 | 1 |

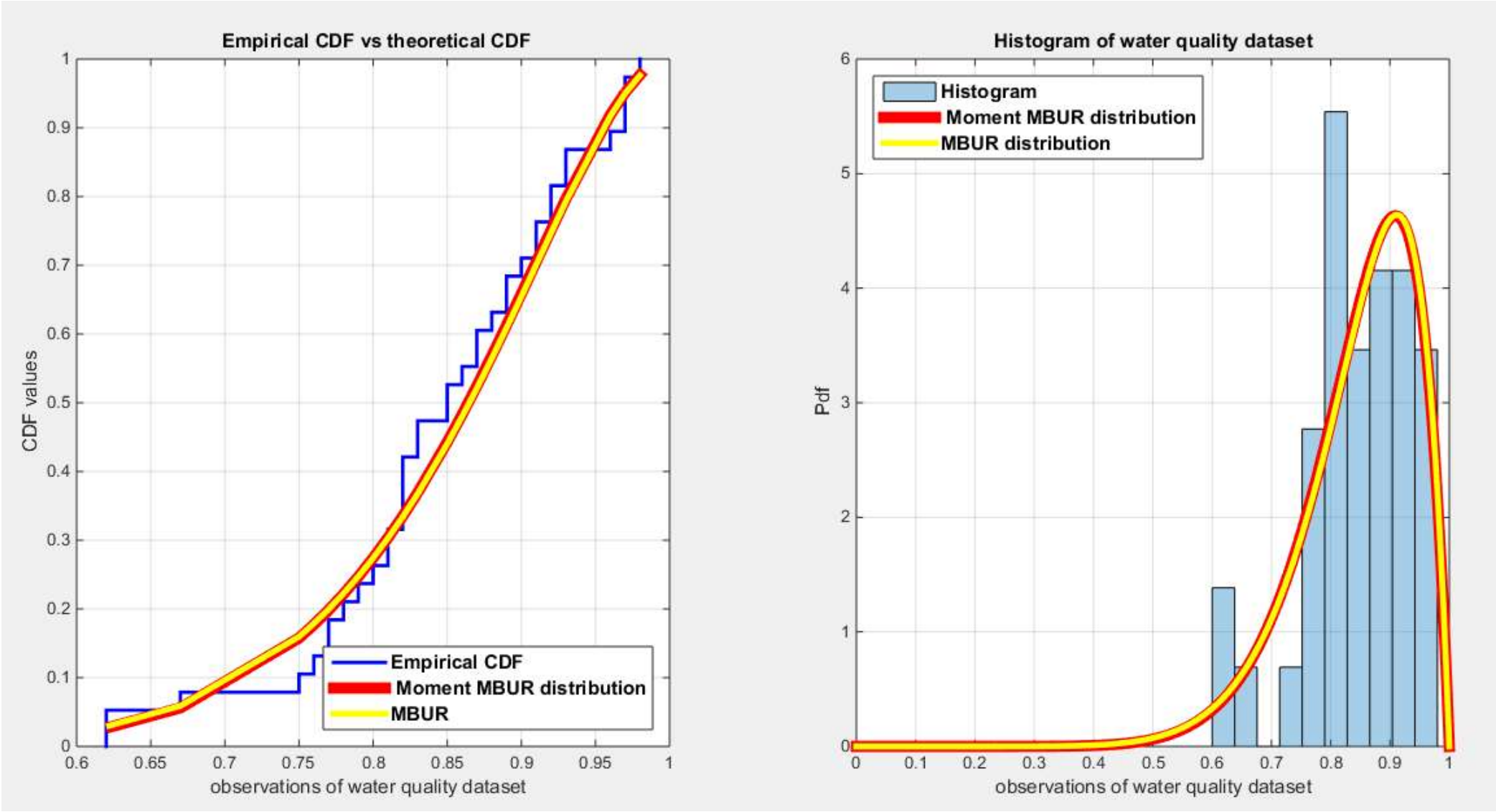

**Fig. 3 shows the fitted PDF and CDF of the water quality dataset.**

Table 1 shows that the MBUR and the Moment MBUR fit the data well. The Log Likelihood obtained from the fitting Moment MBUR is nearly equal to that obtained from the MBUR fitting the data. The AIC, CAIC, BIC, and HQIC gained from fitting the Moment MBUR are slightly less negative than those values gained from fitting the MBUR due to the penalty paid by the number of parameters. Moment MBUR have two parameters while the MBUR has only one parameter. Figure 3 shows the fitted CDFs and PDFs of both distributions the MBUR and the Moment BMUR. The curves of both distributions are identical. The fitted CDF perfectly aligned with the empirical CDF all through its course for both distributions.

## Second dataset: tensile strength dataset

### 2.2.1 Descriptive statistics

This dataset was previously discussed by [29] . It contains observations of 30 measurements of polyester fibers’ tensile strength, 0.023, 0.032, 0.054, 0.069, 0.081, 0.094, 0.105, 0.127, 0.148, 0.169, 0.188, 0.216, 0.255, 0.277, 0.311, 0.361, 0.376, 0.395, 0.432, 0.463, 0.481, 0.519, 0.529, 0.567, 0.642, 0.674, 0.752, 0.823, 0.887, 0.926. Figure () shows the box plot of the dataset. The mean is 0.3659, the minimum is 0.0230, the maximum is 0.9260, the standard deviation is 0.2685, the skewness is 0.5756, the kurtosis is 2.3137, the $25^{th}$ quantile is 0.1270, the median is 0.3360, and the $75^{th}$ quantile is 0.5290.

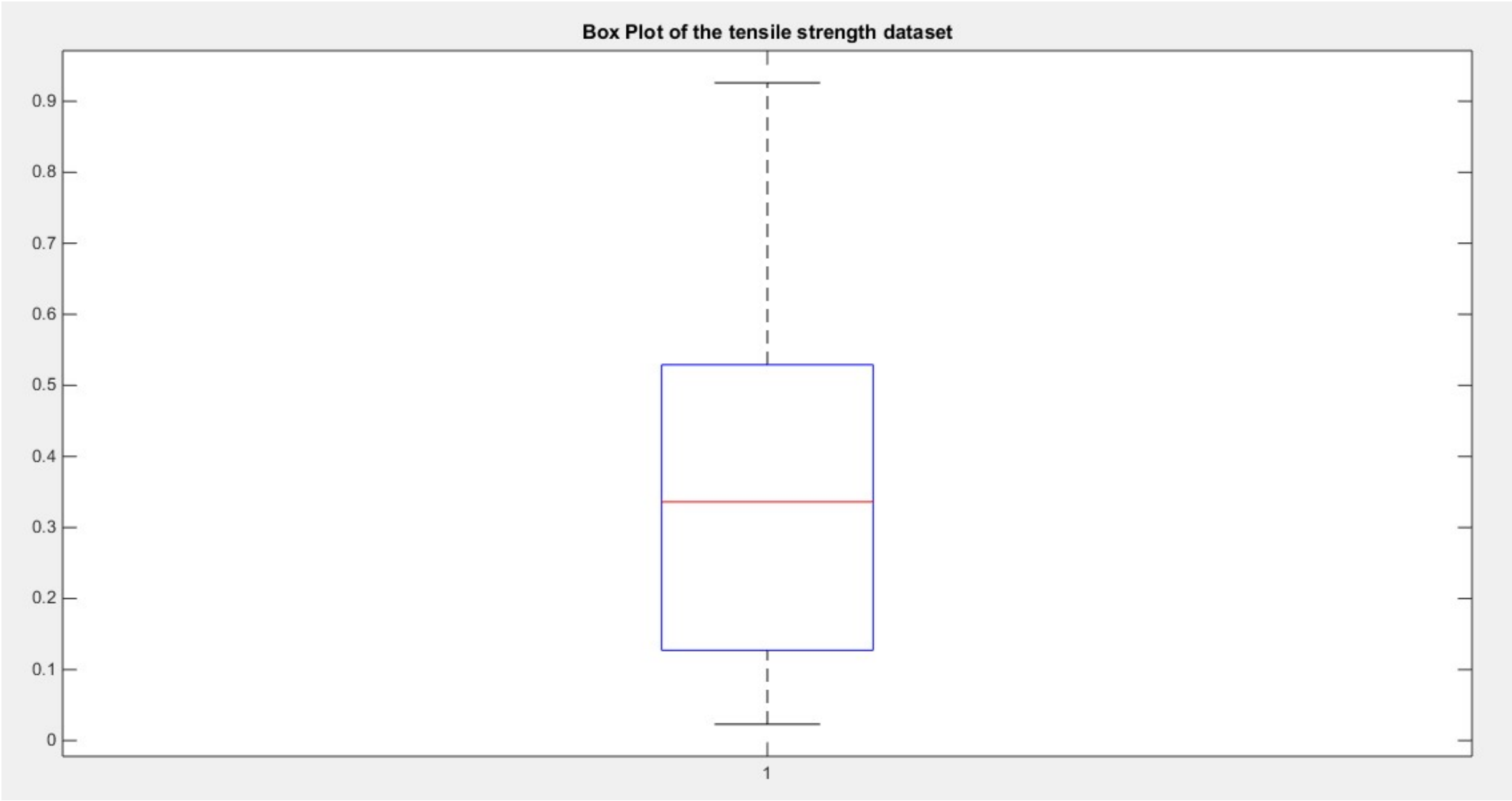

**Fig. shows the Box Plot of the polyester fibers’ tensile strength dataset**

### 2.2.2 Distributional Analysis

Table (2): results of the MBUR and Moment MBUR for the tensile strength dataset

| | MBUR | Moment MBUR | |
|---|---|---|---|
| Theta | $\hat{\alpha} = 1.2860$<br>$SE = 0.0848$ | $\hat{\alpha} = 348.8769$<br>$SE = 1.2812$ | |
| | | $\hat{\theta} = 1.4509$<br>$SE = 0.2023$ | |
| Variance | 0.0072 | 1.6416 | 0.1179 |
| | | 0.1179 | 0.0409 |
| AIC | -3.8496 | -1.8315 | |
| CAIC | -3.7068 | -1.3871 | |
| BIC | -2.4484 | 0.9709 | |
| HQIC | -3.4014 | -0.9350 | |
| LL | 2.9248 | 2.9158 | |
| K-S Value | 0.1064 | 0.1048 | |
| $H_0$ | Fail to reject | Fail to reject | |
| P-value | 0.9959 | 0.9954 | |
| Determ. | - | 0.0533 | |
| Correlation matrix | | 1 | 0.4546 |
| | | 0.4546 | 1 |

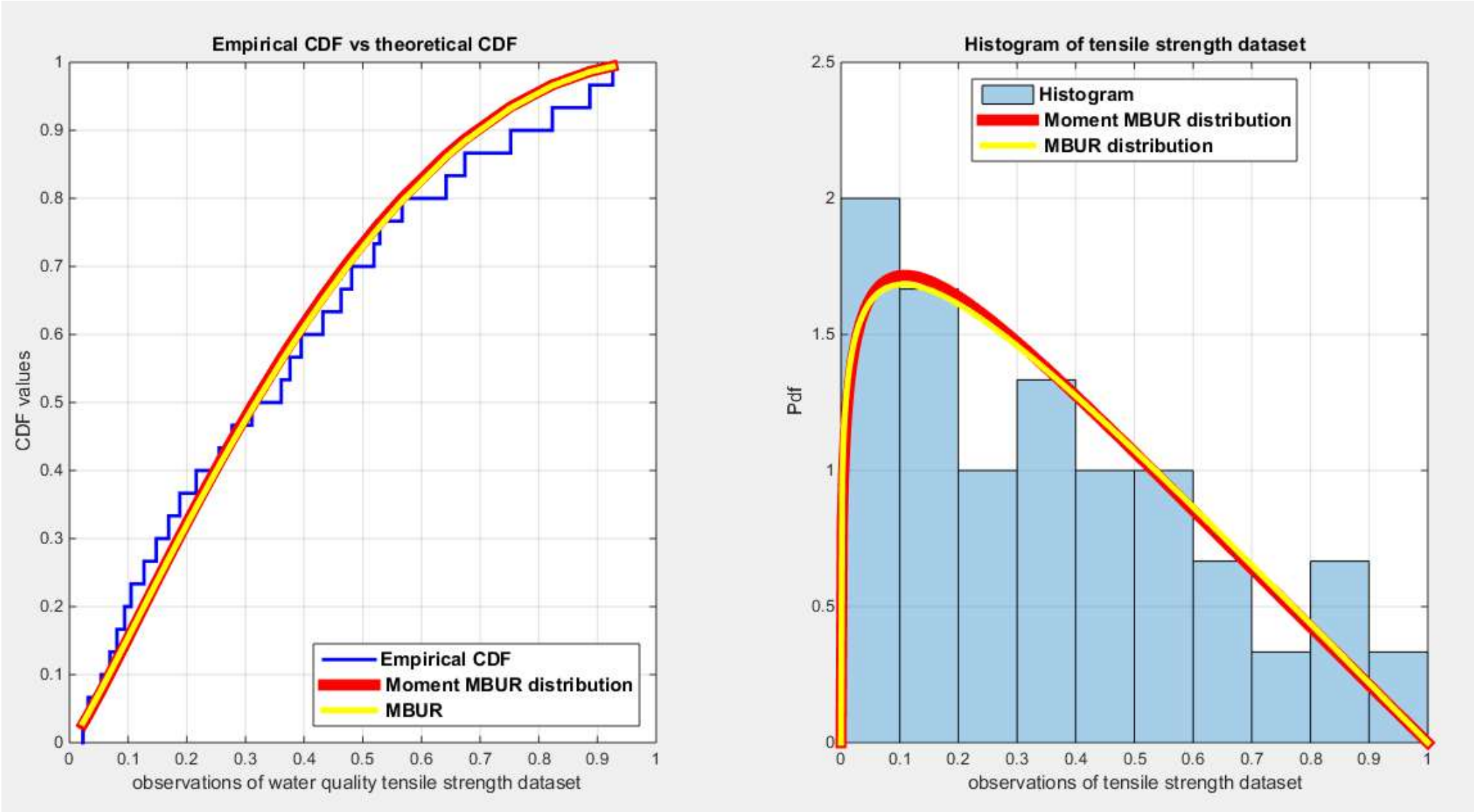

**Fig. 4 shows the fitted CDF and PDF for the tensile strength dataset.**

Table 2 shows that both distributions MBUR and Moment MBUR fitted the data well. The Log Likelihood are nearly identical. The AIC, CAIC, HQIC gained from fitting the Moment MBUR are less than that obtained from fitting the MBUR. The BIC gained from fitting the Moment MBUR is positive while that attained from fitting the MBUR is negative. This is attributed to the fact that MBUR has one parameter, while the Moment MBUR has two parameters. Figure 4 shows the fitted CDFs and PDFs for both distributions. They are the same. The fitted CDF perfectly aligned with the empirical CDF.

Both datasets show that the Moment MBUR fits the data as well as the MBUR. Moment MBUR yields a Log Likelihood value that is nearly equal to that obtained from fitting the MBUR, but the penalty paid by number the parameters gives less negative AIC, CAIC, BIC, and HQIC. It may be even positive as the positive BIC shown from fitting the Moment MBUR of the tensile strength dataset. The newly added parameter of the Moment MBUR did not enhance the distributional fitness of the data over the baseline distribution, MBUR. For other datasets, not shown in the paper, if the MBUR will not fit the data, the Moment MBUR will also not fit the data.

# Conclusion and Future Work

Although the aim of adding new parameters to the baseline distribution is to enhance its accommodation for different data shapes and tail behaviors, the Moment MBUR dis not add much values to the MBUR as regards this flexibility and adaptability to various data shapes. Exponentiation of the CDF of the MBUR , $[F(y)]^{\delta}$ , and utilizing it into the weighted distributional concept through the moment distribution will not give a well closed form of the expectation in the denominator. This denominator will be expressed using linear series expansion. So the PDF will not be expressed in a well closed form. The same problem will arise in the numerator when calculating the CDF. This is a limitation that can be overcome by using MBUR in some transmutation map procedures to host extra parameters in attempt to improve its data accommodation over the MBUR. The following integral cannot be solved analytically and it needs linear series expansion giving a non-closed form of the PDF.

$$\int_0^1 \delta [F(y)]^{\delta-1} f(y)\, y^r \, dy$$

**Declarations:**

**Ethics approval and consent to participate**

Not applicable.

**Consent for publication**

Not applicable

**Availability of data and material**

Not applicable. Data sharing not applicable to this article as no datasets were generated or analyzed during the current study.

**Competing interests**

The author declares no competing interests of any type.

**Funding**

No funding resource. No funding roles in the design of the study and collection, analysis, and interpretation of data and in writing the manuscript are declared

**Authors’ contribution**

AI (Attia Iman) carried the conceptualization by formulating the goals, aims of the research article, formal analysis by applying the statistical, mathematical and computational techniques to synthesize and analyze the hypothetical data, carried the methodology by creating the model, software programming and implementation, supervision, writing, drafting, editing, preparation, and creation of the presenting work.

**Acknowledgement**

Not applicable

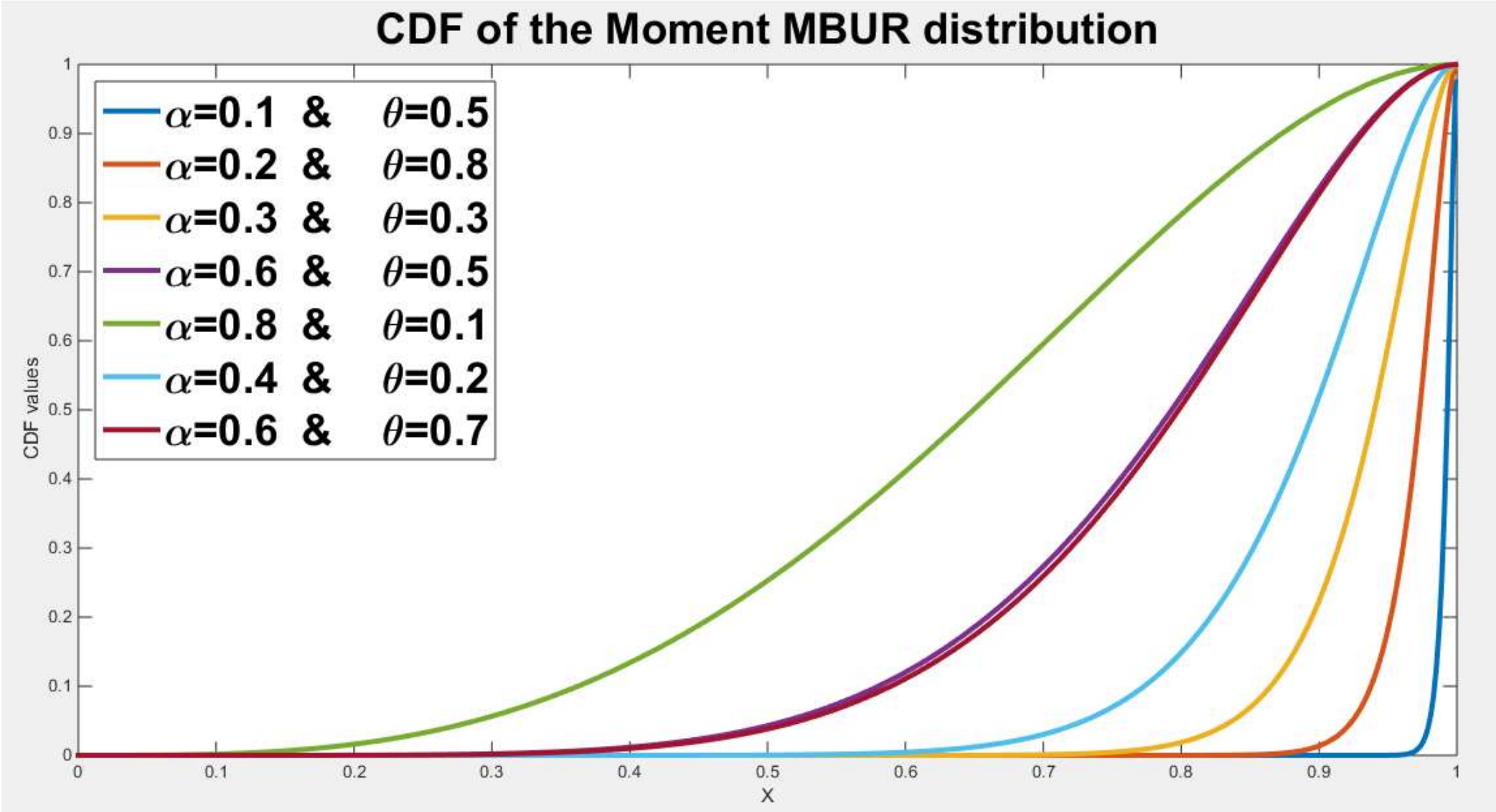

CDF of the Moment MBUR distribution
CDF values
X
α=0.1 & θ=0.5
α=0.2 & θ=0.8
α=0.3 & θ=0.3
α=0.6 & θ=0.5
α=0.8 & θ=0.1
α=0.4 & θ=0.2
α=0.6 & θ=0.7
0 0.1 0.2 0.3 0.4 0.5 0.6 0.7 0.8 0.9 1
0 0.1 0.2 0.3 0.4 0.5 0.6 0.7 0.8 0.9 1

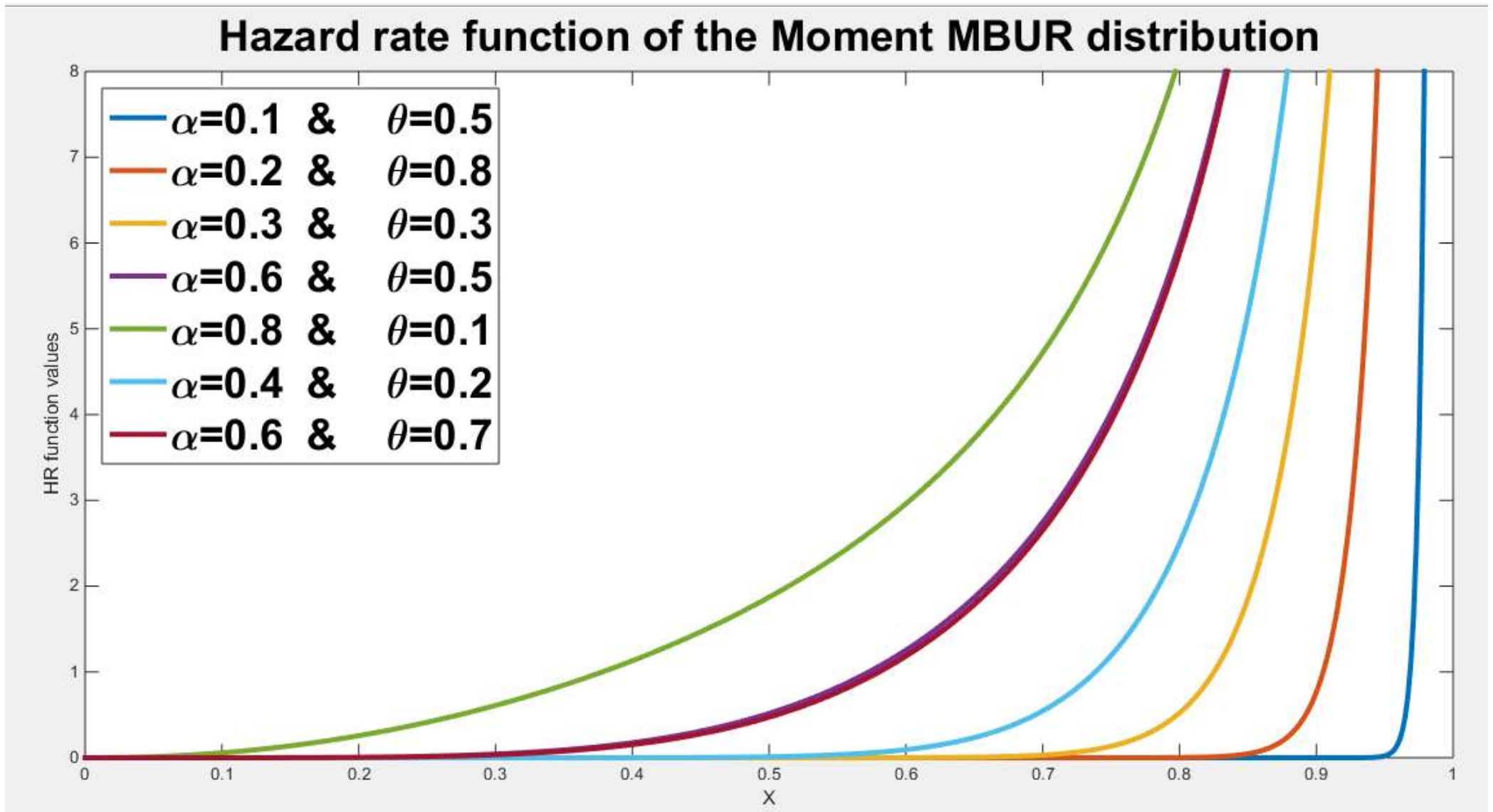

Hazard rate function of the Moment MBUR distribution
HR function values
X
α=0.1 & θ=0.5
α=0.2 & θ=0.8
α=0.3 & θ=0.3
α=0.6 & θ=0.5
α=0.8 & θ=0.1
α=0.4 & θ=0.2
α=0.6 & θ=0.7
0 1 2 3 4 5 6 7 8
0 0.1 0.2 0.3 0.4 0.5 0.6 0.7 0.8 0.9 1

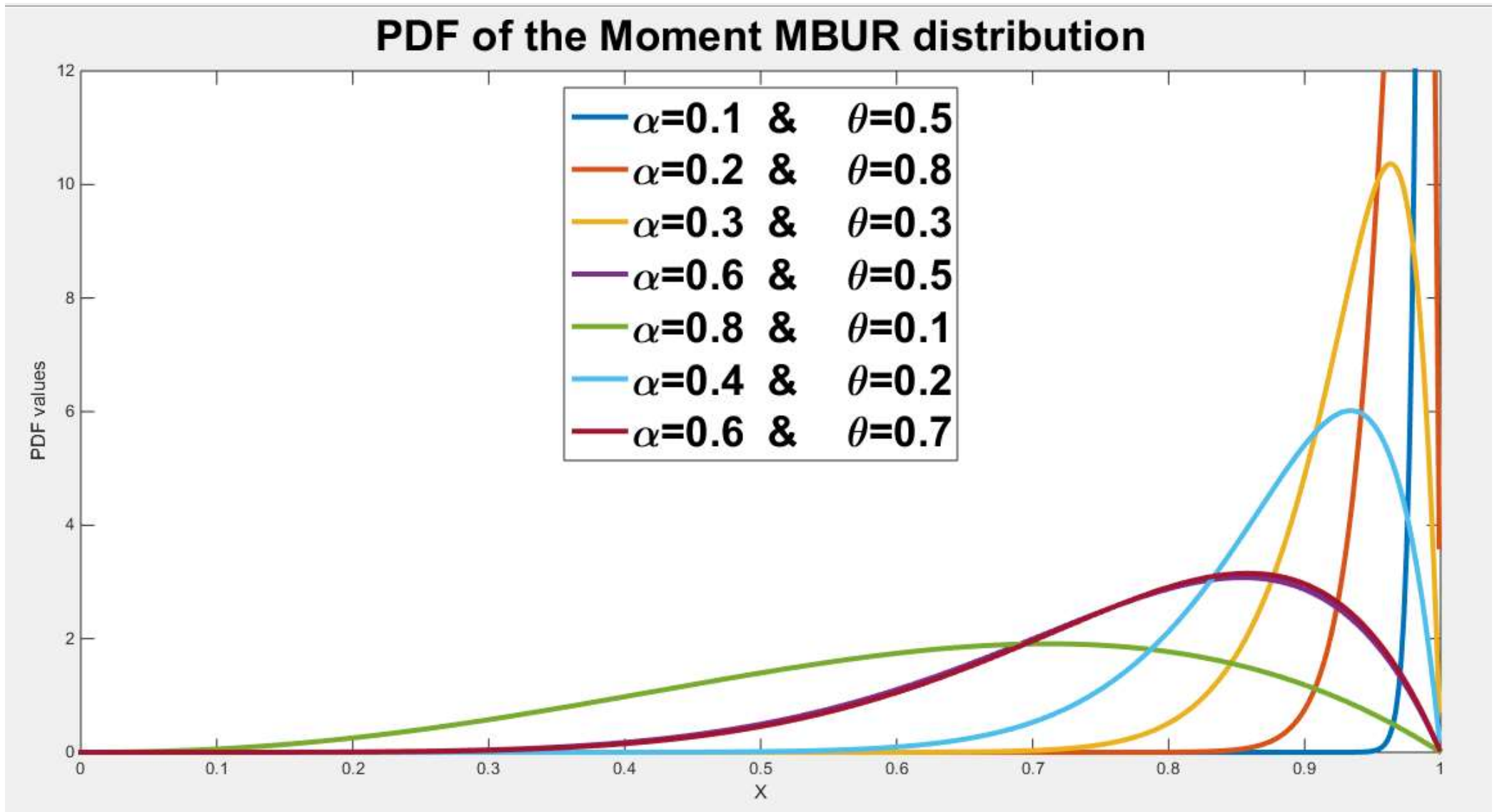

PDF of the Moment MBUR distribution
PDF values
X
α=0.1 & θ=0.5
α=0.2 & θ=0.8
α=0.3 & θ=0.3
α=0.6 & θ=0.5
α=0.8 & θ=0.1
α=0.4 & θ=0.2
α=0.6 & θ=0.7
0 2 4 6 8 10 12
0 0.1 0.2 0.3 0.4 0.5 0.6 0.7 0.8 0.9 1

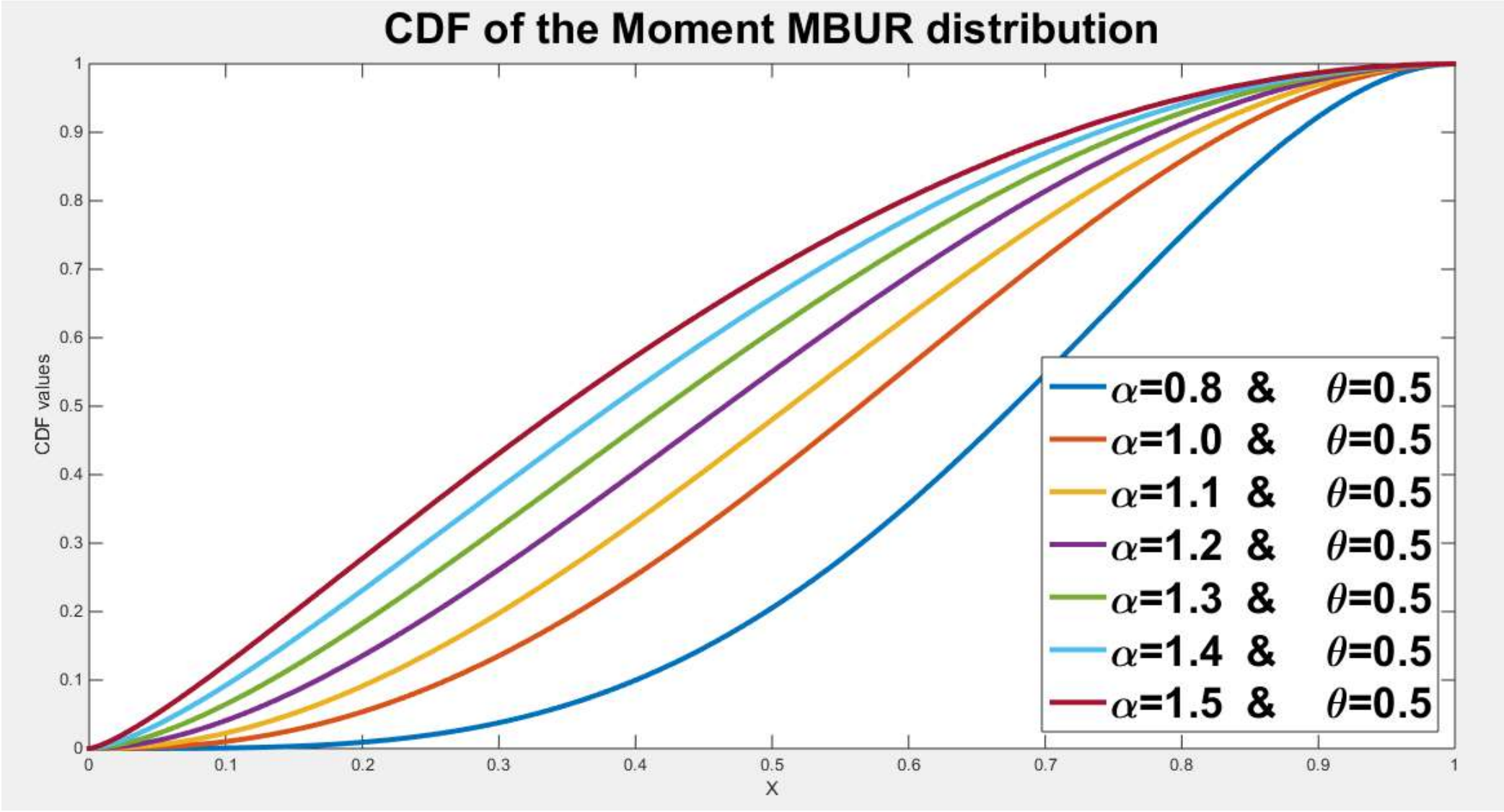

CDF of the Moment MBUR distribution
CDF values
X
α=0.8 & θ=0.5
α=1.0 & θ=0.5
α=1.1 & θ=0.5
α=1.2 & θ=0.5
α=1.3 & θ=0.5
α=1.4 & θ=0.5
α=1.5 & θ=0.5
0 0.1 0.2 0.3 0.4 0.5 0.6 0.7 0.8 0.9 1
0 0.1 0.2 0.3 0.4 0.5 0.6 0.7 0.8 0.9 1

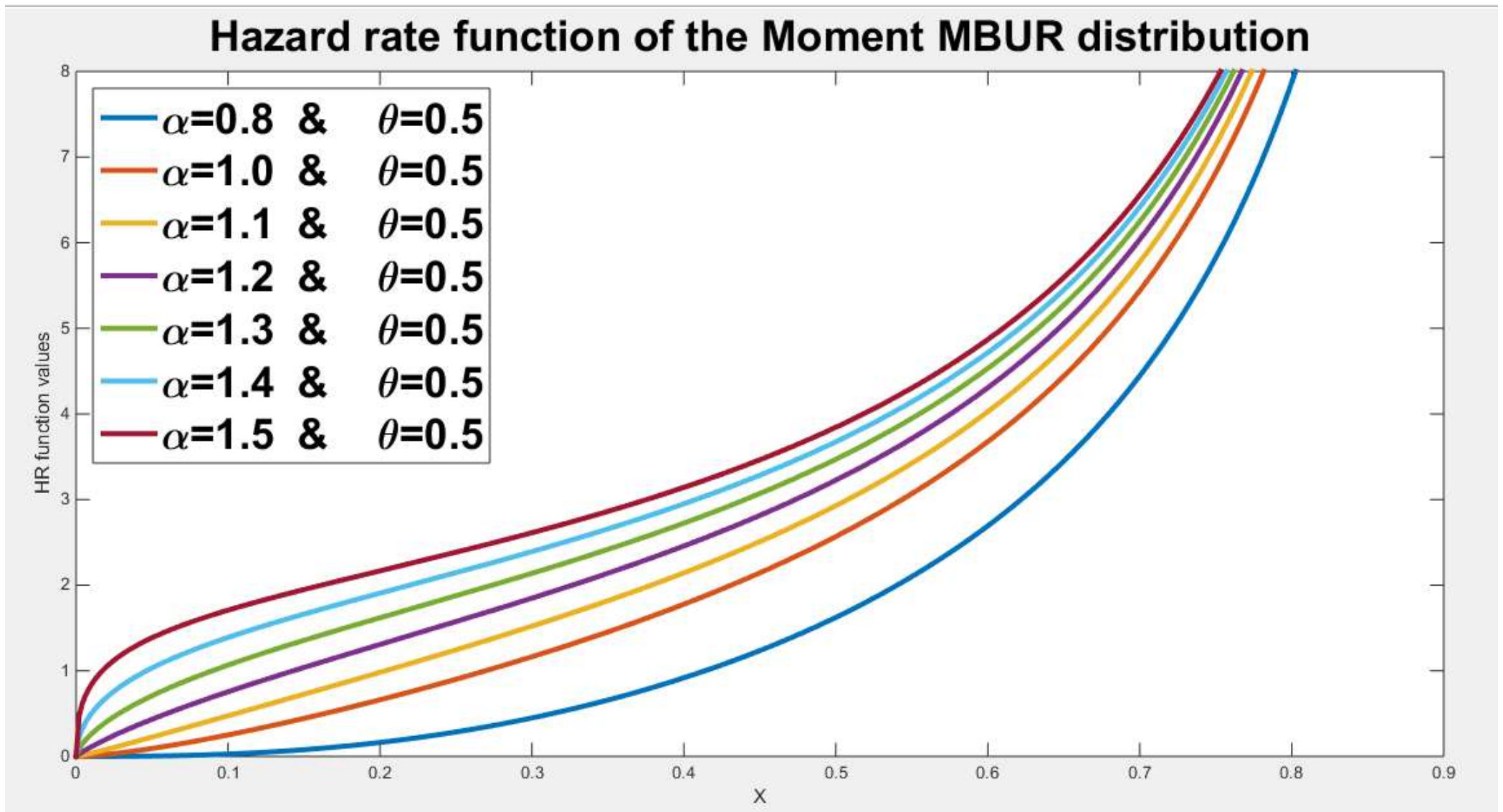

Hazard rate function of the Moment MBUR distribution
HR function values
X
α=0.8 & θ=0.5
α=1.0 & θ=0.5
α=1.1 & θ=0.5
α=1.2 & θ=0.5
α=1.3 & θ=0.5
α=1.4 & θ=0.5
α=1.5 & θ=0.5
0 1 2 3 4 5 6 7 8
0 0.1 0.2 0.3 0.4 0.5 0.6 0.7 0.8 0.9

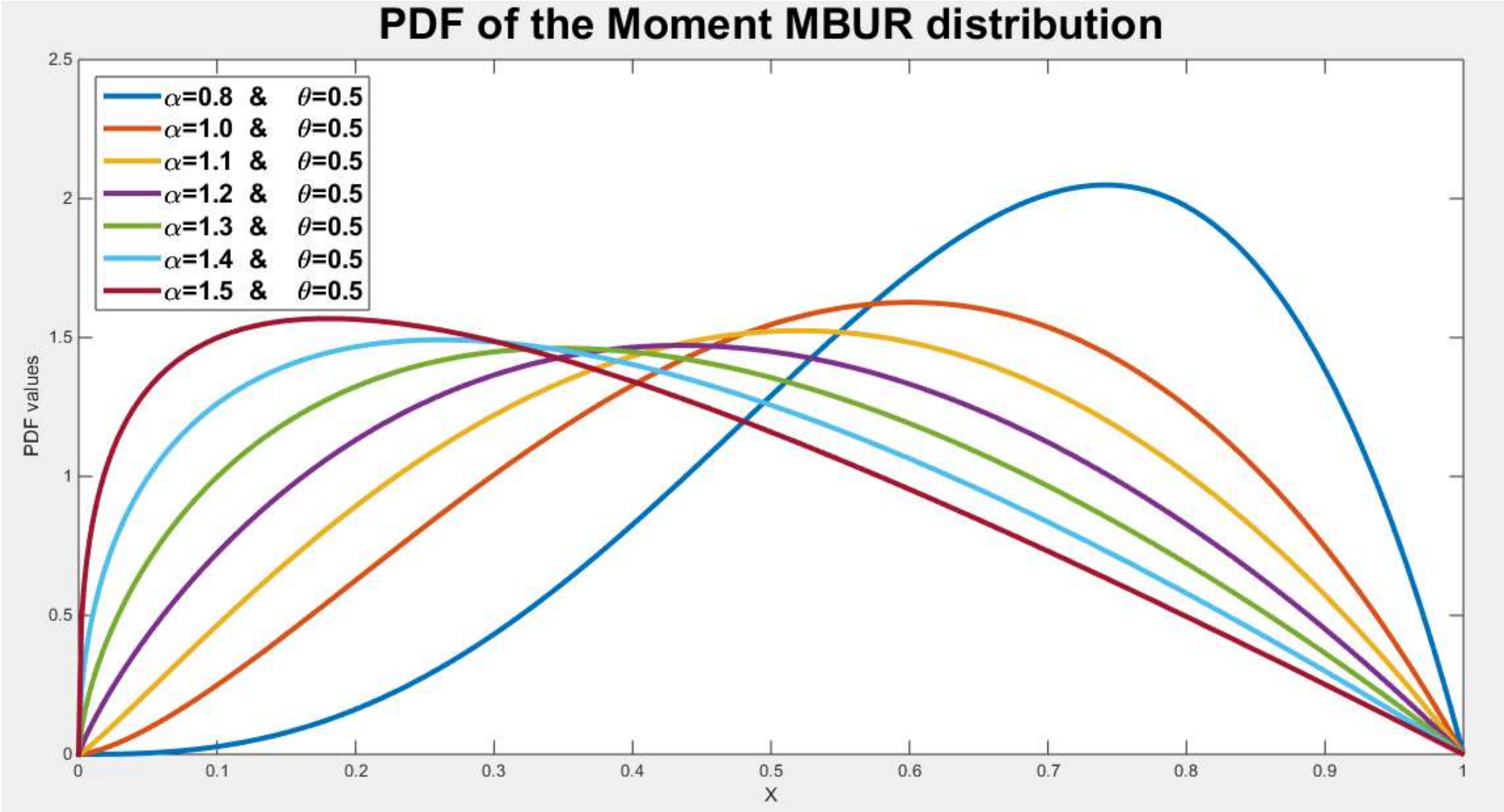

PDF of the Moment MBUR distribution
PDF values
X
α=0.8 & θ=0.5
α=1.0 & θ=0.5
α=1.1 & θ=0.5
α=1.2 & θ=0.5
α=1.3 & θ=0.5
α=1.4 & θ=0.5
α=1.5 & θ=0.5
0 0.5 1 1.5 2 2.5
0 0.1 0.2 0.3 0.4 0.5 0.6 0.7 0.8 0.9 1

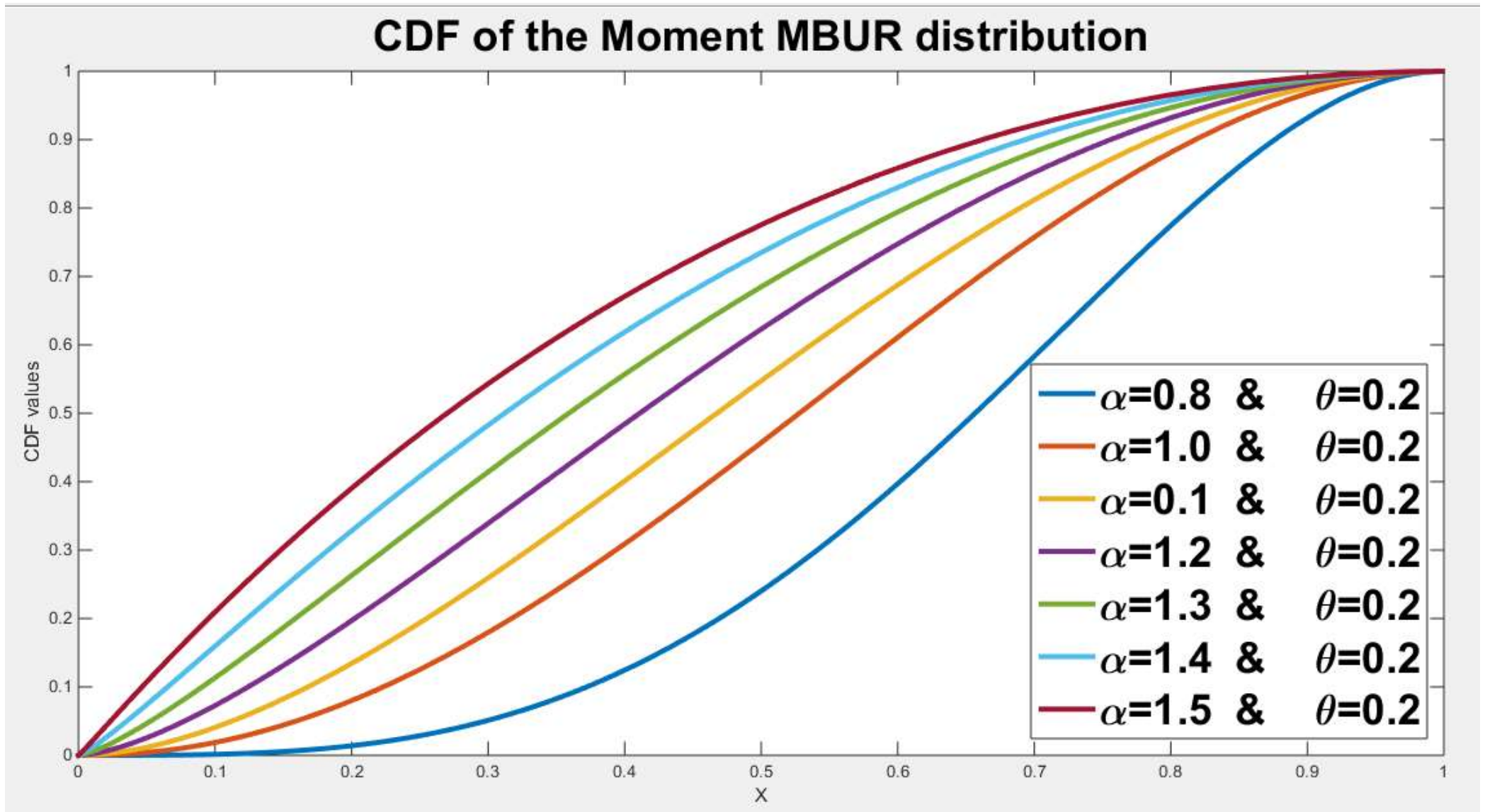

CDF of the Moment MBUR distribution
CDF values
X
α=0.8 & θ=0.2
α=1.0 & θ=0.2
α=0.1 & θ=0.2
α=1.2 & θ=0.2
α=1.3 & θ=0.2
α=1.4 & θ=0.2
α=1.5 & θ=0.2

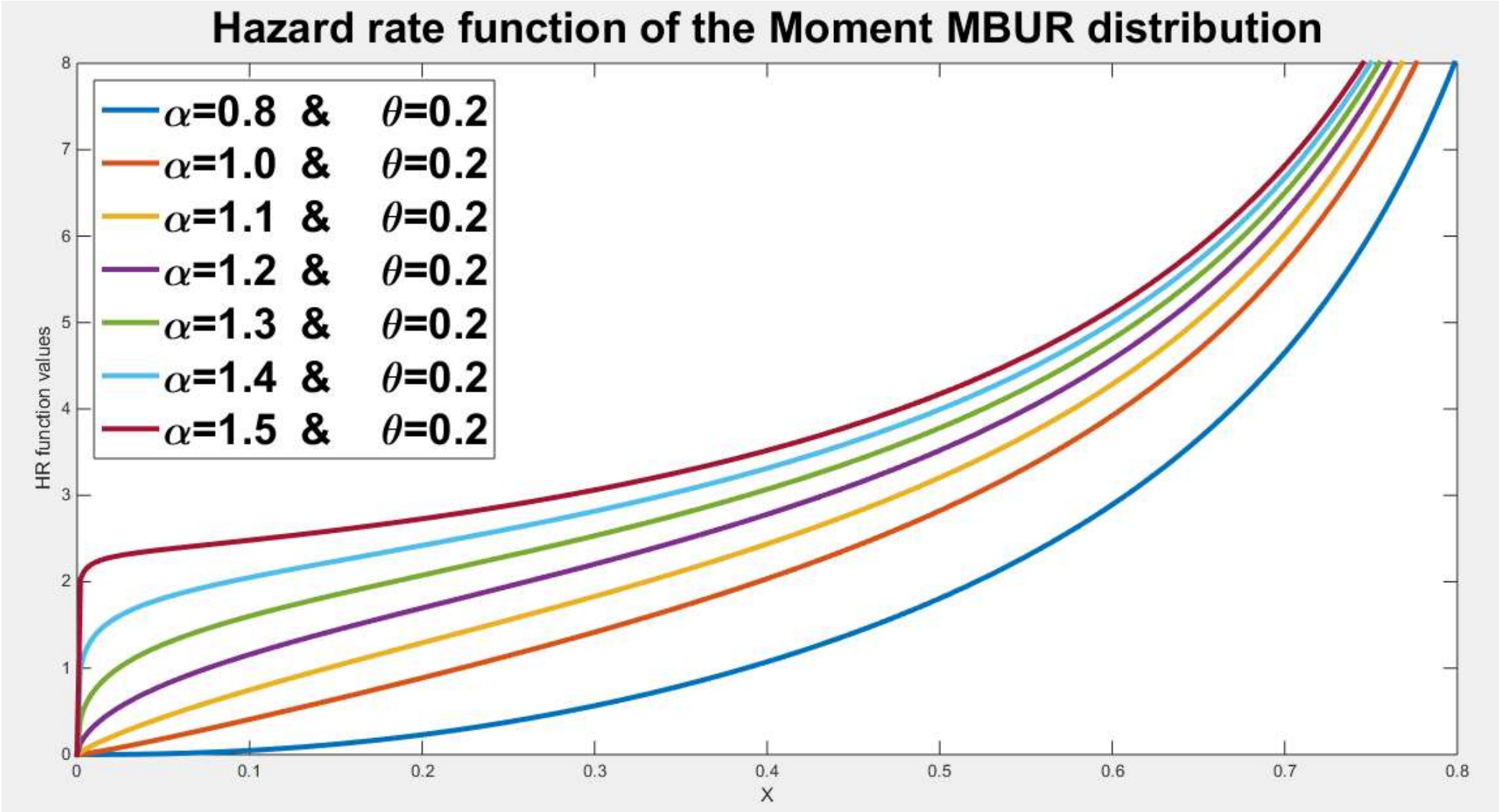

Hazard rate function of the Moment MBUR distribution
HR function values
X
α=0.8 & θ=0.2
α=1.0 & θ=0.2
α=1.1 & θ=0.2
α=1.2 & θ=0.2
α=1.3 & θ=0.2
α=1.4 & θ=0.2
α=1.5 & θ=0.2

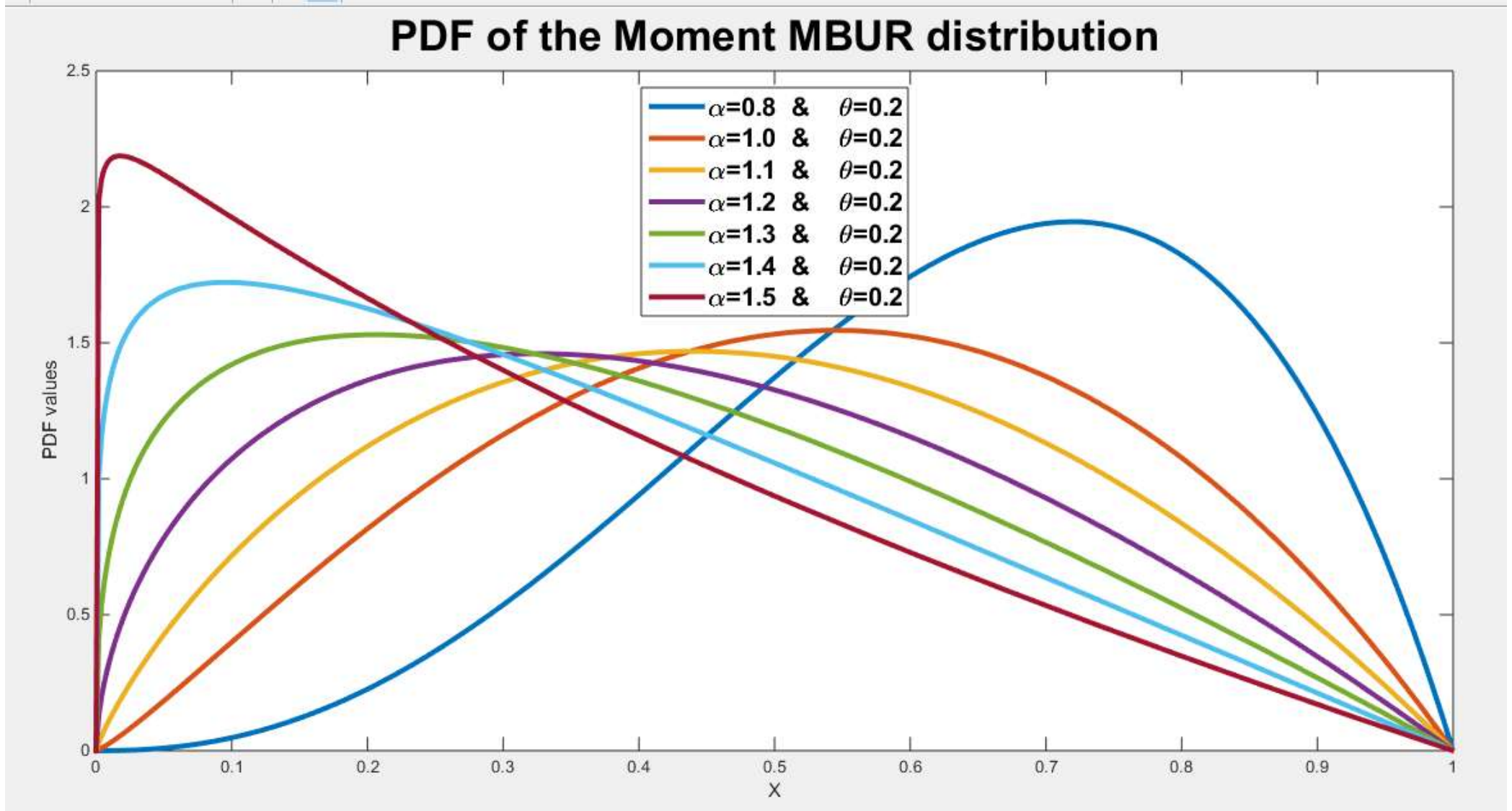

PDF of the Moment MBUR distribution
PDF values
X
α=0.8 & θ=0.2
α=1.0 & θ=0.2
α=1.1 & θ=0.2
α=1.2 & θ=0.2
α=1.3 & θ=0.2
α=1.4 & θ=0.2
α=1.5 & θ=0.2

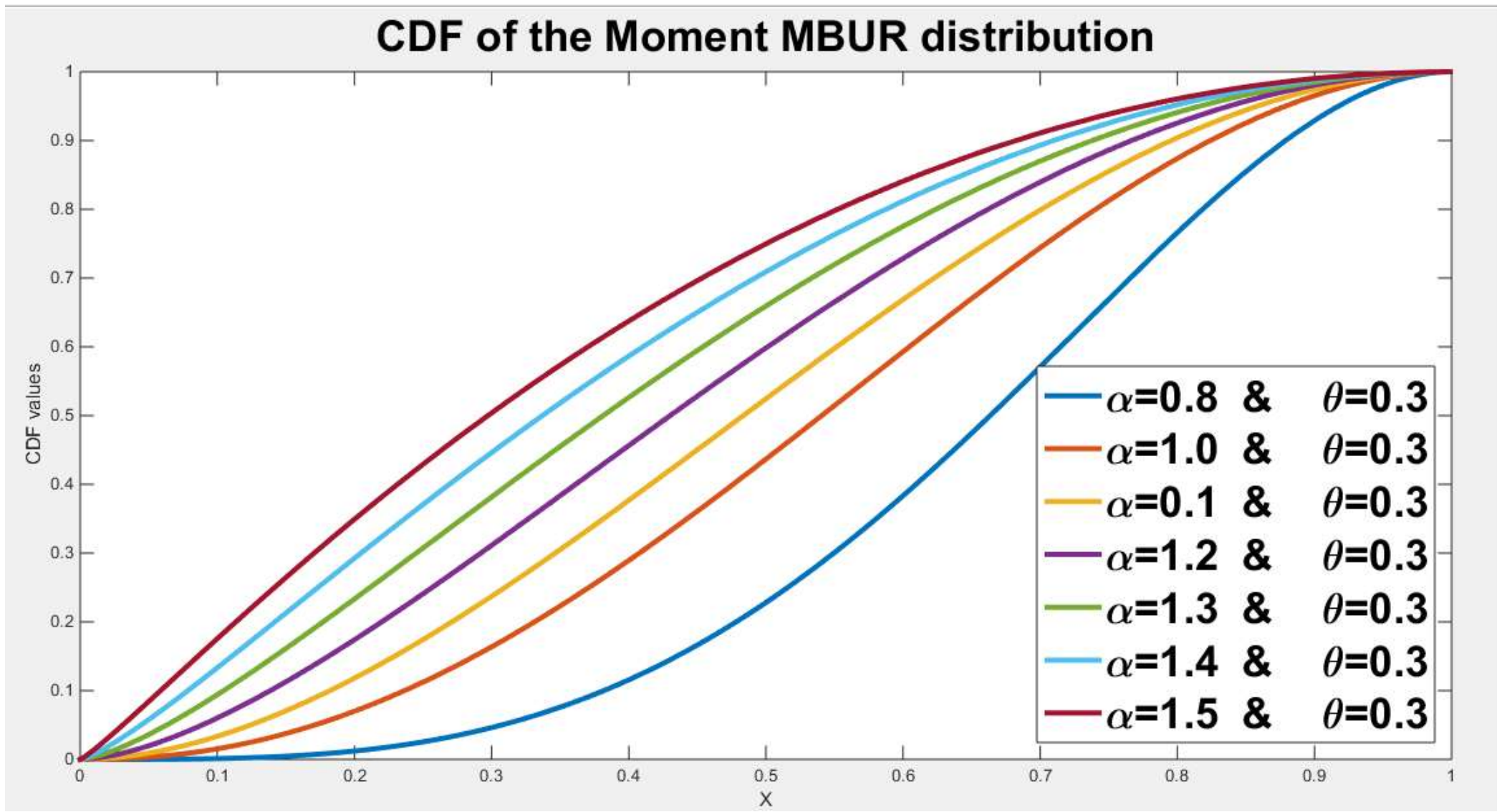

CDF of the Moment MBUR distribution
CDF values
X
0 0.1 0.2 0.3 0.4 0.5 0.6 0.7 0.8 0.9 1
0 0.1 0.2 0.3 0.4 0.5 0.6 0.7 0.8 0.9 1
α=0.8 & θ=0.3
α=1.0 & θ=0.3
α=0.1 & θ=0.3
α=1.2 & θ=0.3
α=1.3 & θ=0.3
α=1.4 & θ=0.3
α=1.5 & θ=0.3

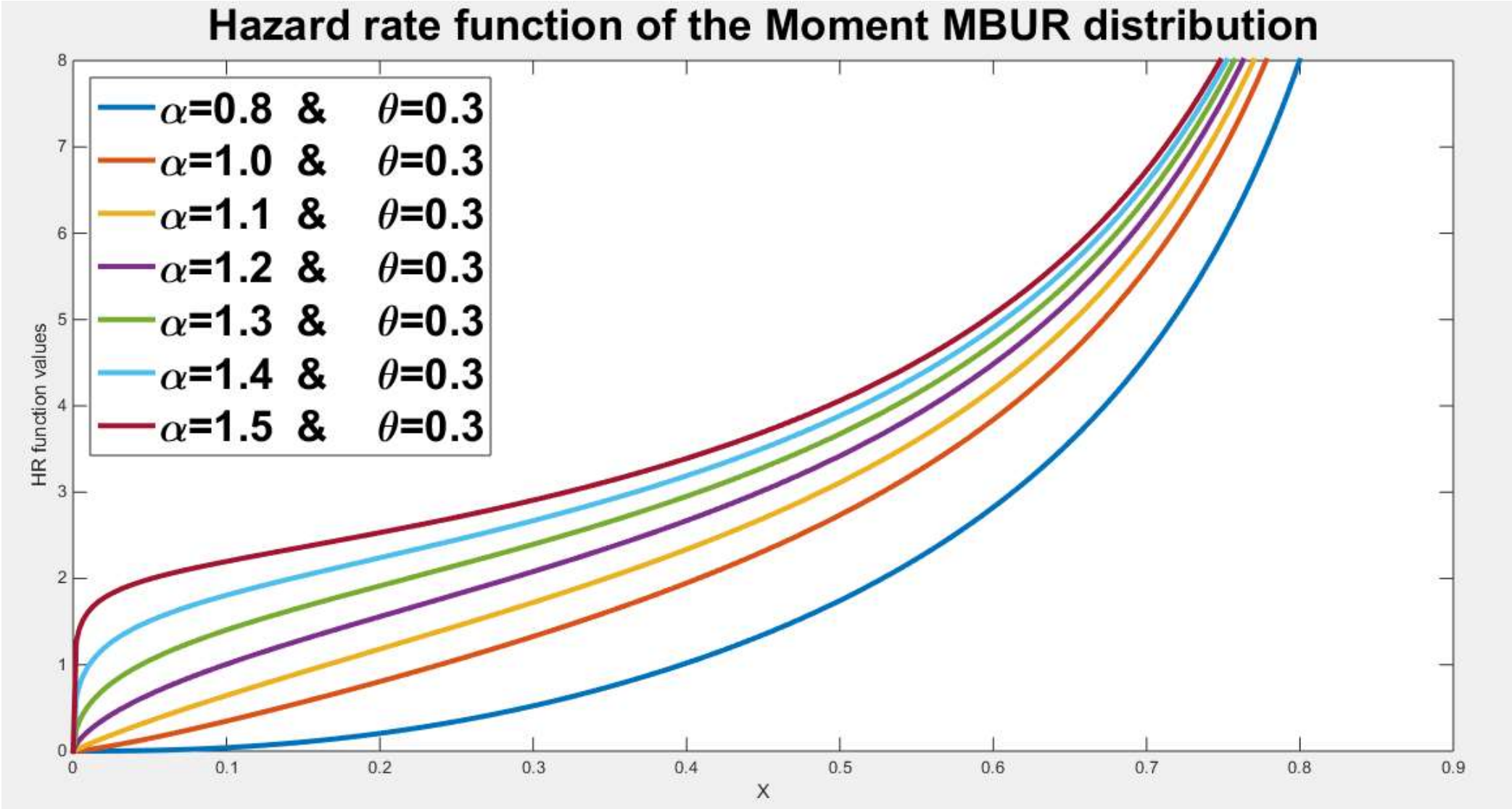

Hazard rate function of the Moment MBUR distribution
HR function values
X
0 1 2 3 4 5 6 7 8
0 0.1 0.2 0.3 0.4 0.5 0.6 0.7 0.8 0.9
α=0.8 & θ=0.3
α=1.0 & θ=0.3
α=1.1 & θ=0.3
α=1.2 & θ=0.3
α=1.3 & θ=0.3
α=1.4 & θ=0.3
α=1.5 & θ=0.3

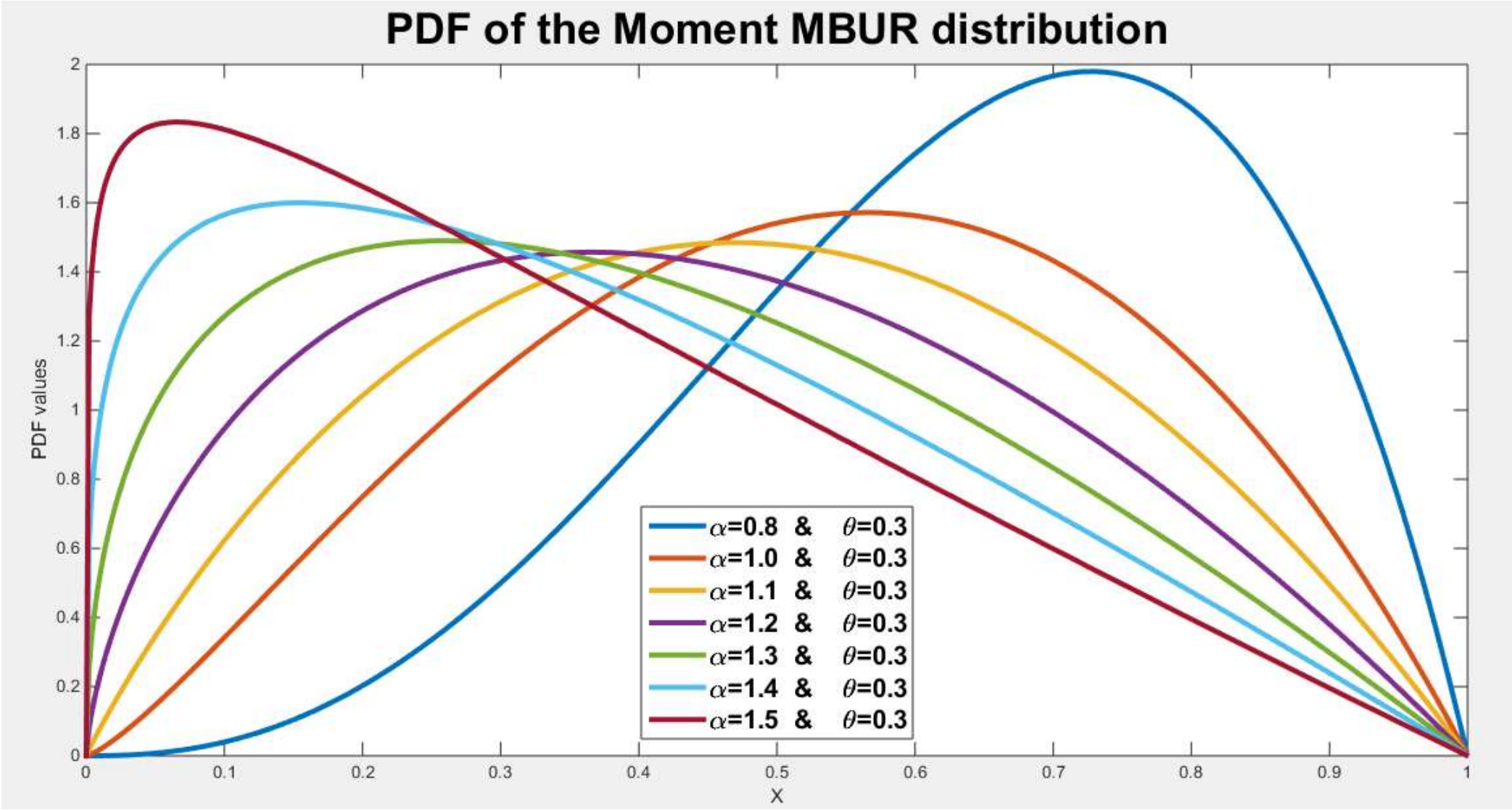

PDF of the Moment MBUR distribution
PDF values
X
0 0.2 0.4 0.6 0.8 1 1.2 1.4 1.6 1.8 2
0 0.1 0.2 0.3 0.4 0.5 0.6 0.7 0.8 0.9 1
α=0.8 & θ=0.3
α=1.0 & θ=0.3
α=1.1 & θ=0.3
α=1.2 & θ=0.3
α=1.3 & θ=0.3
α=1.4 & θ=0.3
α=1.5 & θ=0.3

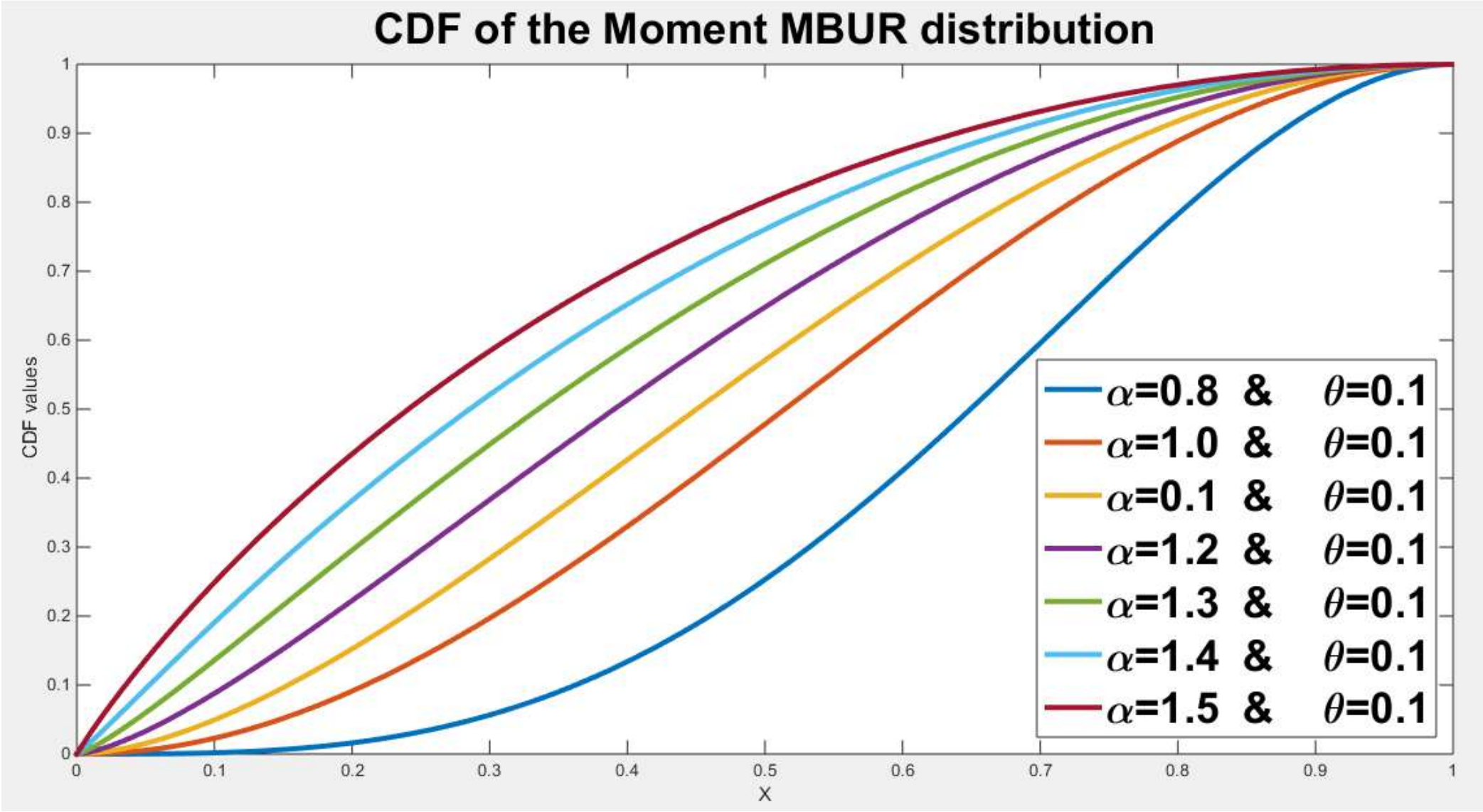

CDF of the Moment MBUR distribution
CDF values
X
α=0.8 & θ=0.1
α=1.0 & θ=0.1
α=0.1 & θ=0.1
α=1.2 & θ=0.1
α=1.3 & θ=0.1
α=1.4 & θ=0.1
α=1.5 & θ=0.1
0 0.1 0.2 0.3 0.4 0.5 0.6 0.7 0.8 0.9 1
0 0.1 0.2 0.3 0.4 0.5 0.6 0.7 0.8 0.9 1

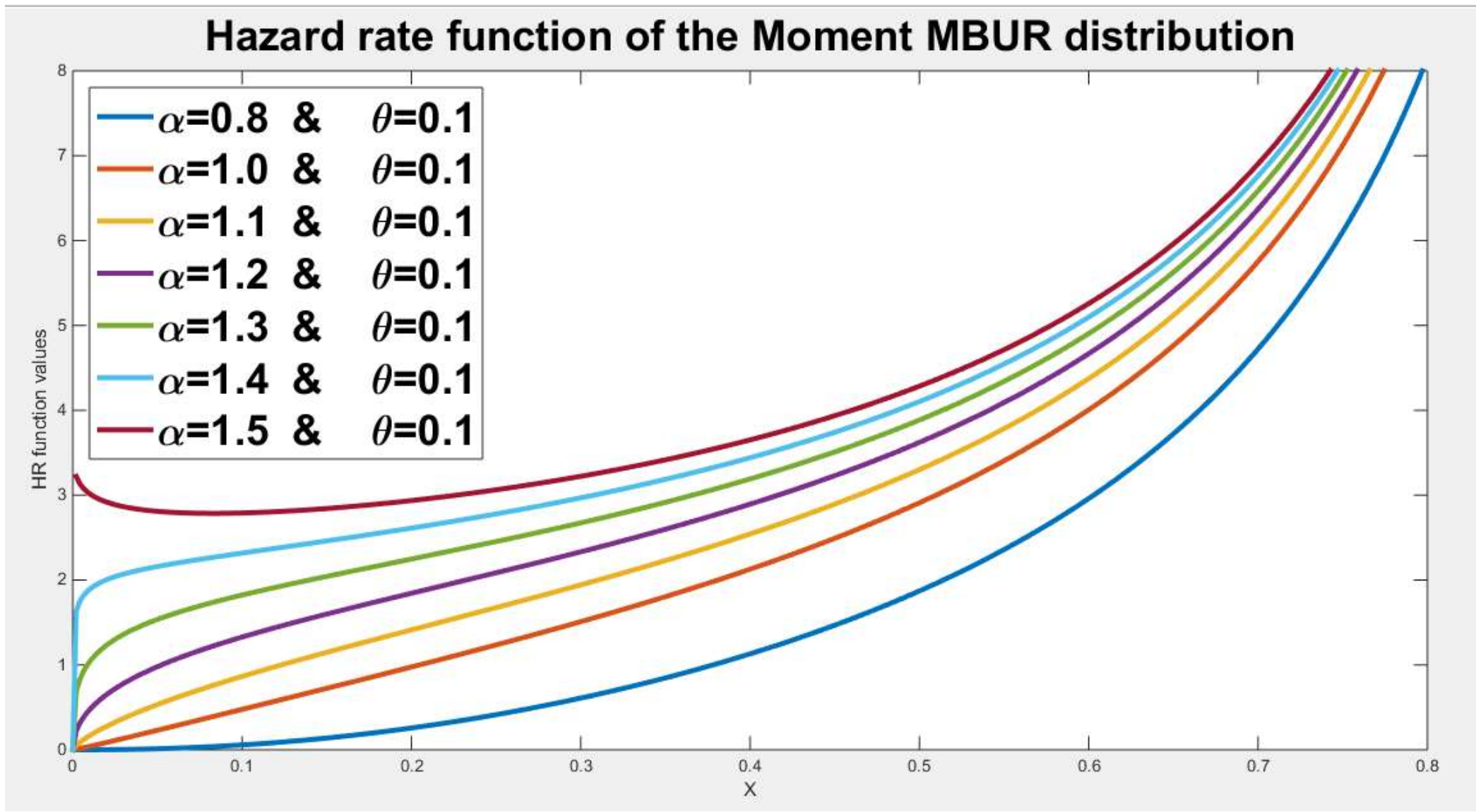

Hazard rate function of the Moment MBUR distribution
HR function values
X
α=0.8 & θ=0.1
α=1.0 & θ=0.1
α=1.1 & θ=0.1
α=1.2 & θ=0.1
α=1.3 & θ=0.1
α=1.4 & θ=0.1
α=1.5 & θ=0.1
0 1 2 3 4 5 6 7 8
0 0.1 0.2 0.3 0.4 0.5 0.6 0.7 0.8

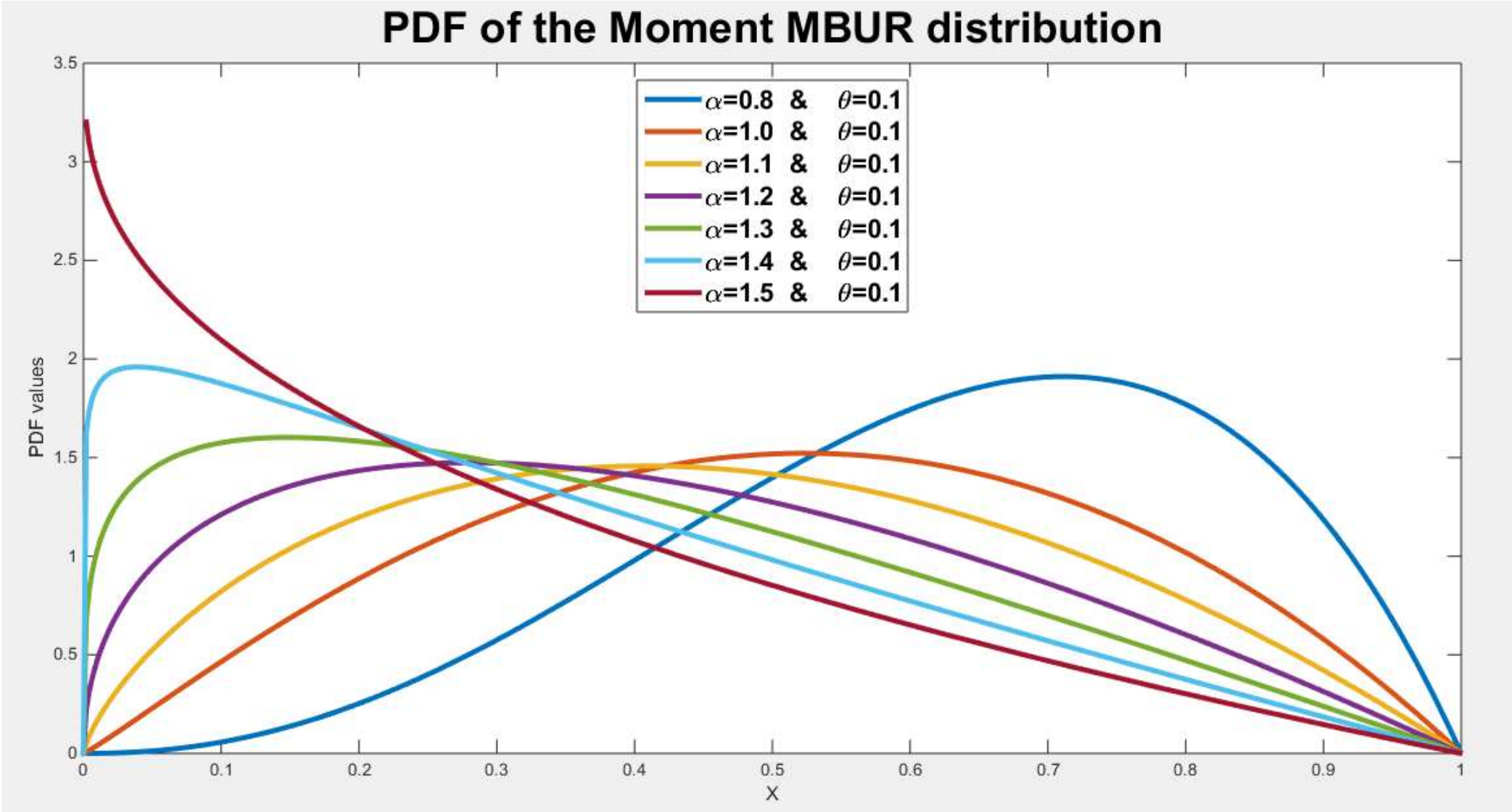

PDF of the Moment MBUR distribution
PDF values
X
α=0.8 & θ=0.1
α=1.0 & θ=0.1
α=1.1 & θ=0.1
α=1.2 & θ=0.1
α=1.3 & θ=0.1
α=1.4 & θ=0.1
α=1.5 & θ=0.1
0 0.5 1 1.5 2 2.5 3 3.5
0 0.1 0.2 0.3 0.4 0.5 0.6 0.7 0.8 0.9 1

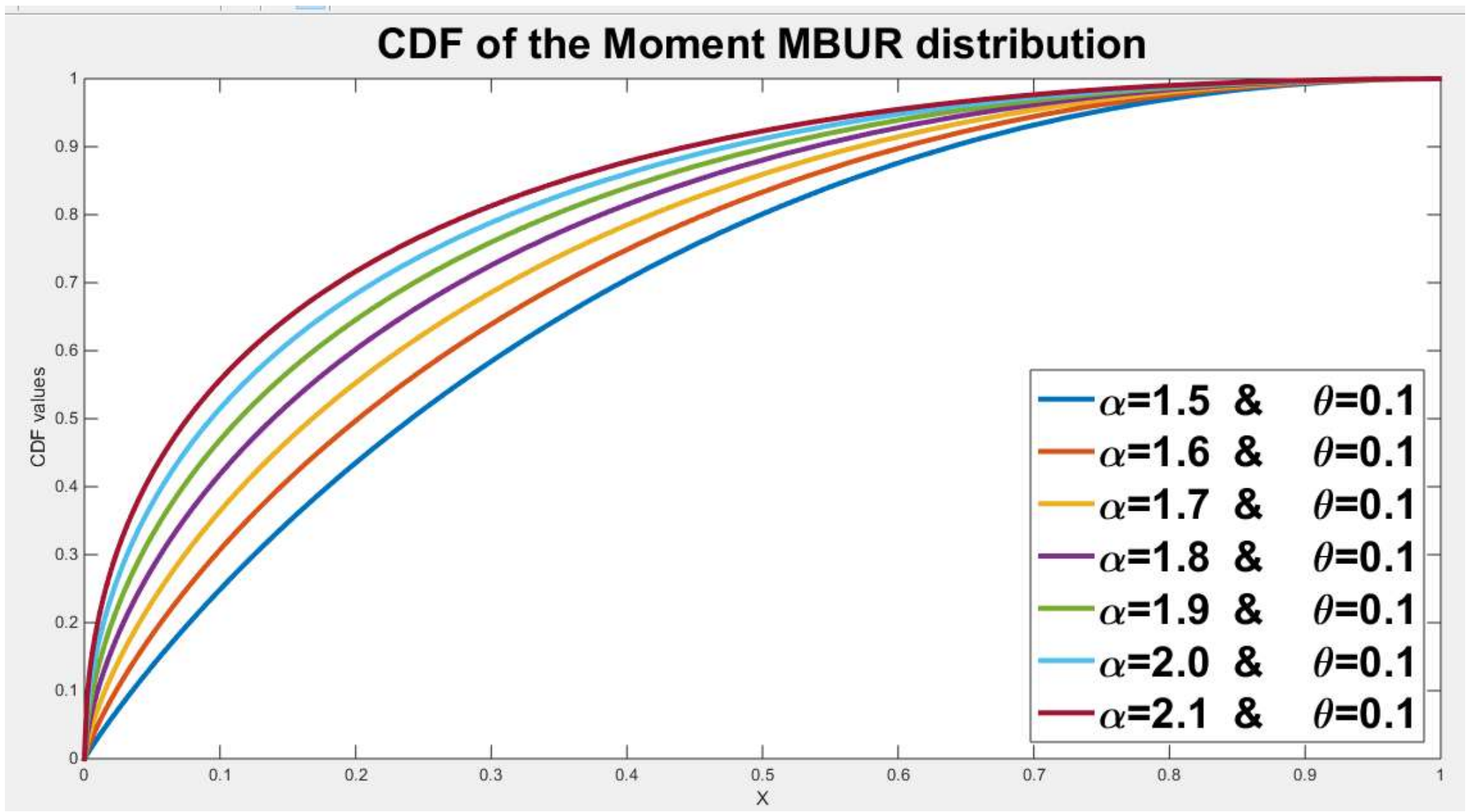

CDF of the Moment MBUR distribution
CDF values
X
$\alpha$=1.5 & $\theta$=0.1
$\alpha$=1.6 & $\theta$=0.1
$\alpha$=1.7 & $\theta$=0.1
$\alpha$=1.8 & $\theta$=0.1
$\alpha$=1.9 & $\theta$=0.1
$\alpha$=2.0 & $\theta$=0.1
$\alpha$=2.1 & $\theta$=0.1
0 0.1 0.2 0.3 0.4 0.5 0.6 0.7 0.8 0.9 1
0 0.1 0.2 0.3 0.4 0.5 0.6 0.7 0.8 0.9 1

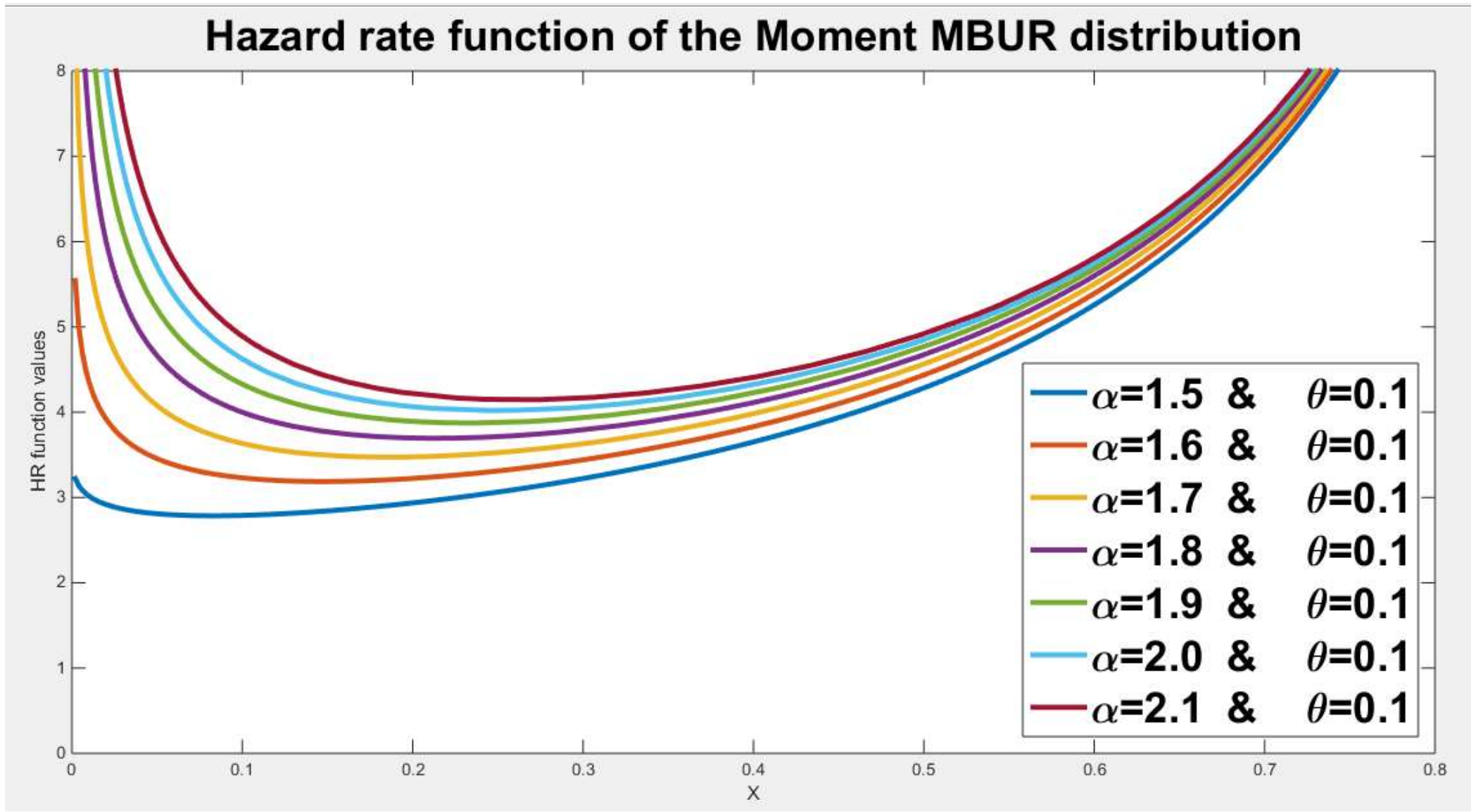

Hazard rate function of the Moment MBUR distribution
HR function values
X
$\alpha$=1.5 & $\theta$=0.1
$\alpha$=1.6 & $\theta$=0.1
$\alpha$=1.7 & $\theta$=0.1
$\alpha$=1.8 & $\theta$=0.1
$\alpha$=1.9 & $\theta$=0.1
$\alpha$=2.0 & $\theta$=0.1
$\alpha$=2.1 & $\theta$=0.1
0 1 2 3 4 5 6 7 8
0 0.1 0.2 0.3 0.4 0.5 0.6 0.7 0.8

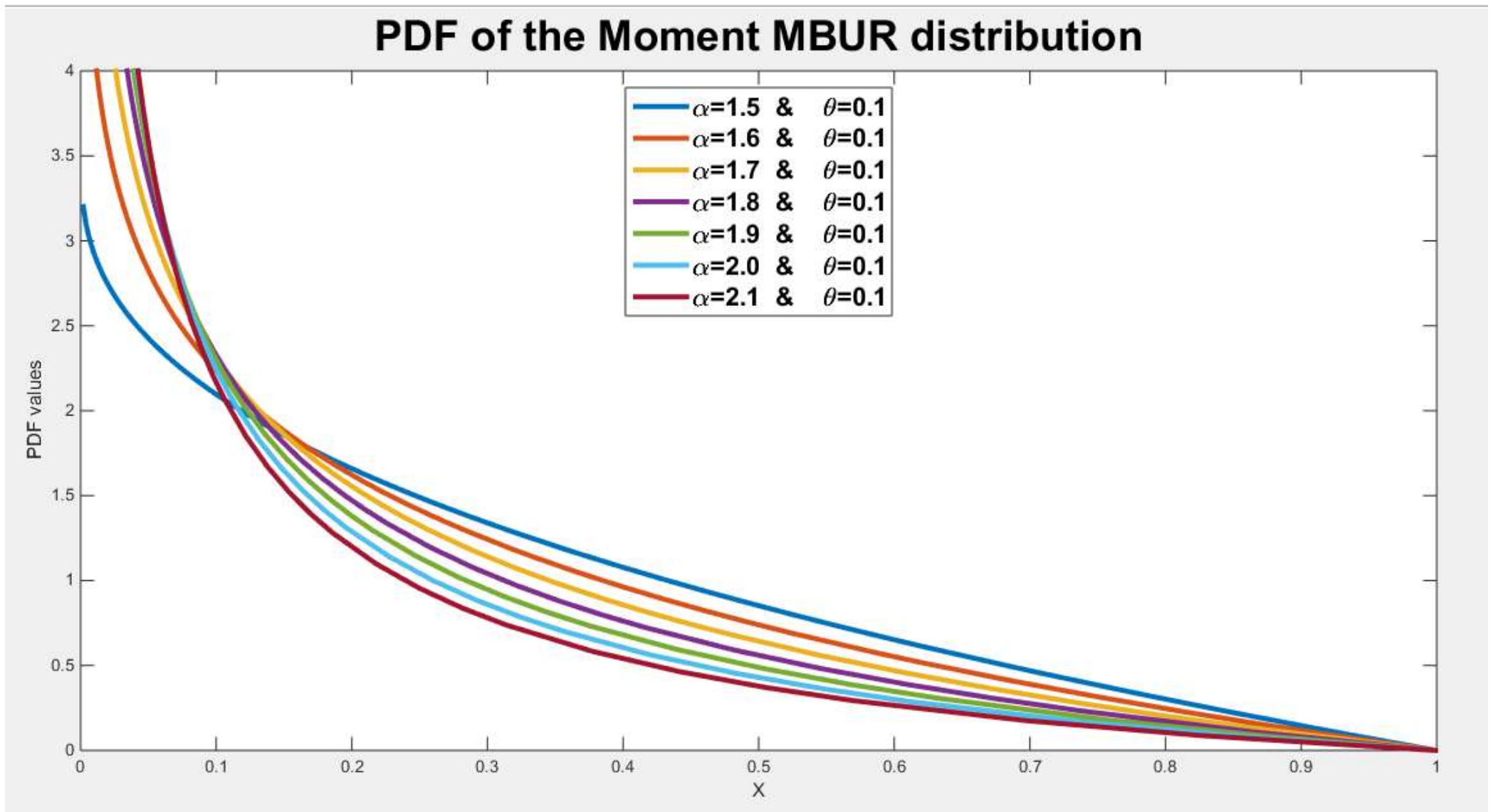

PDF of the Moment MBUR distribution
PDF values
X
$\alpha$=1.5 & $\theta$=0.1
$\alpha$=1.6 & $\theta$=0.1
$\alpha$=1.7 & $\theta$=0.1
$\alpha$=1.8 & $\theta$=0.1
$\alpha$=1.9 & $\theta$=0.1
$\alpha$=2.0 & $\theta$=0.1
$\alpha$=2.1 & $\theta$=0.1
0 0.5 1 1.5 2 2.5 3 3.5 4
0 0.1 0.2 0.3 0.4 0.5 0.6 0.7 0.8 0.9 1

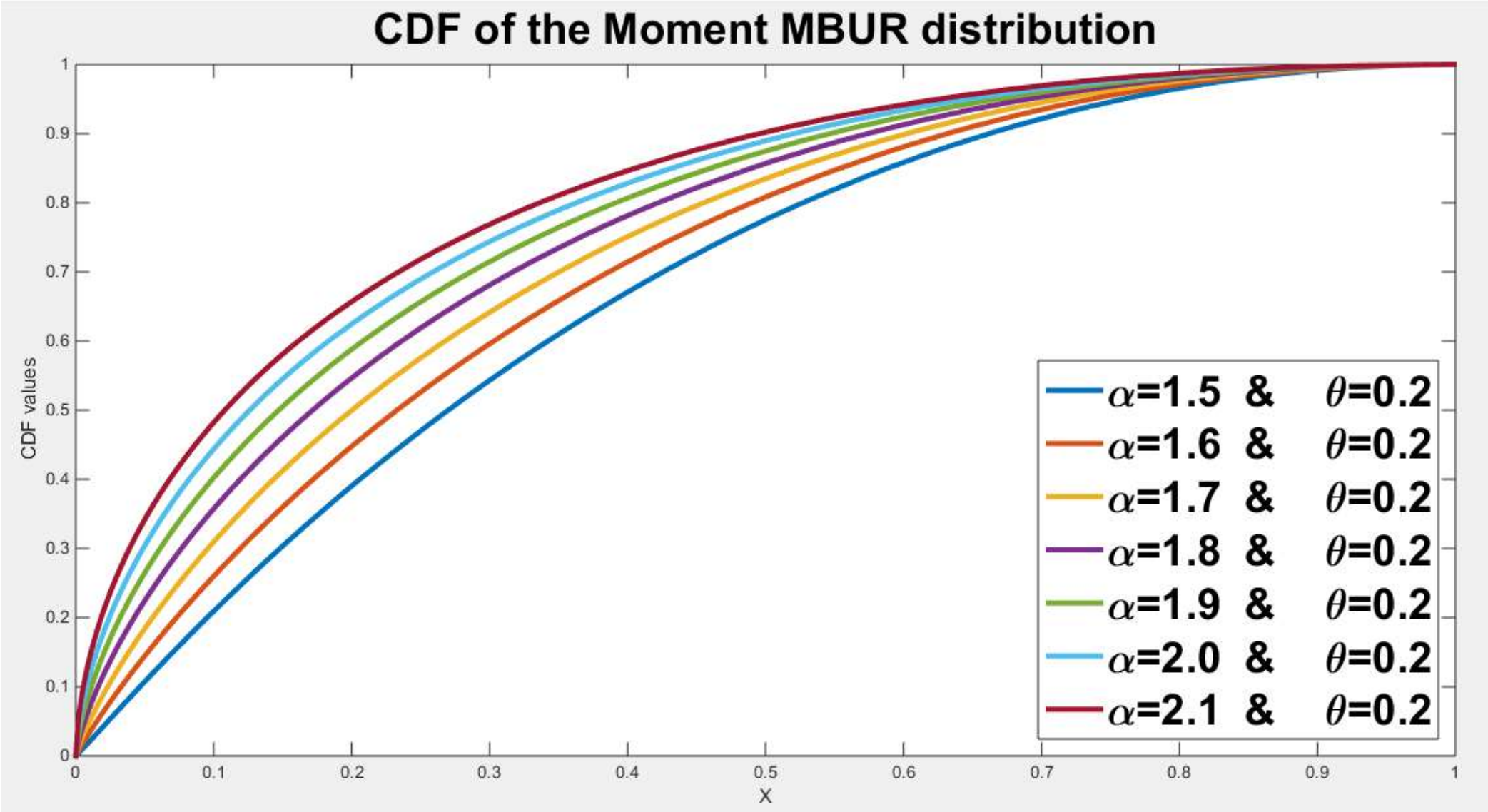

CDF of the Moment MBUR distribution
CDF values
X
0 0.1 0.2 0.3 0.4 0.5 0.6 0.7 0.8 0.9 1
0 0.1 0.2 0.3 0.4 0.5 0.6 0.7 0.8 0.9 1
α=1.5 & θ=0.2
α=1.6 & θ=0.2
α=1.7 & θ=0.2
α=1.8 & θ=0.2
α=1.9 & θ=0.2
α=2.0 & θ=0.2
α=2.1 & θ=0.2

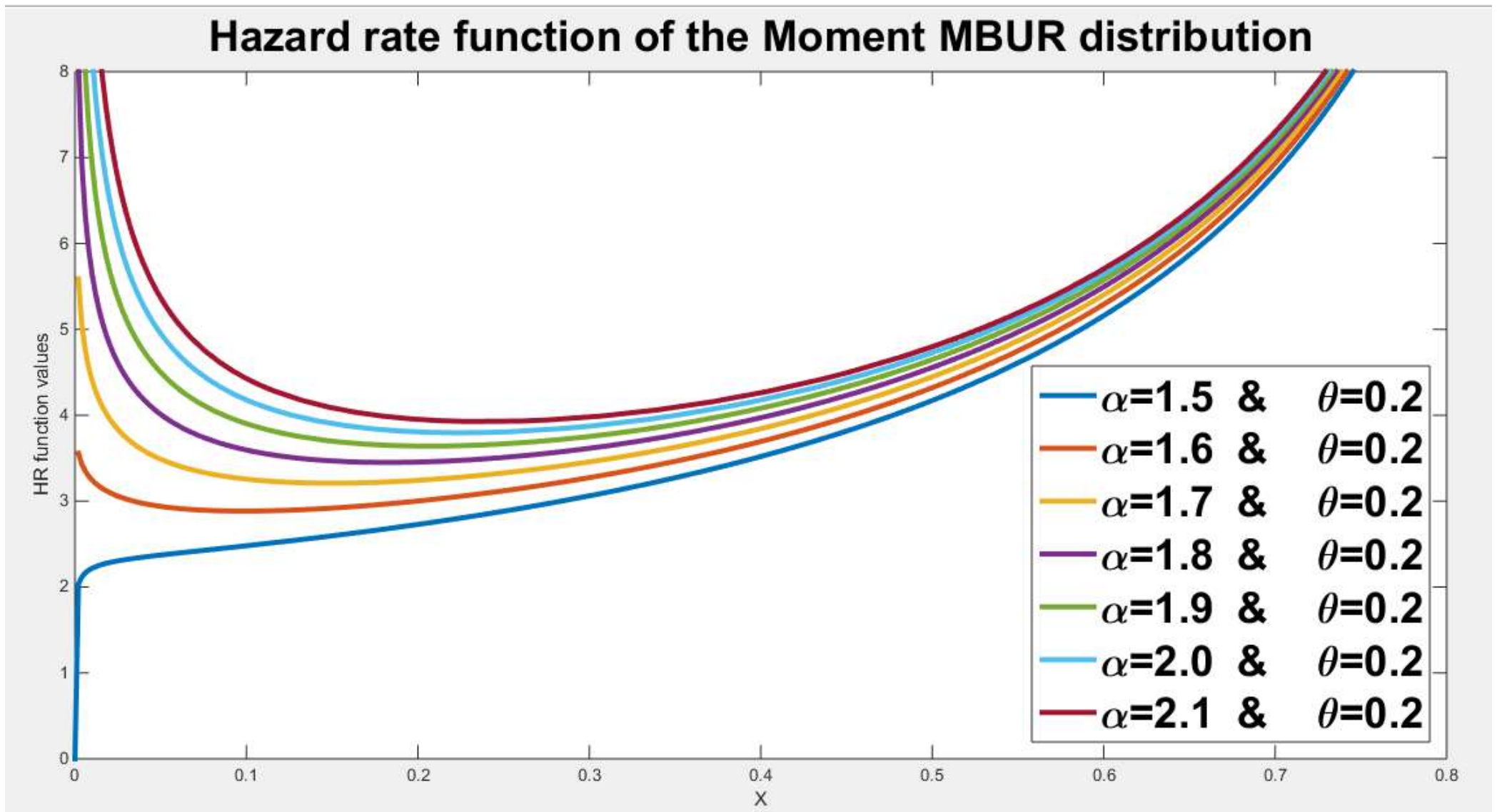

Hazard rate function of the Moment MBUR distribution
HR function values
X
0 1 2 3 4 5 6 7 8
0 0.1 0.2 0.3 0.4 0.5 0.6 0.7 0.8
α=1.5 & θ=0.2
α=1.6 & θ=0.2
α=1.7 & θ=0.2
α=1.8 & θ=0.2
α=1.9 & θ=0.2
α=2.0 & θ=0.2
α=2.1 & θ=0.2

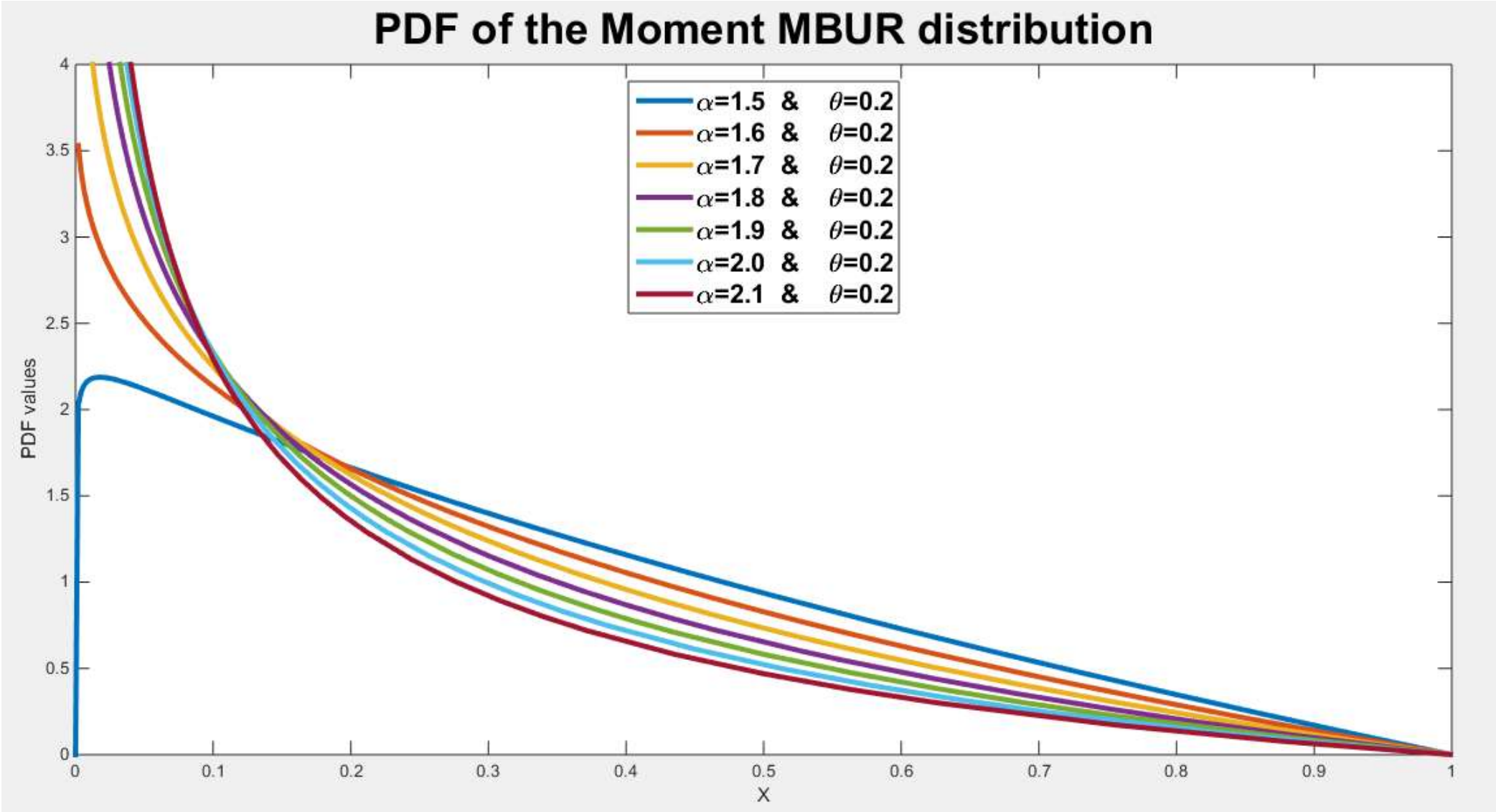

PDF of the Moment MBUR distribution
PDF values
X
0 0.5 1 1.5 2 2.5 3 3.5 4
0 0.1 0.2 0.3 0.4 0.5 0.6 0.7 0.8 0.9 1
α=1.5 & θ=0.2
α=1.6 & θ=0.2
α=1.7 & θ=0.2
α=1.8 & θ=0.2
α=1.9 & θ=0.2
α=2.0 & θ=0.2
α=2.1 & θ=0.2

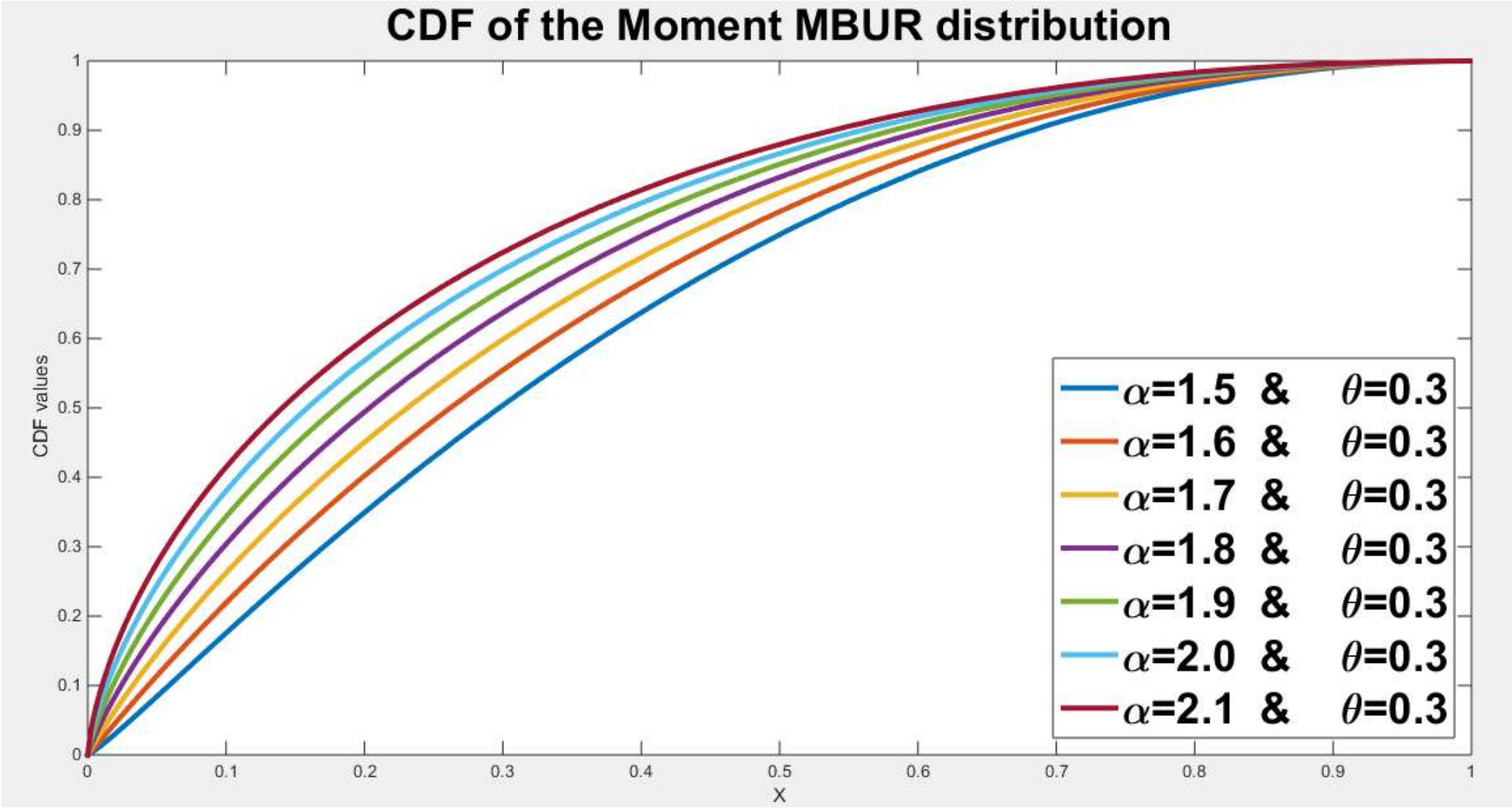

CDF of the Moment MBUR distribution
CDF values
X
0 0.1 0.2 0.3 0.4 0.5 0.6 0.7 0.8 0.9 1
0 0.1 0.2 0.3 0.4 0.5 0.6 0.7 0.8 0.9 1
α=1.5 & θ=0.3
α=1.6 & θ=0.3
α=1.7 & θ=0.3
α=1.8 & θ=0.3
α=1.9 & θ=0.3
α=2.0 & θ=0.3
α=2.1 & θ=0.3

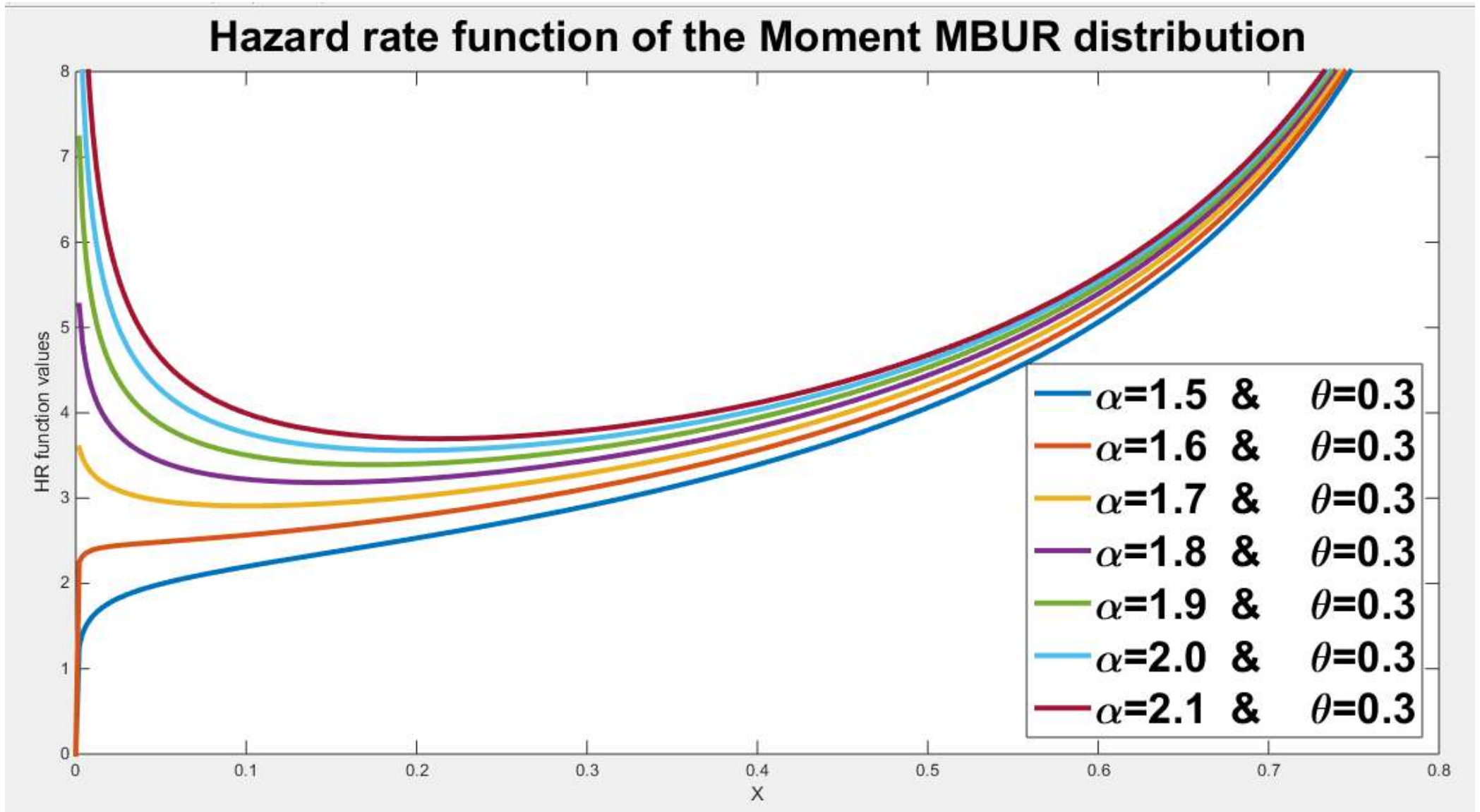

Hazard rate function of the Moment MBUR distribution
HR function values
X
0 1 2 3 4 5 6 7 8
0 0.1 0.2 0.3 0.4 0.5 0.6 0.7 0.8
α=1.5 & θ=0.3
α=1.6 & θ=0.3
α=1.7 & θ=0.3
α=1.8 & θ=0.3
α=1.9 & θ=0.3
α=2.0 & θ=0.3
α=2.1 & θ=0.3

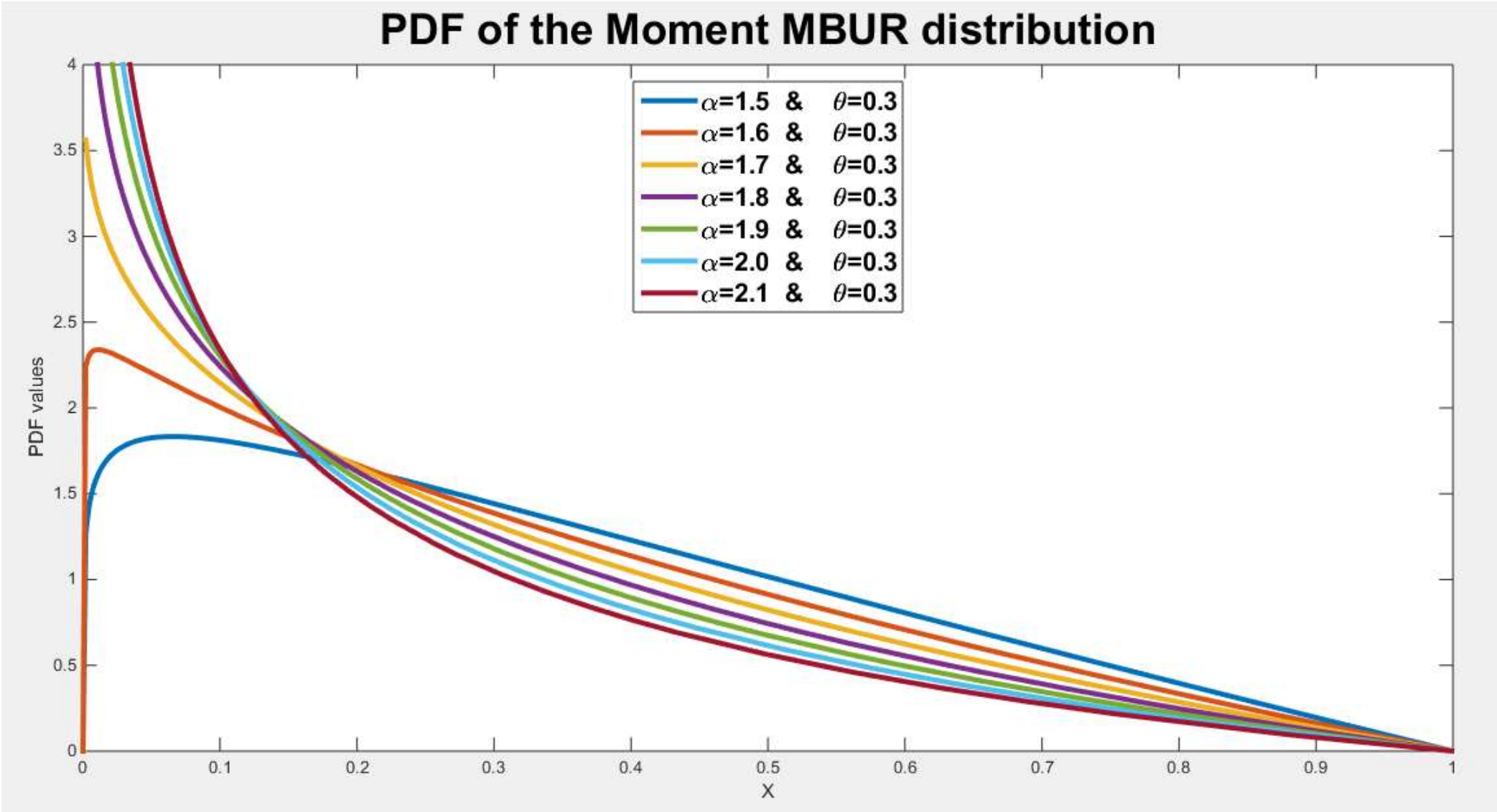

PDF of the Moment MBUR distribution
PDF values
X
0 0.5 1 1.5 2 2.5 3 3.5 4
0 0.1 0.2 0.3 0.4 0.5 0.6 0.7 0.8 0.9 1
α=1.5 & θ=0.3
α=1.6 & θ=0.3
α=1.7 & θ=0.3
α=1.8 & θ=0.3
α=1.9 & θ=0.3
α=2.0 & θ=0.3
α=2.1 & θ=0.3

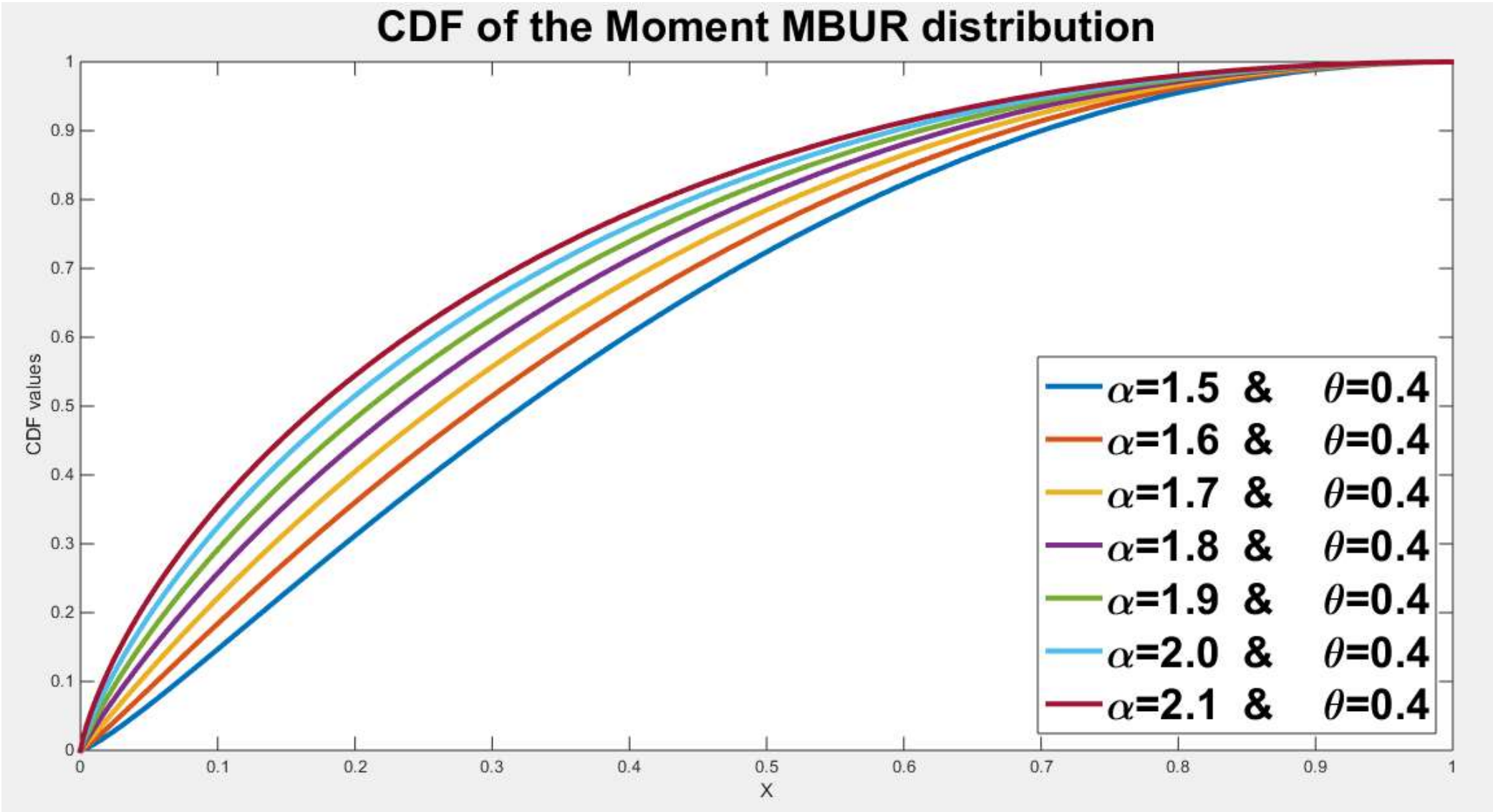

CDF of the Moment MBUR distribution
CDF values
X
α=1.5 & θ=0.4
α=1.6 & θ=0.4
α=1.7 & θ=0.4
α=1.8 & θ=0.4
α=1.9 & θ=0.4
α=2.0 & θ=0.4
α=2.1 & θ=0.4
0 0.1 0.2 0.3 0.4 0.5 0.6 0.7 0.8 0.9 1
0 0.1 0.2 0.3 0.4 0.5 0.6 0.7 0.8 0.9 1

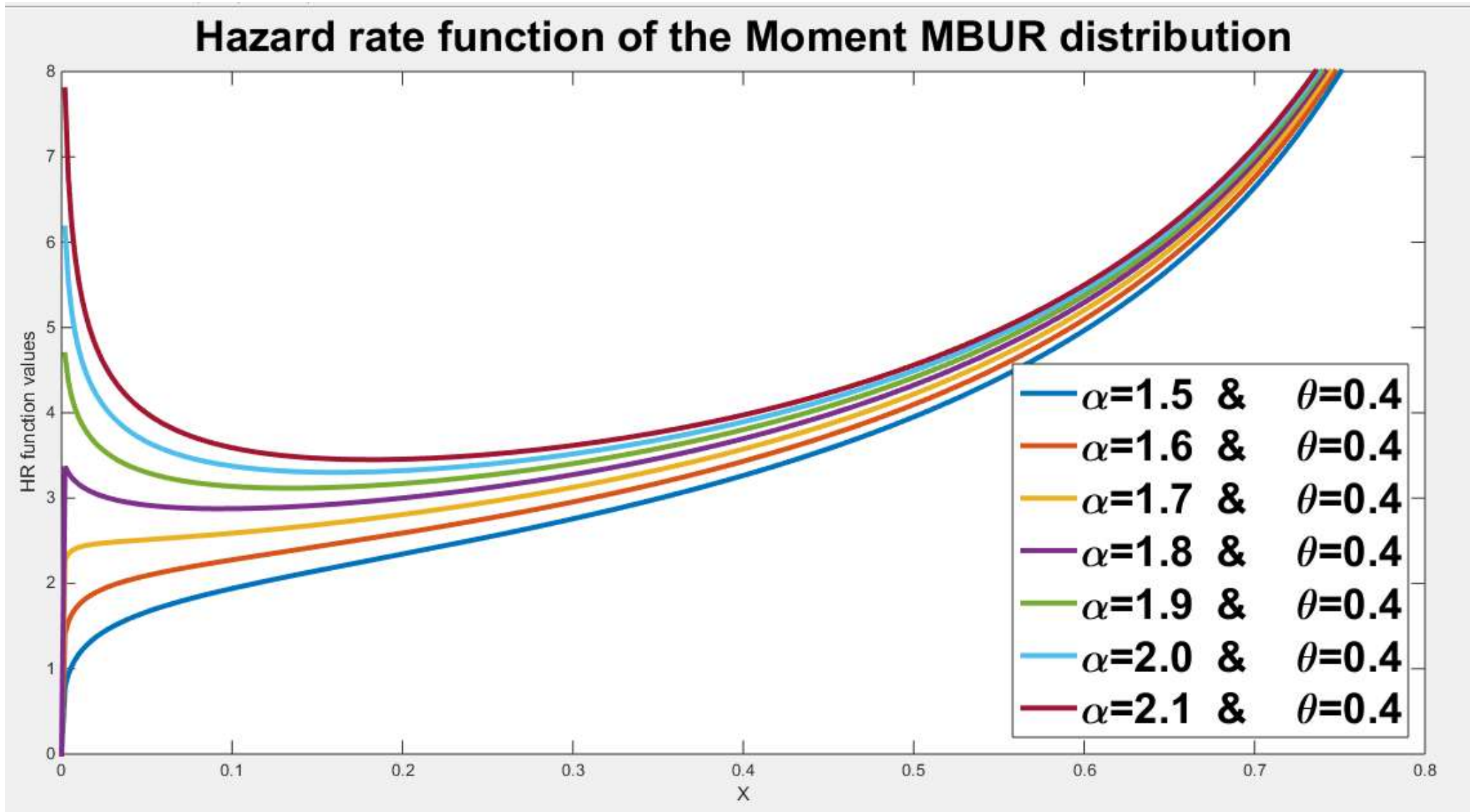

Hazard rate function of the Moment MBUR distribution
HR function values
X
α=1.5 & θ=0.4
α=1.6 & θ=0.4
α=1.7 & θ=0.4
α=1.8 & θ=0.4
α=1.9 & θ=0.4
α=2.0 & θ=0.4
α=2.1 & θ=0.4
0 1 2 3 4 5 6 7 8
0 0.1 0.2 0.3 0.4 0.5 0.6 0.7 0.8

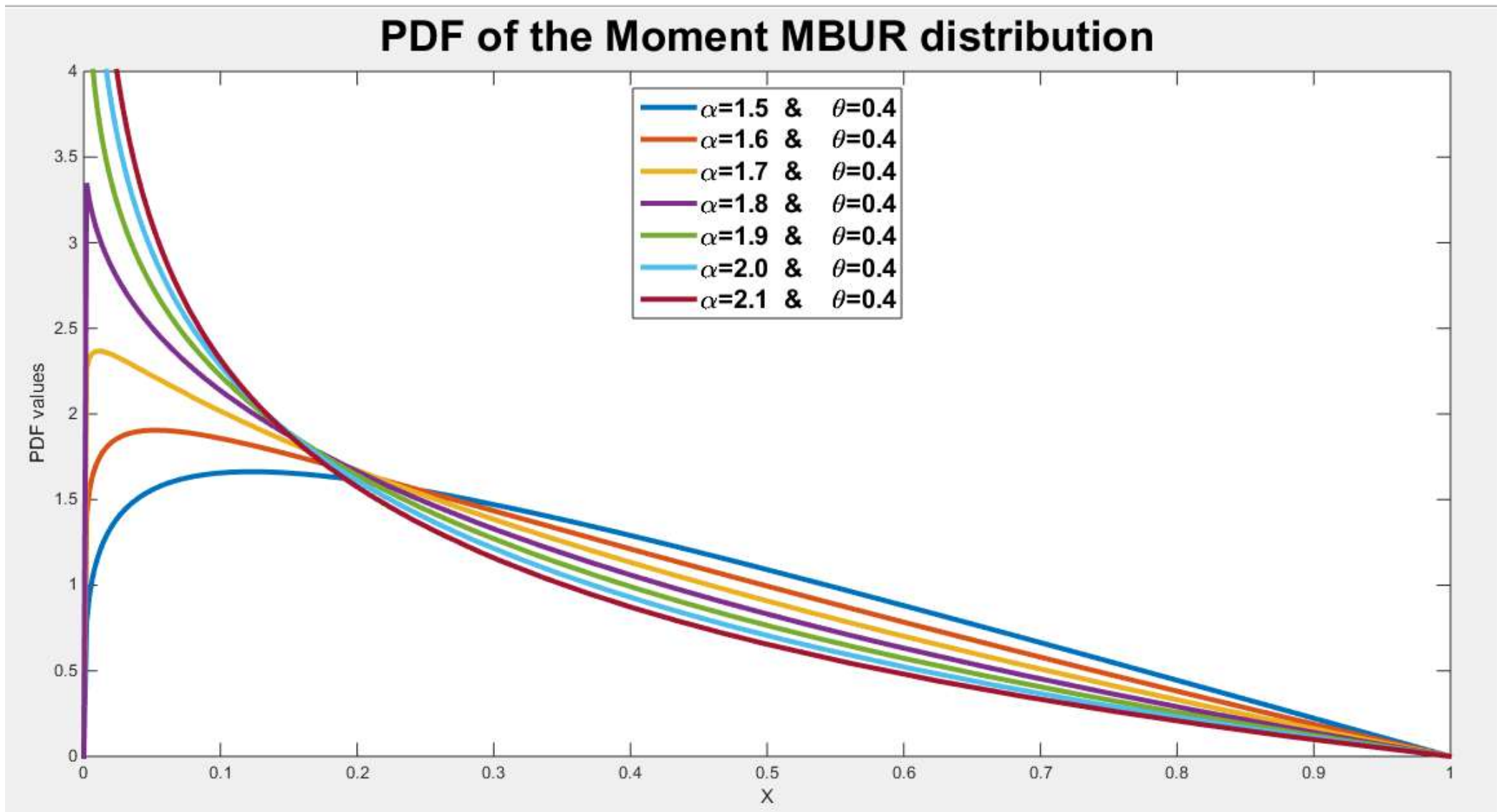

PDF of the Moment MBUR distribution
PDF values
X
α=1.5 & θ=0.4
α=1.6 & θ=0.4
α=1.7 & θ=0.4
α=1.8 & θ=0.4
α=1.9 & θ=0.4
α=2.0 & θ=0.4
α=2.1 & θ=0.4
0 0.5 1 1.5 2 2.5 3 3.5 4
0 0.1 0.2 0.3 0.4 0.5 0.6 0.7 0.8 0.9 1

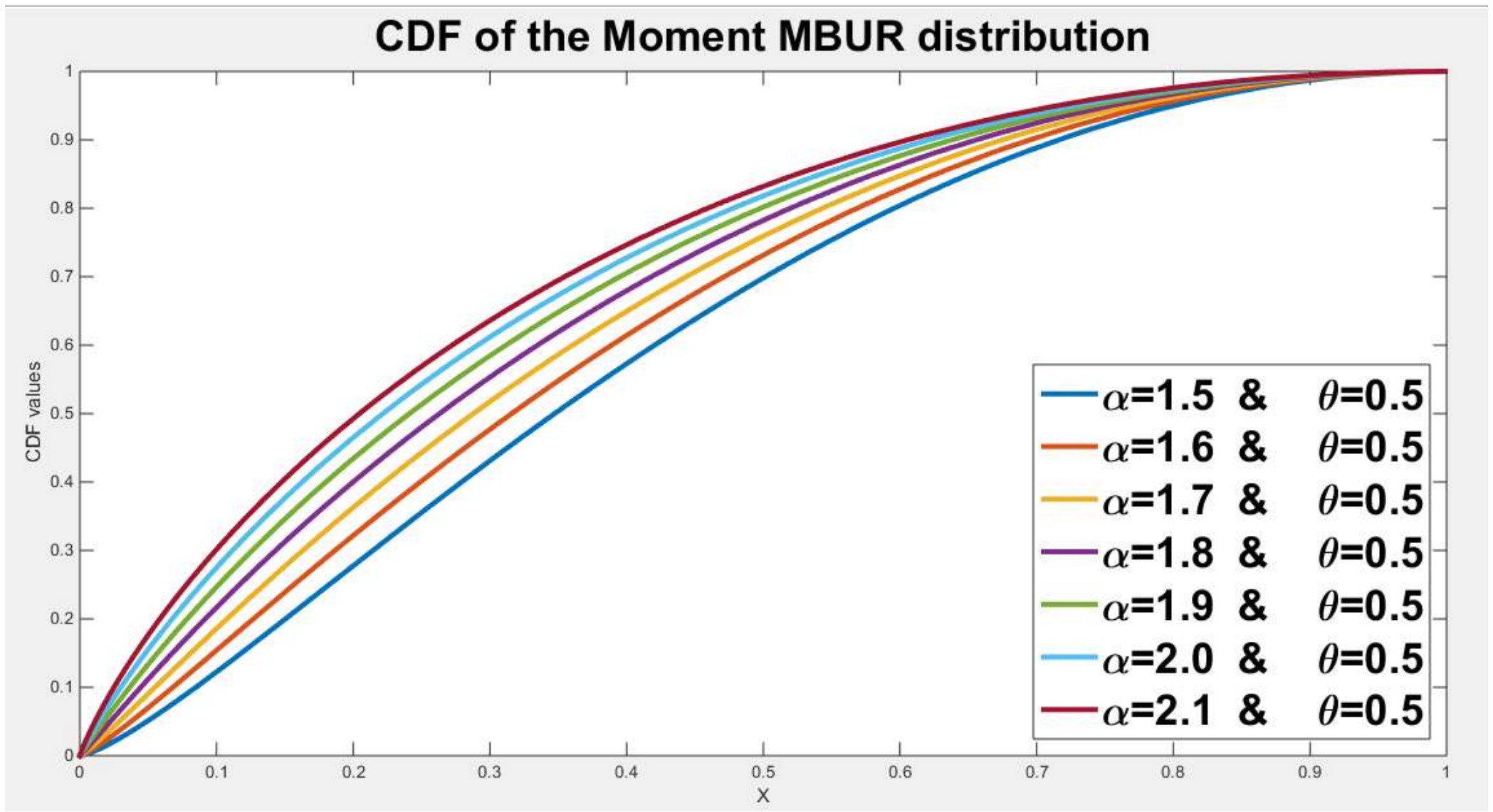

CDF of the Moment MBUR distribution
CDF values
0 0.1 0.2 0.3 0.4 0.5 0.6 0.7 0.8 0.9 1
X
0 0.1 0.2 0.3 0.4 0.5 0.6 0.7 0.8 0.9 1
$\alpha$=1.5 & $\theta$=0.5
$\alpha$=1.6 & $\theta$=0.5
$\alpha$=1.7 & $\theta$=0.5
$\alpha$=1.8 & $\theta$=0.5
$\alpha$=1.9 & $\theta$=0.5
$\alpha$=2.0 & $\theta$=0.5
$\alpha$=2.1 & $\theta$=0.5

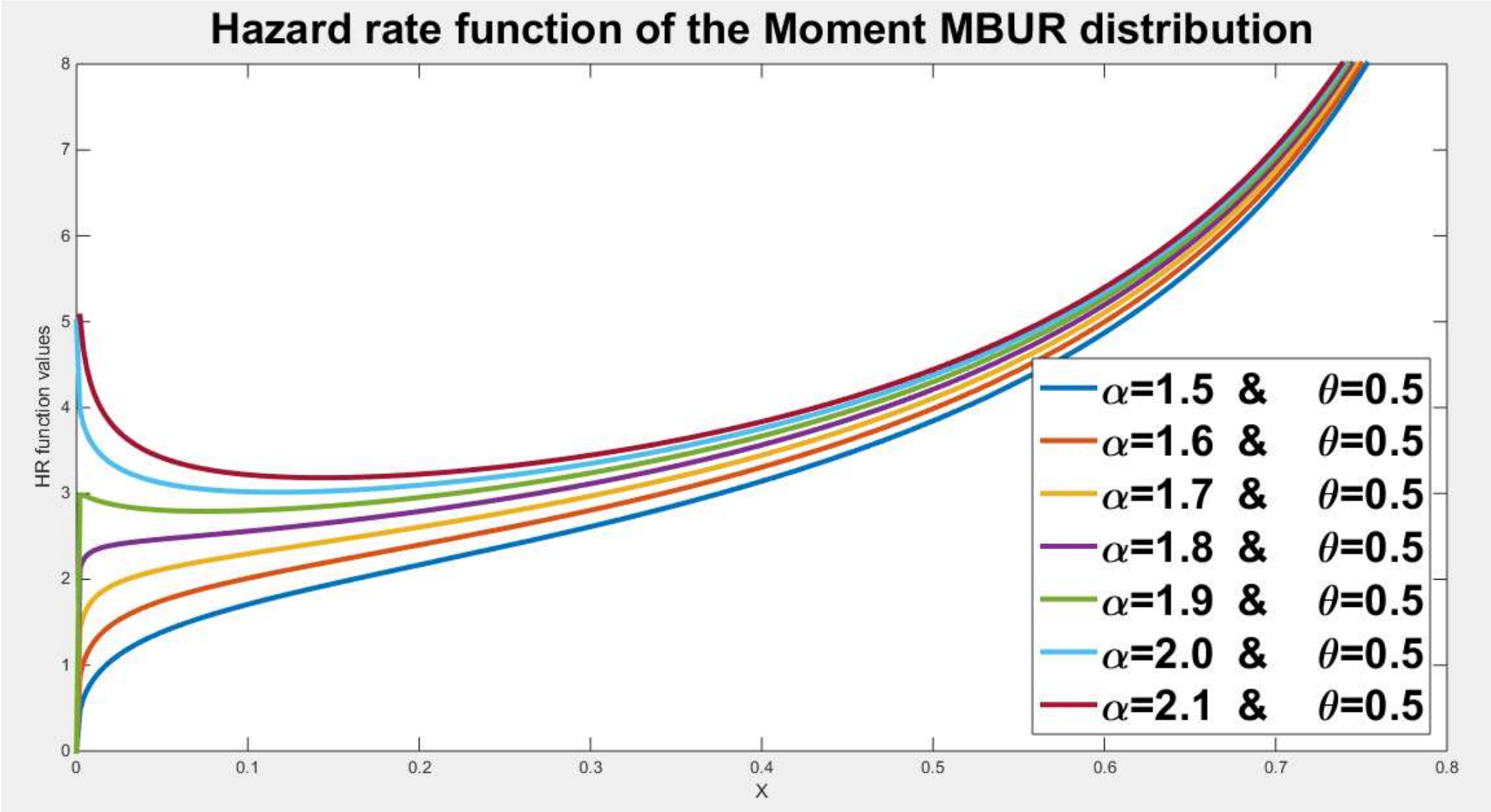

Hazard rate function of the Moment MBUR distribution
HR function values
0 1 2 3 4 5 6 7 8
X
0 0.1 0.2 0.3 0.4 0.5 0.6 0.7 0.8
$\alpha$=1.5 & $\theta$=0.5
$\alpha$=1.6 & $\theta$=0.5
$\alpha$=1.7 & $\theta$=0.5
$\alpha$=1.8 & $\theta$=0.5
$\alpha$=1.9 & $\theta$=0.5
$\alpha$=2.0 & $\theta$=0.5
$\alpha$=2.1 & $\theta$=0.5

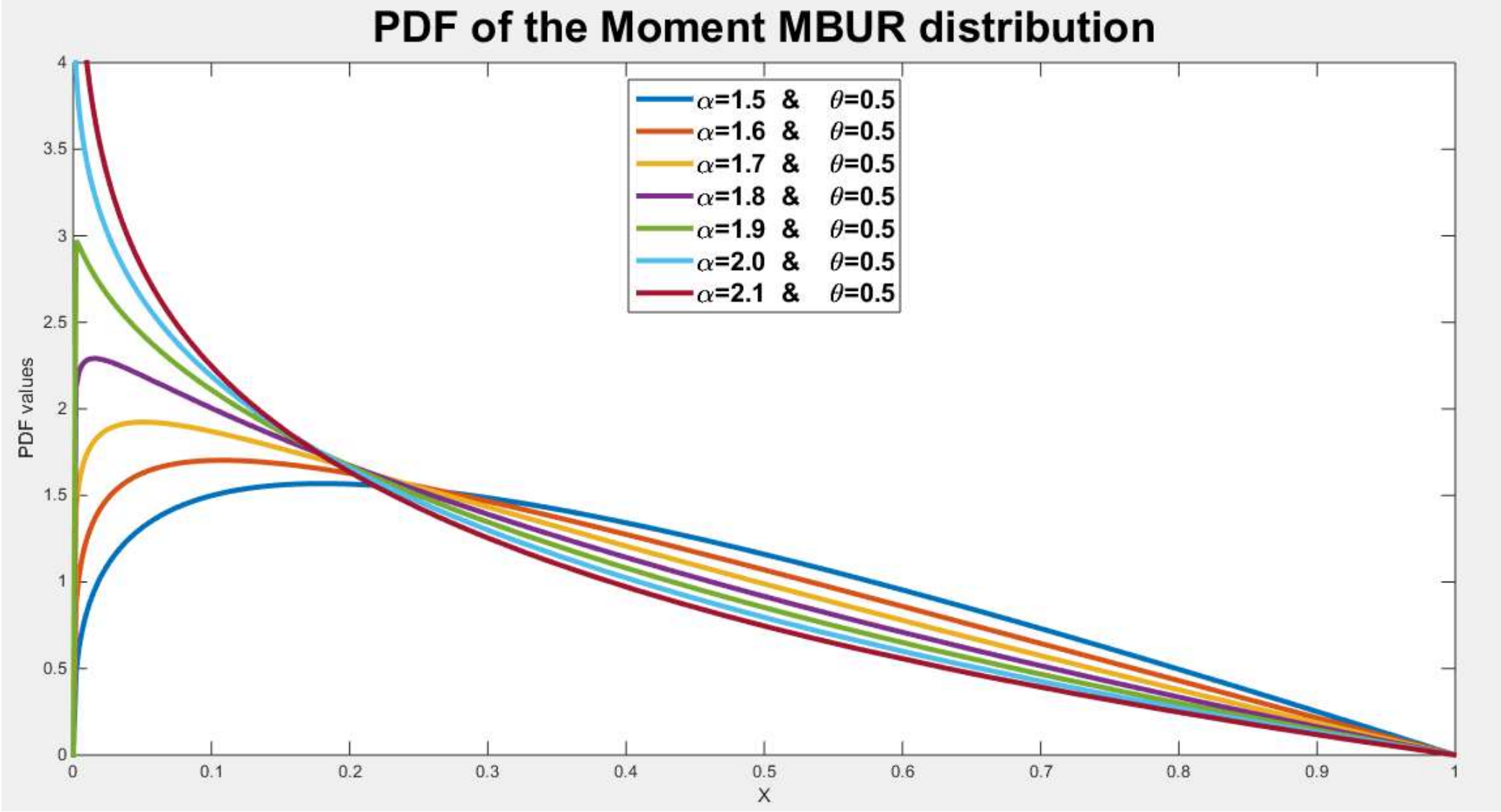

PDF of the Moment MBUR distribution
PDF values
0 0.5 1 1.5 2 2.5 3 3.5 4
X
0 0.1 0.2 0.3 0.4 0.5 0.6 0.7 0.8 0.9 1
$\alpha$=1.5 & $\theta$=0.5
$\alpha$=1.6 & $\theta$=0.5
$\alpha$=1.7 & $\theta$=0.5
$\alpha$=1.8 & $\theta$=0.5
$\alpha$=1.9 & $\theta$=0.5
$\alpha$=2.0 & $\theta$=0.5
$\alpha$=2.1 & $\theta$=0.5

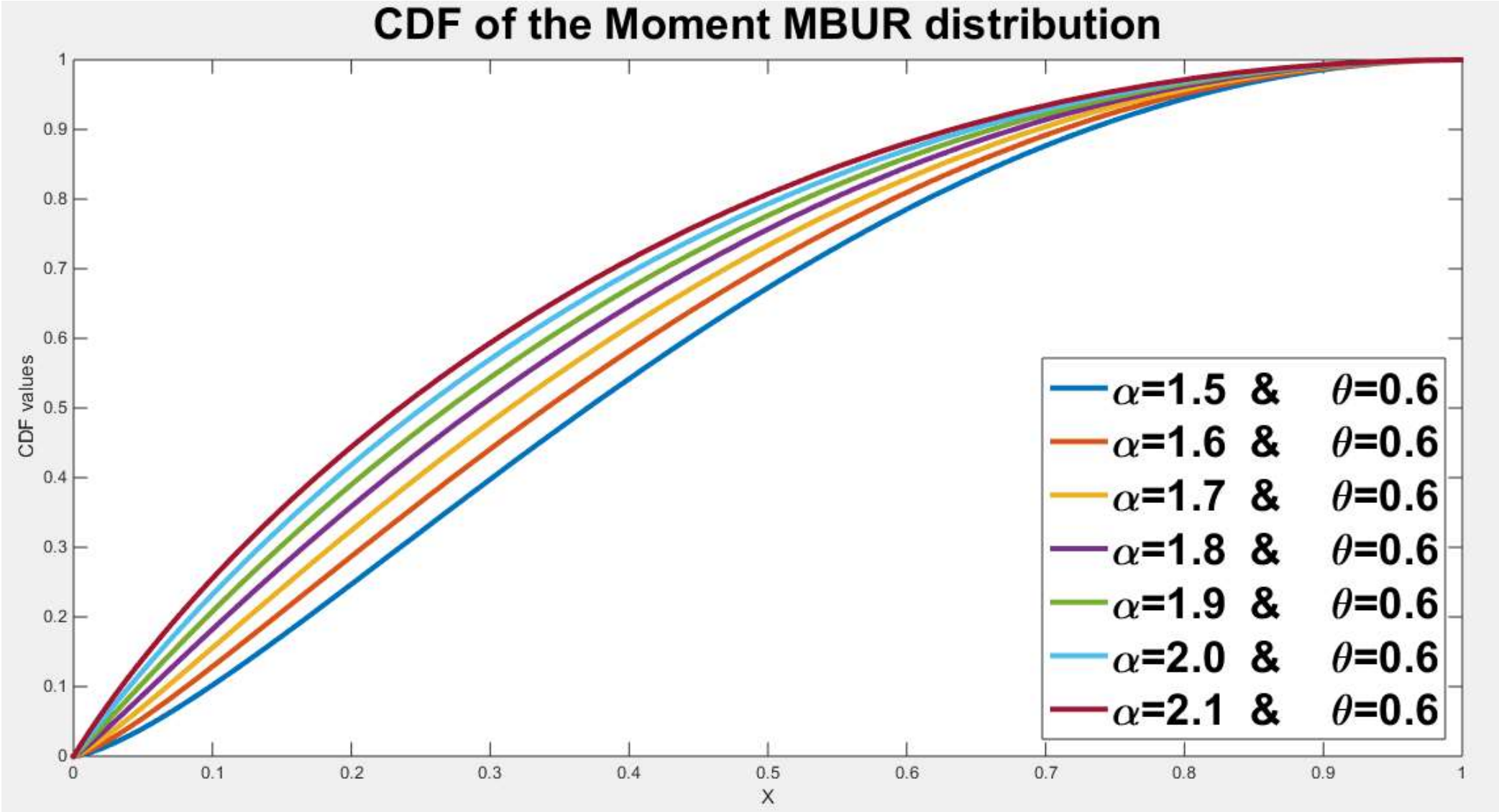

CDF of the Moment MBUR distribution
CDF values
0 0.1 0.2 0.3 0.4 0.5 0.6 0.7 0.8 0.9 1
X
0 0.1 0.2 0.3 0.4 0.5 0.6 0.7 0.8 0.9 1
$\alpha$=1.5 & $\theta$=0.6
$\alpha$=1.6 & $\theta$=0.6
$\alpha$=1.7 & $\theta$=0.6
$\alpha$=1.8 & $\theta$=0.6
$\alpha$=1.9 & $\theta$=0.6
$\alpha$=2.0 & $\theta$=0.6
$\alpha$=2.1 & $\theta$=0.6

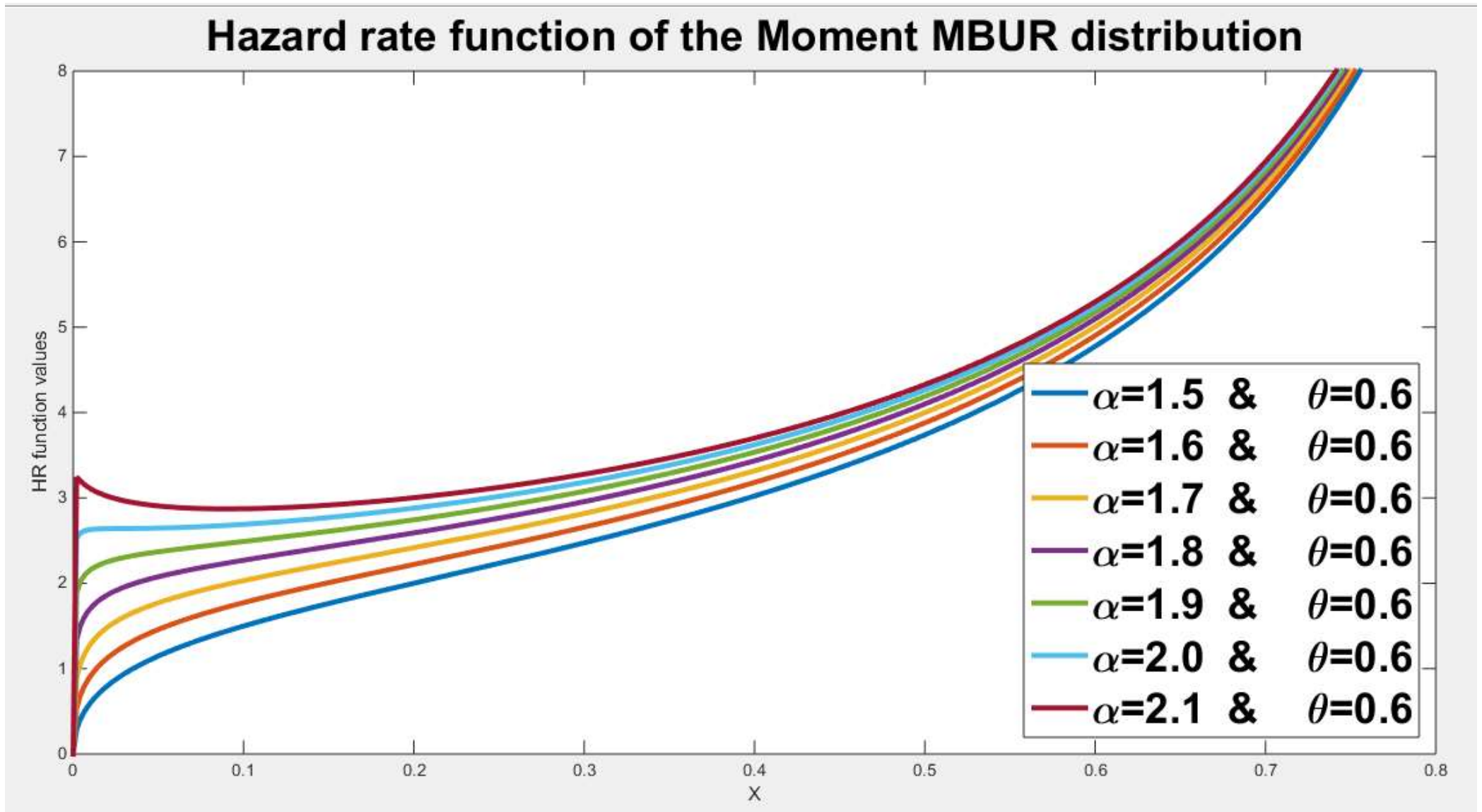

Hazard rate function of the Moment MBUR distribution
HR function values
0 1 2 3 4 5 6 7 8
X
0 0.1 0.2 0.3 0.4 0.5 0.6 0.7 0.8
$\alpha$=1.5 & $\theta$=0.6
$\alpha$=1.6 & $\theta$=0.6
$\alpha$=1.7 & $\theta$=0.6
$\alpha$=1.8 & $\theta$=0.6
$\alpha$=1.9 & $\theta$=0.6
$\alpha$=2.0 & $\theta$=0.6
$\alpha$=2.1 & $\theta$=0.6

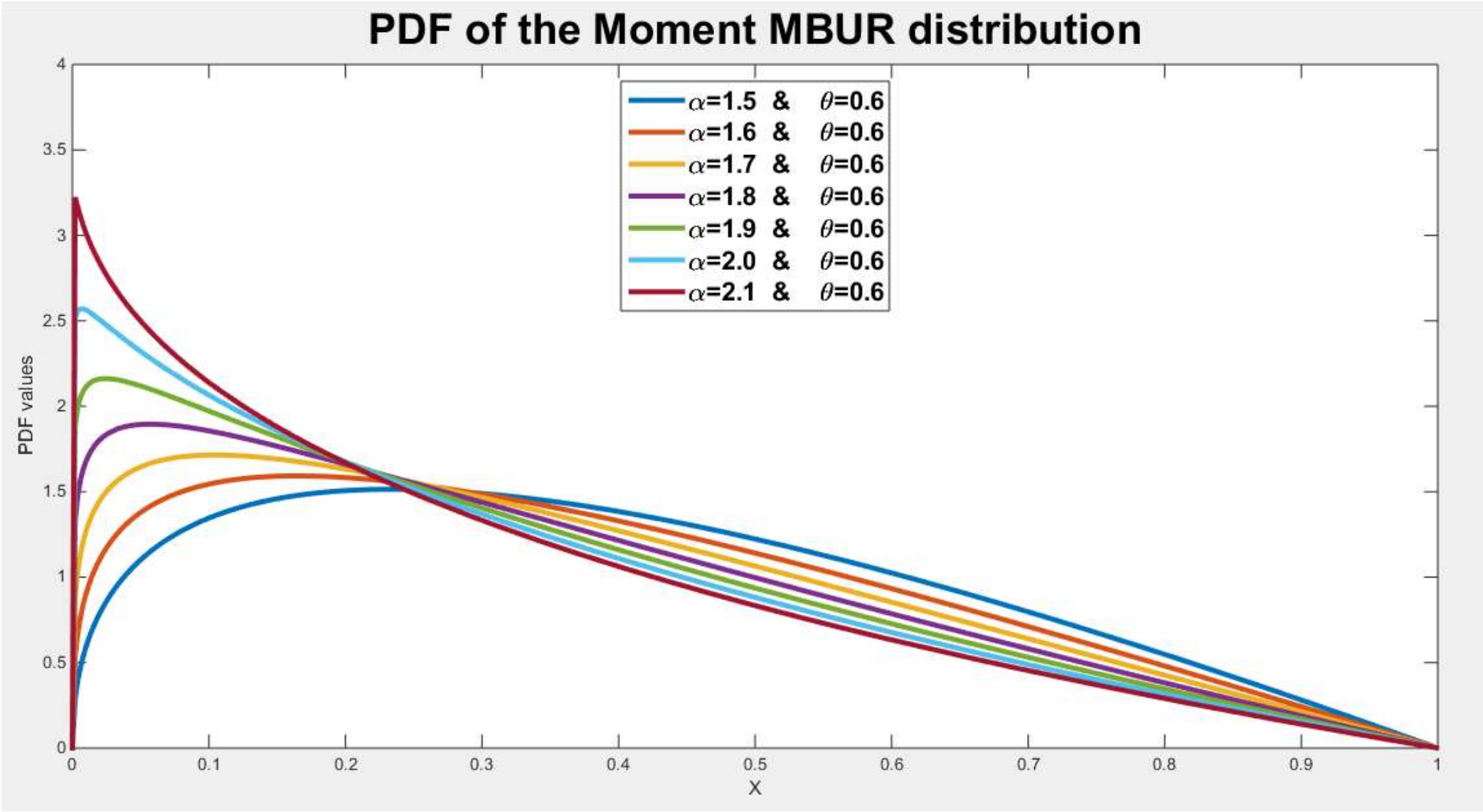

PDF of the Moment MBUR distribution
PDF values
0 0.5 1 1.5 2 2.5 3 3.5 4
X
0 0.1 0.2 0.3 0.4 0.5 0.6 0.7 0.8 0.9 1
$\alpha$=1.5 & $\theta$=0.6
$\alpha$=1.6 & $\theta$=0.6
$\alpha$=1.7 & $\theta$=0.6
$\alpha$=1.8 & $\theta$=0.6
$\alpha$=1.9 & $\theta$=0.6
$\alpha$=2.0 & $\theta$=0.6
$\alpha$=2.1 & $\theta$=0.6

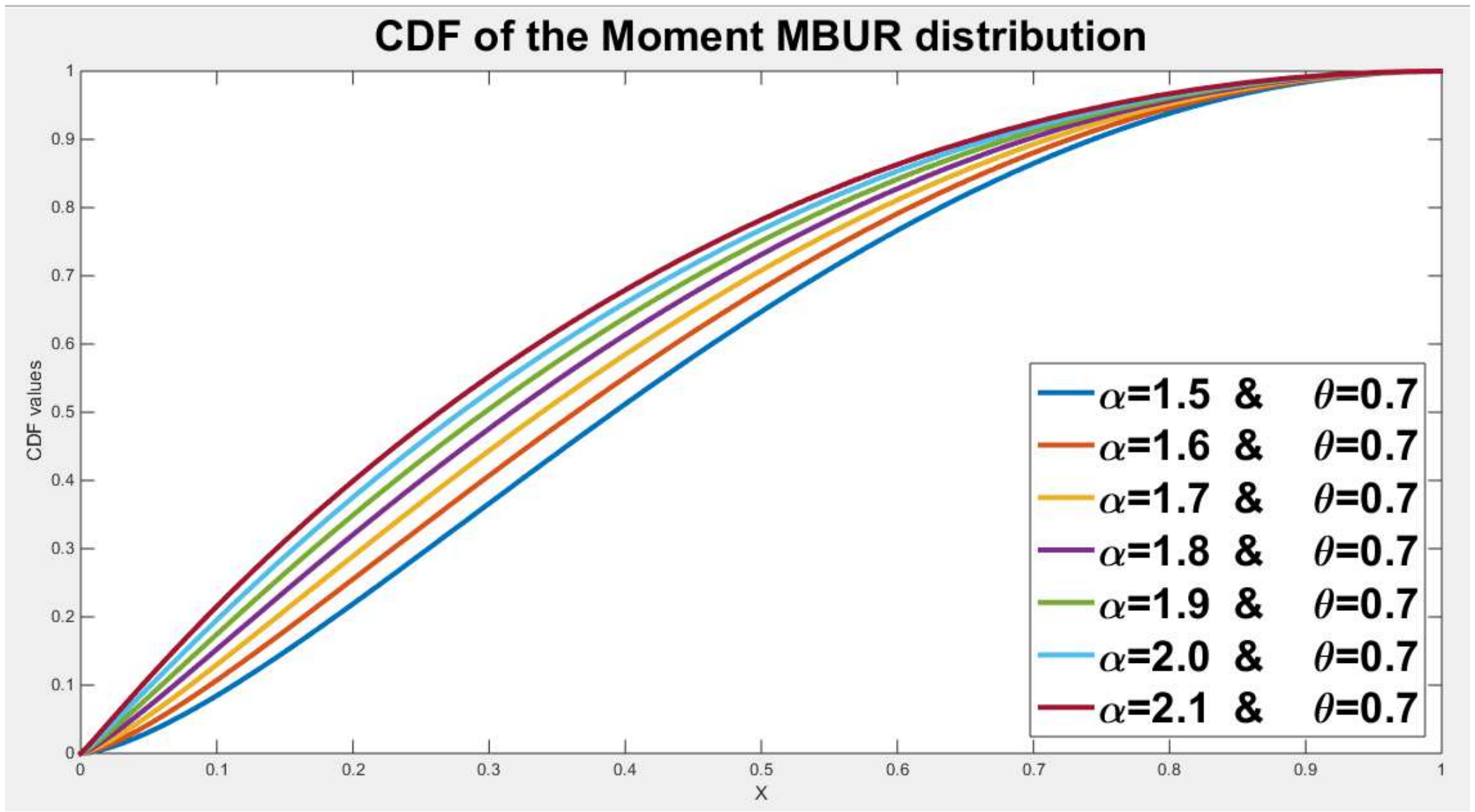

CDF of the Moment MBUR distribution
CDF values
X
α=1.5 & θ=0.7
α=1.6 & θ=0.7
α=1.7 & θ=0.7
α=1.8 & θ=0.7
α=1.9 & θ=0.7
α=2.0 & θ=0.7
α=2.1 & θ=0.7
0 0.1 0.2 0.3 0.4 0.5 0.6 0.7 0.8 0.9 1

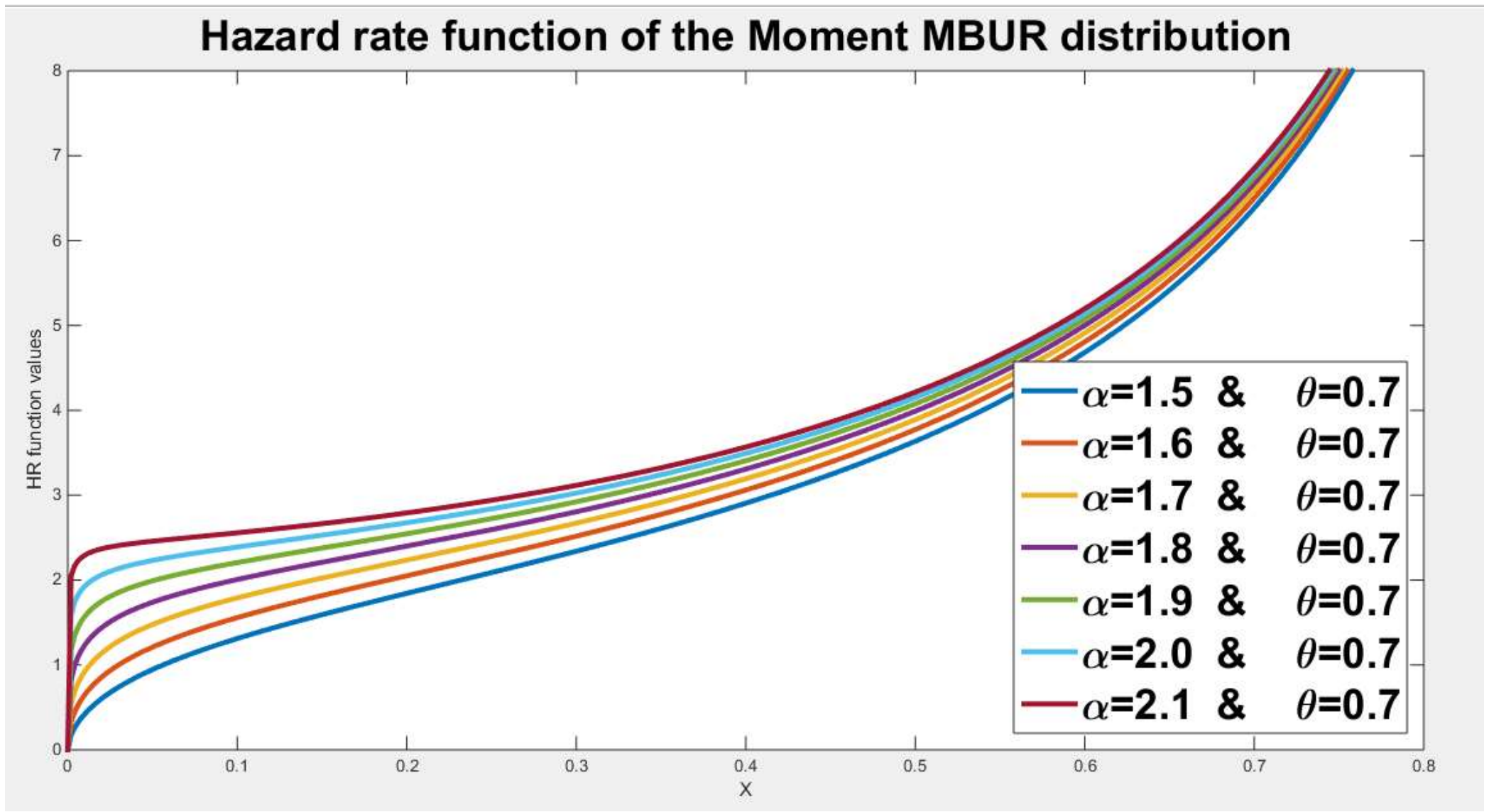

Hazard rate function of the Moment MBUR distribution
HR function values
X
α=1.5 & θ=0.7
α=1.6 & θ=0.7
α=1.7 & θ=0.7
α=1.8 & θ=0.7
α=1.9 & θ=0.7
α=2.0 & θ=0.7
α=2.1 & θ=0.7
0 1 2 3 4 5 6 7 8
0 0.1 0.2 0.3 0.4 0.5 0.6 0.7 0.8

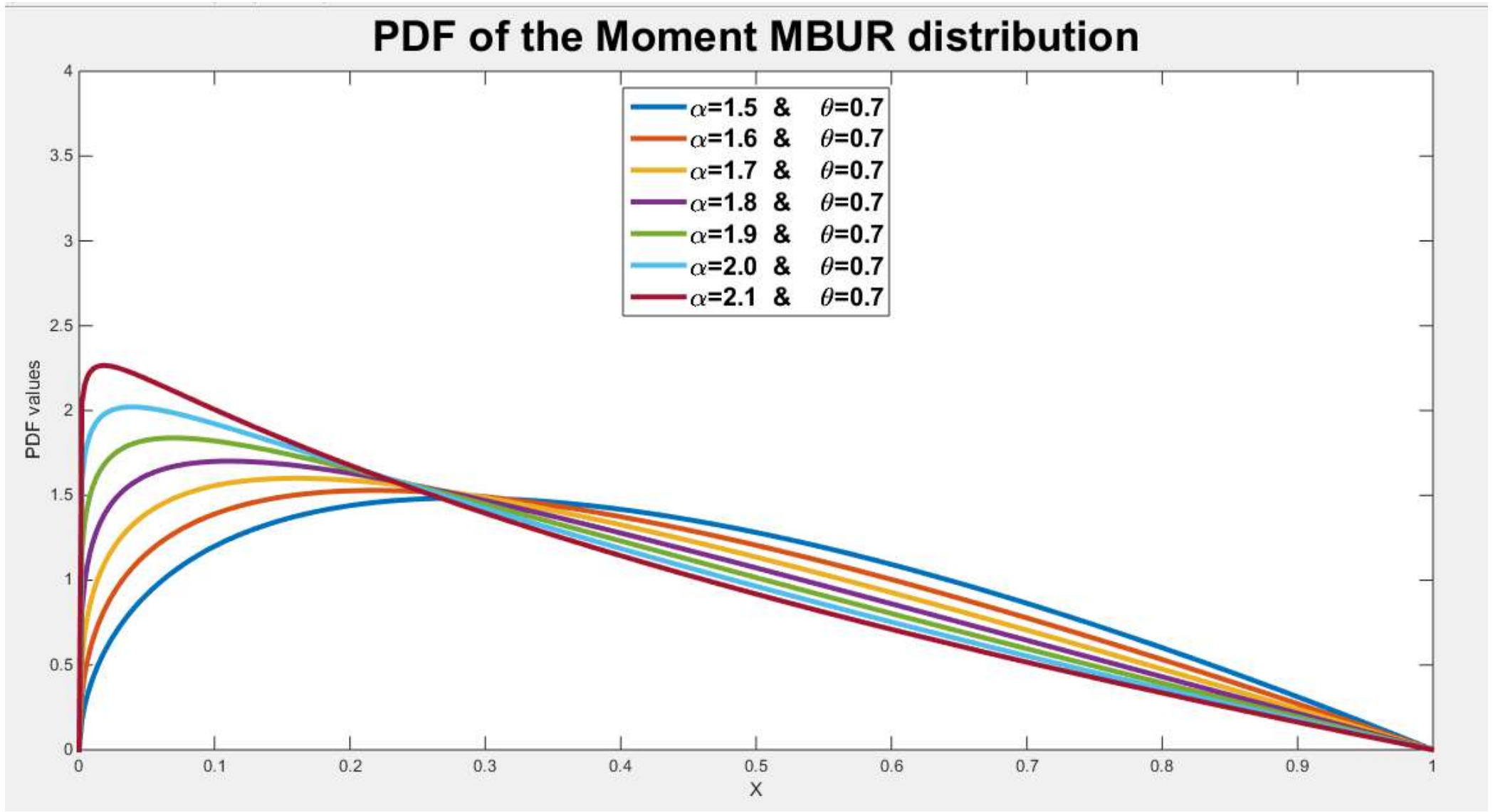

PDF of the Moment MBUR distribution
PDF values
X
α=1.5 & θ=0.7
α=1.6 & θ=0.7
α=1.7 & θ=0.7
α=1.8 & θ=0.7
α=1.9 & θ=0.7
α=2.0 & θ=0.7
α=2.1 & θ=0.7
0 0.5 1 1.5 2 2.5 3 3.5 4
0 0.1 0.2 0.3 0.4 0.5 0.6 0.7 0.8 0.9 1

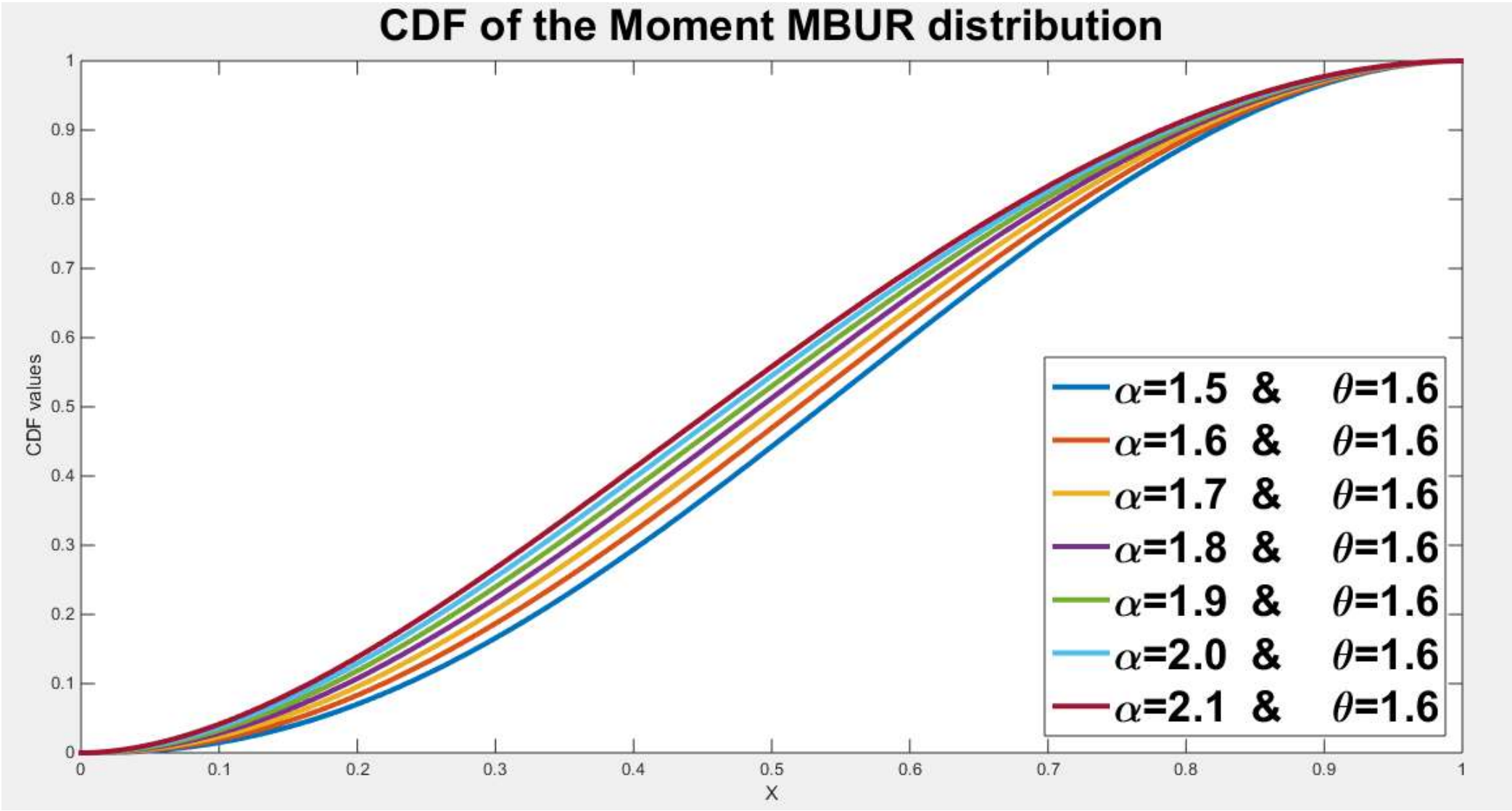

CDF of the Moment MBUR distribution
CDF values
X
α=1.5 & θ=1.6
α=1.6 & θ=1.6
α=1.7 & θ=1.6
α=1.8 & θ=1.6
α=1.9 & θ=1.6
α=2.0 & θ=1.6
α=2.1 & θ=1.6
0 0.1 0.2 0.3 0.4 0.5 0.6 0.7 0.8 0.9 1
0 0.1 0.2 0.3 0.4 0.5 0.6 0.7 0.8 0.9 1

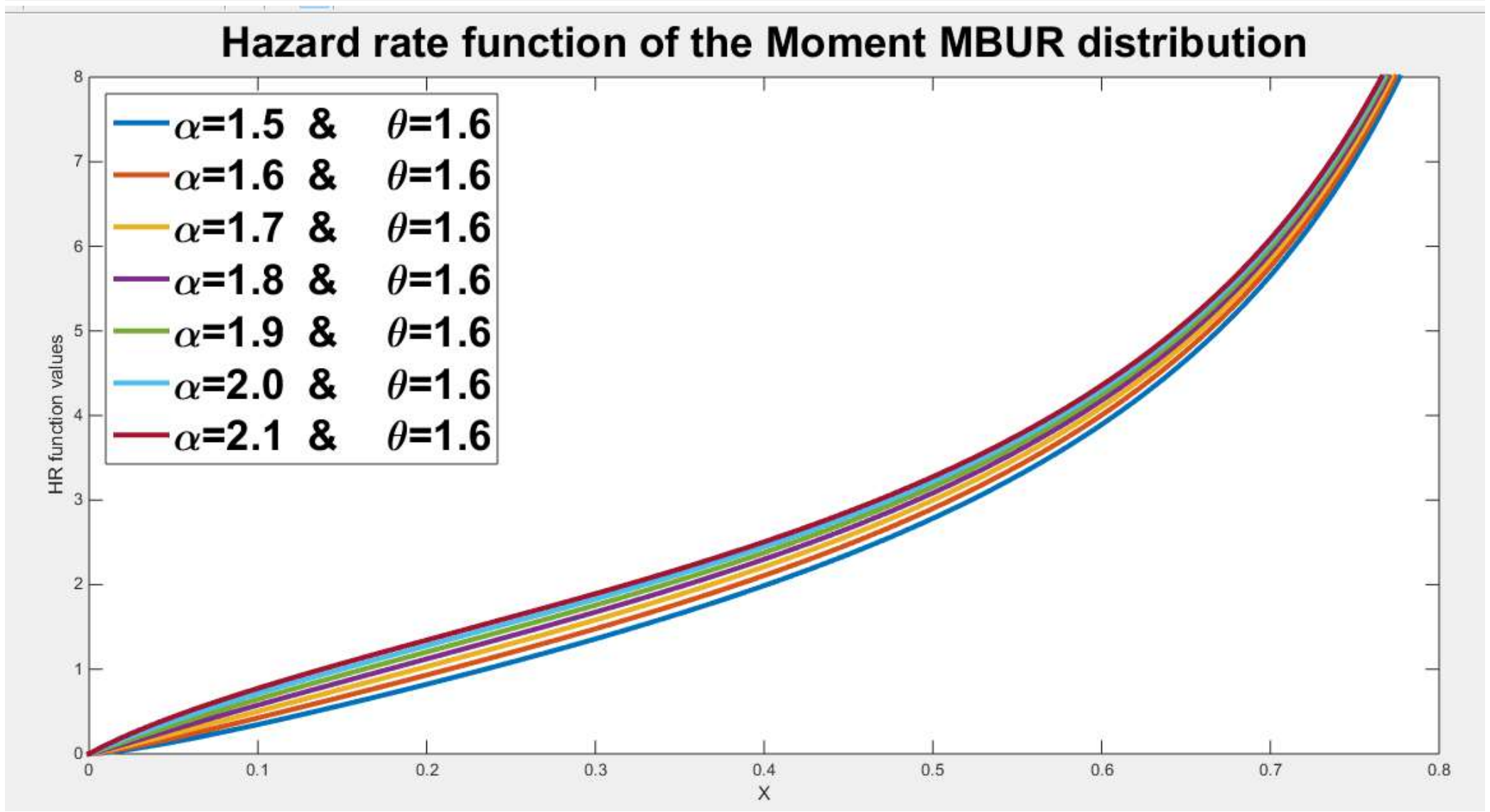

Hazard rate function of the Moment MBUR distribution
HR function values
X
α=1.5 & θ=1.6
α=1.6 & θ=1.6
α=1.7 & θ=1.6
α=1.8 & θ=1.6
α=1.9 & θ=1.6
α=2.0 & θ=1.6
α=2.1 & θ=1.6
0 1 2 3 4 5 6 7 8
0 0.1 0.2 0.3 0.4 0.5 0.6 0.7 0.8

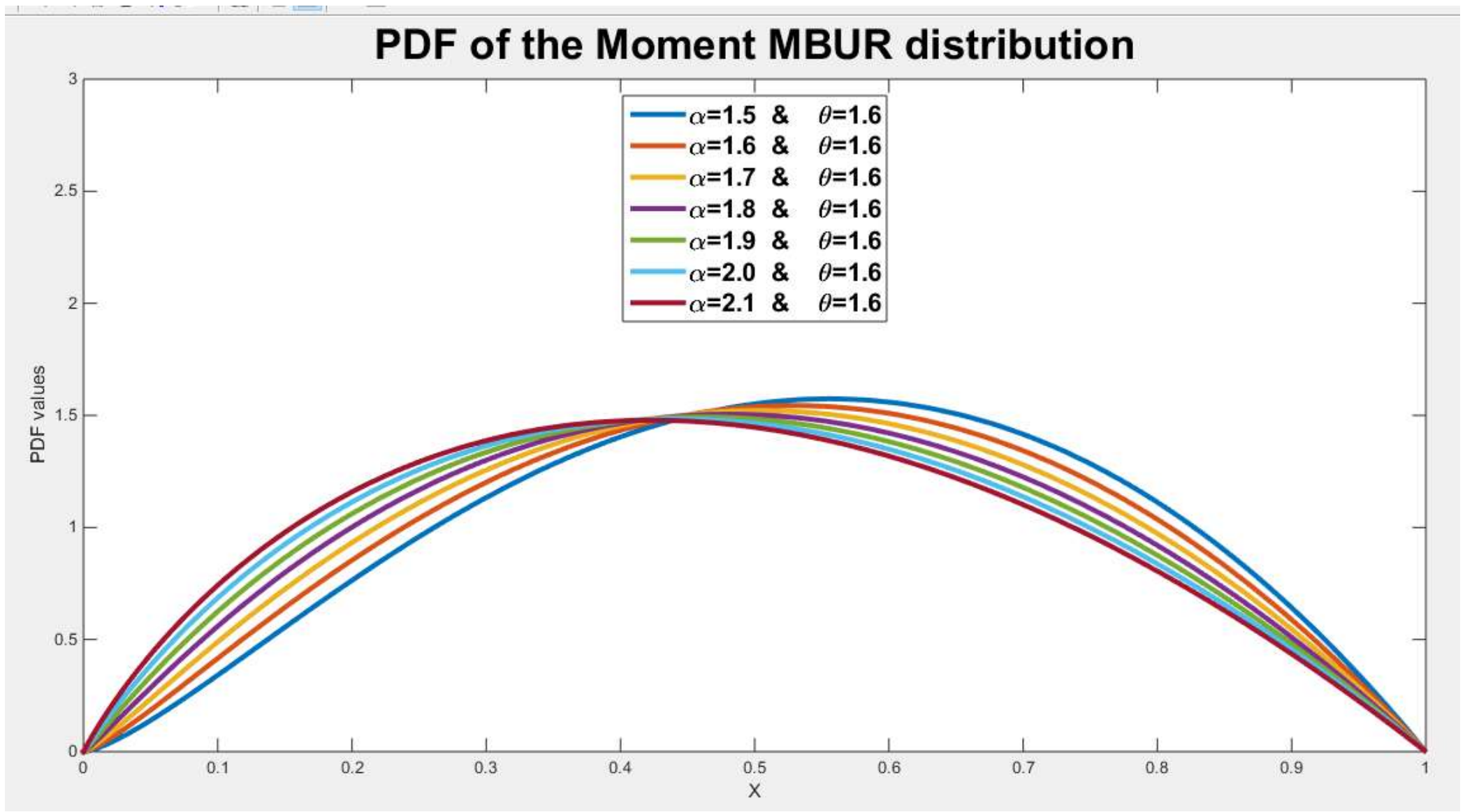

PDF of the Moment MBUR distribution
PDF values
X
α=1.5 & θ=1.6
α=1.6 & θ=1.6
α=1.7 & θ=1.6
α=1.8 & θ=1.6
α=1.9 & θ=1.6
α=2.0 & θ=1.6
α=2.1 & θ=1.6
0 0.5 1 1.5 2 2.5 3
0 0.1 0.2 0.3 0.4 0.5 0.6 0.7 0.8 0.9 1

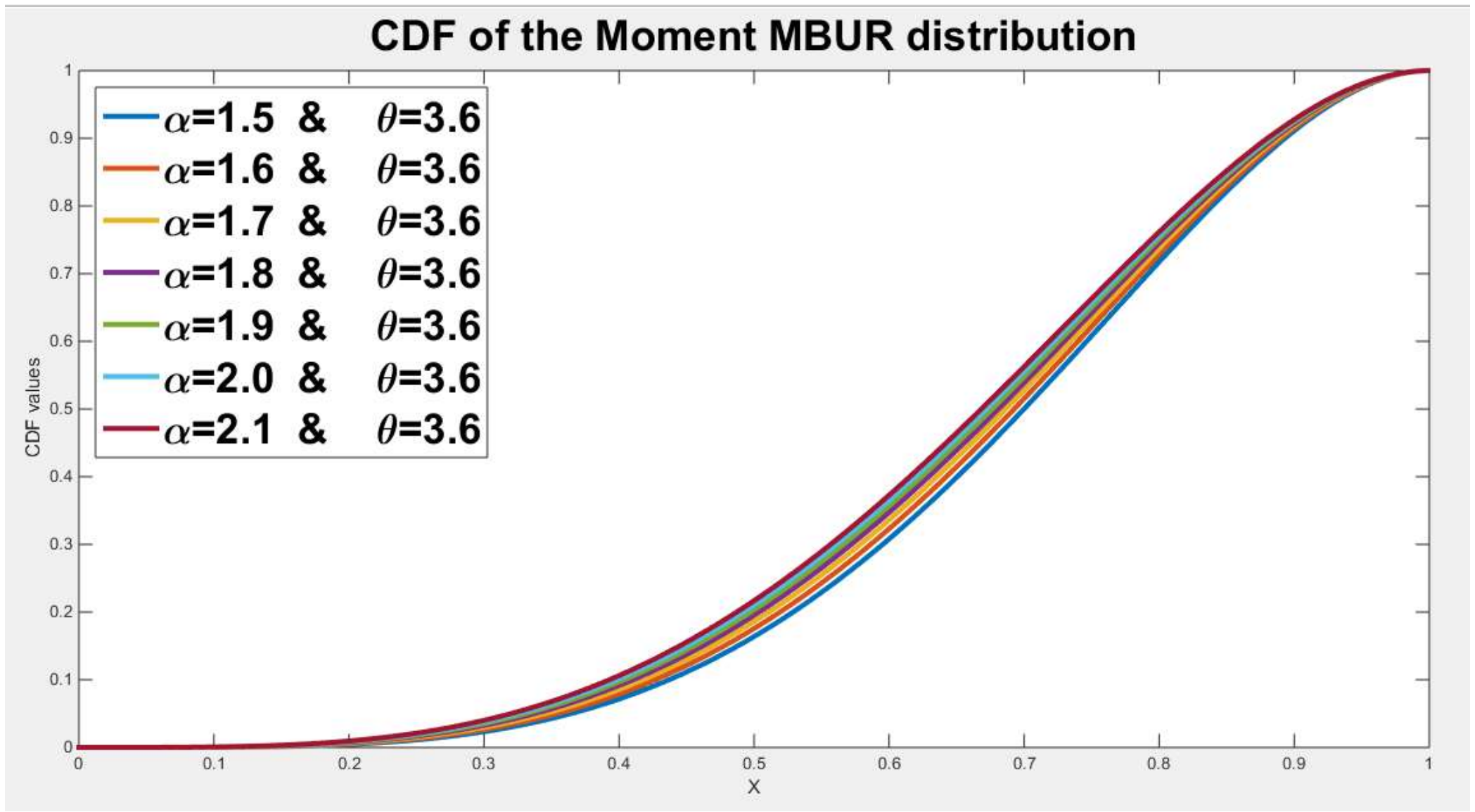

CDF of the Moment MBUR distribution
CDF values
X
α=1.5 & θ=3.6
α=1.6 & θ=3.6
α=1.7 & θ=3.6
α=1.8 & θ=3.6
α=1.9 & θ=3.6
α=2.0 & θ=3.6
α=2.1 & θ=3.6
0 0.1 0.2 0.3 0.4 0.5 0.6 0.7 0.8 0.9 1
0 0.1 0.2 0.3 0.4 0.5 0.6 0.7 0.8 0.9 1

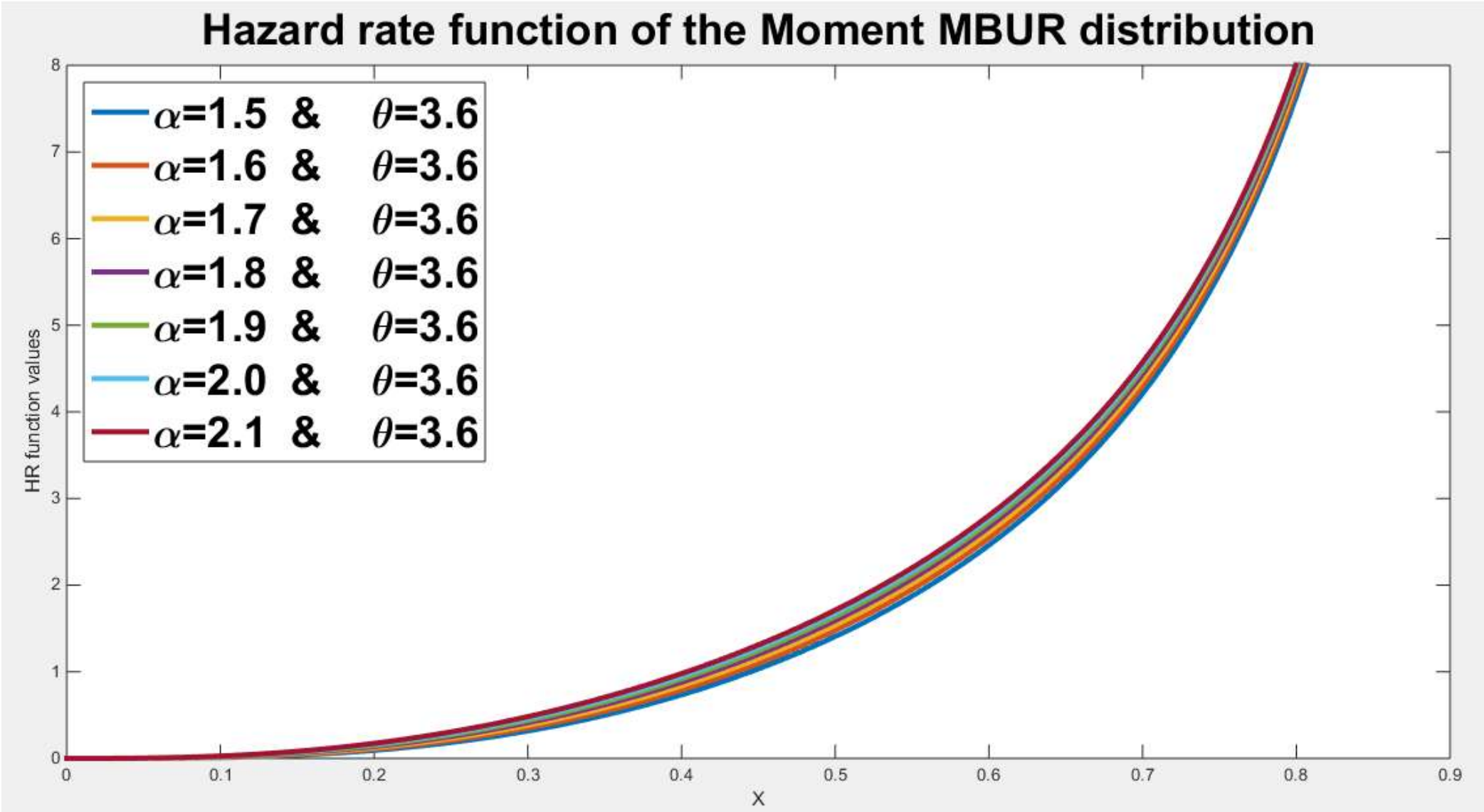

Hazard rate function of the Moment MBUR distribution
HR function values
X
α=1.5 & θ=3.6
α=1.6 & θ=3.6
α=1.7 & θ=3.6
α=1.8 & θ=3.6
α=1.9 & θ=3.6
α=2.0 & θ=3.6
α=2.1 & θ=3.6
0 1 2 3 4 5 6 7 8
0 0.1 0.2 0.3 0.4 0.5 0.6 0.7 0.8 0.9

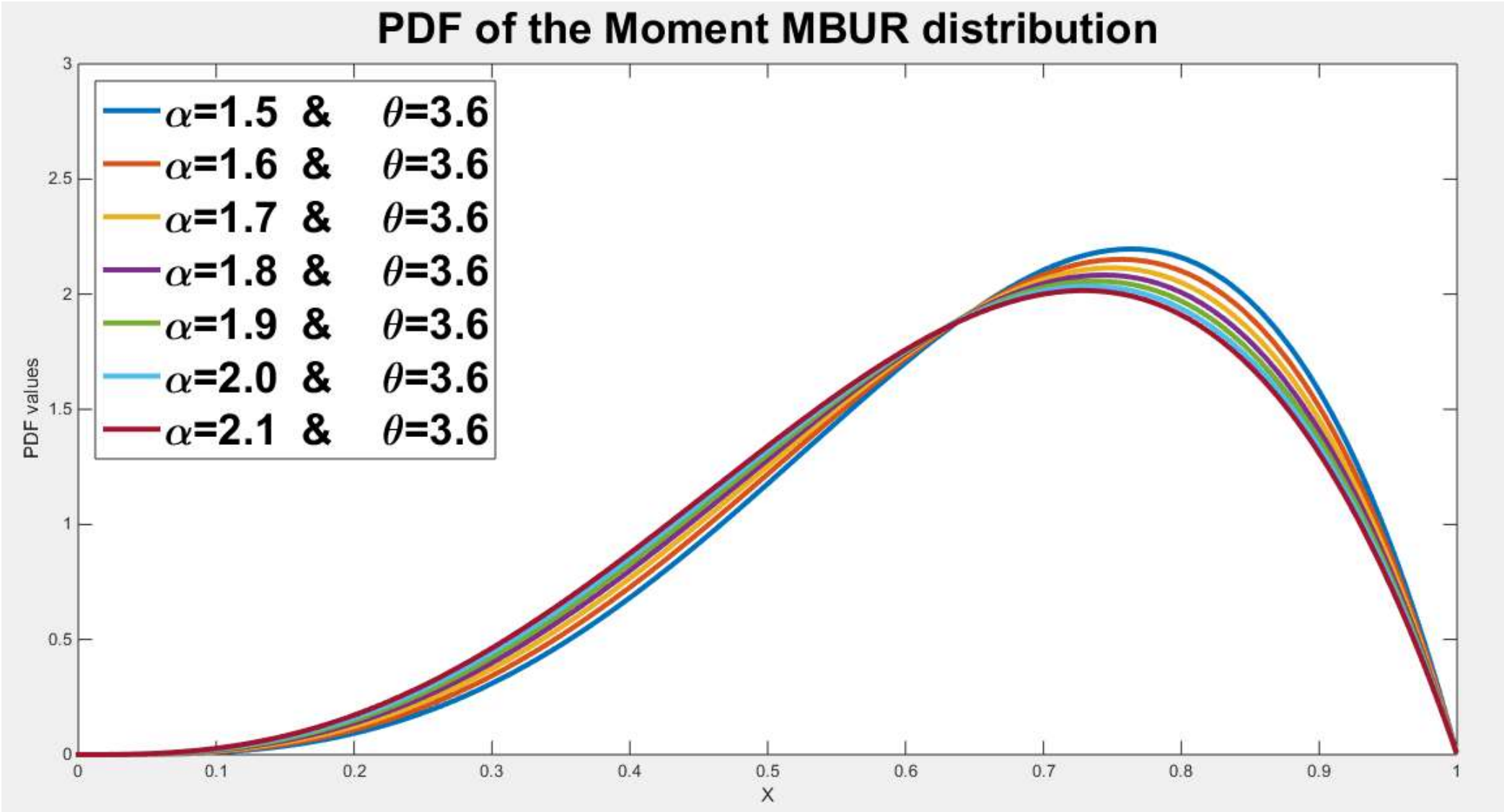

PDF of the Moment MBUR distribution
PDF values
X
α=1.5 & θ=3.6
α=1.6 & θ=3.6
α=1.7 & θ=3.6
α=1.8 & θ=3.6
α=1.9 & θ=3.6
α=2.0 & θ=3.6
α=2.1 & θ=3.6
0 0.5 1 1.5 2 2.5 3
0 0.1 0.2 0.3 0.4 0.5 0.6 0.7 0.8 0.9 1

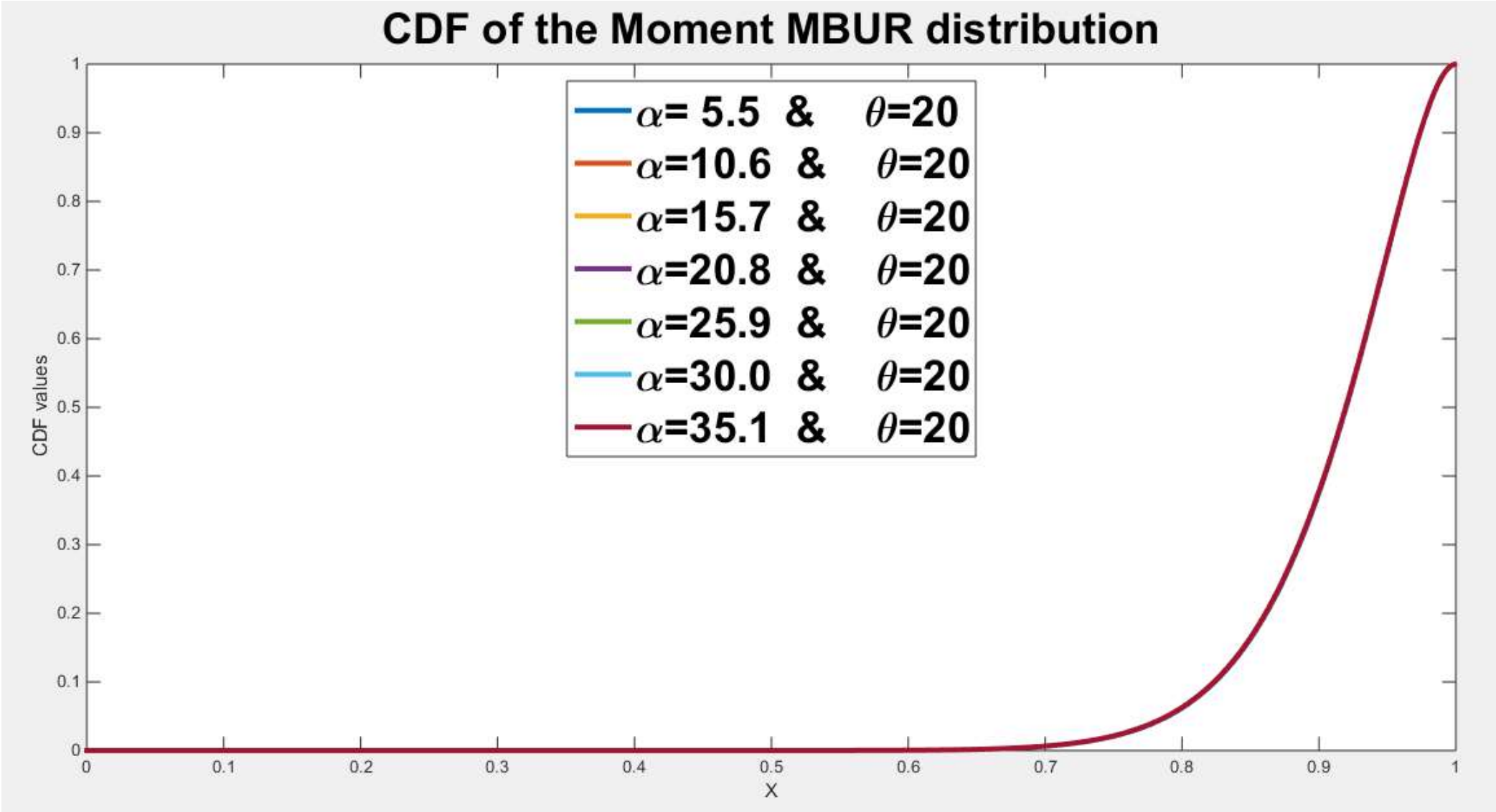

CDF of the Moment MBUR distribution
CDF values
X
$\alpha$= 5.5 & $\theta$=20
$\alpha$=10.6 & $\theta$=20
$\alpha$=15.7 & $\theta$=20
$\alpha$=20.8 & $\theta$=20
$\alpha$=25.9 & $\theta$=20
$\alpha$=30.0 & $\theta$=20
$\alpha$=35.1 & $\theta$=20

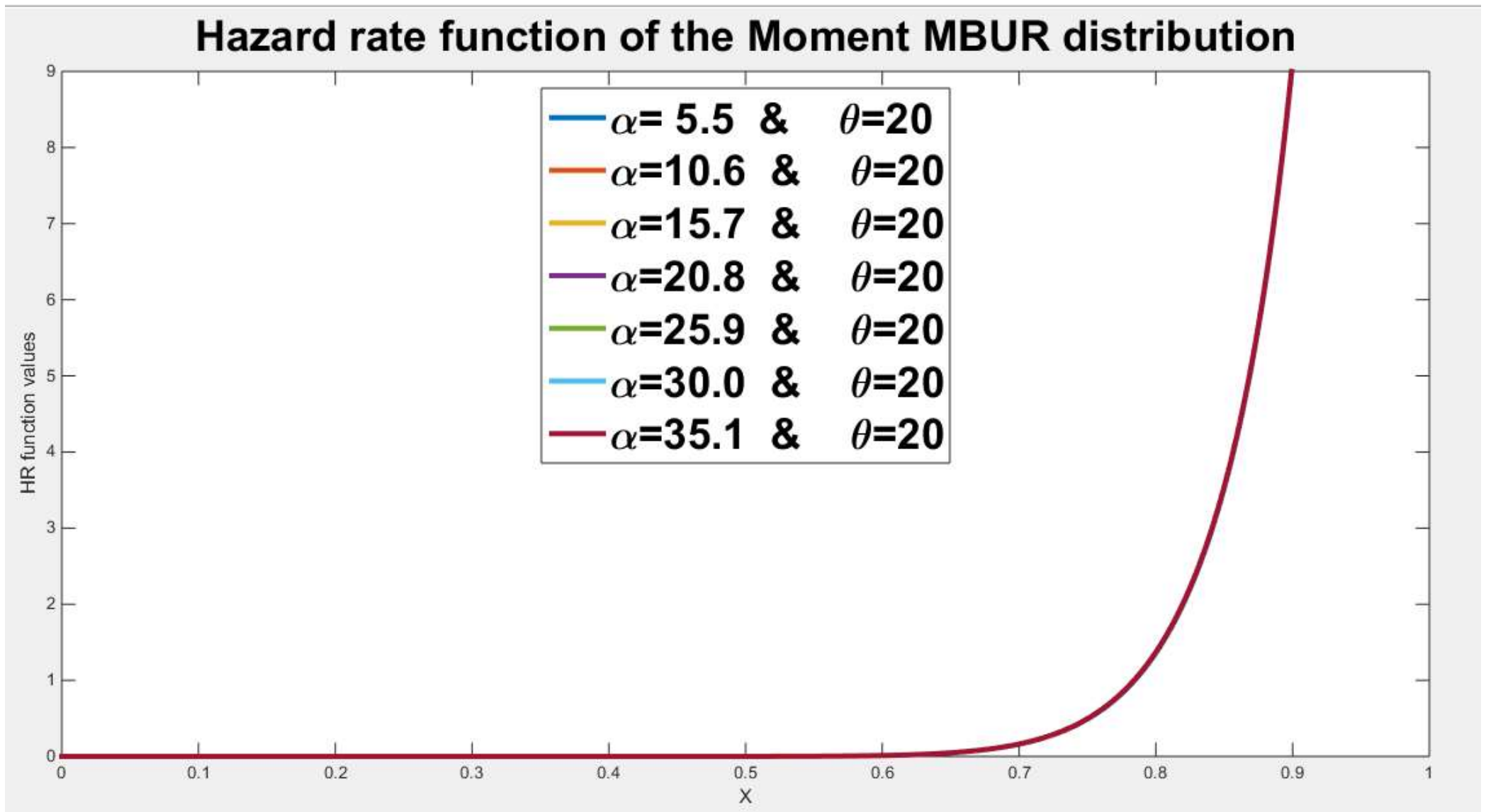

Hazard rate function of the Moment MBUR distribution
HR function values
X
$\alpha$= 5.5 & $\theta$=20
$\alpha$=10.6 & $\theta$=20
$\alpha$=15.7 & $\theta$=20
$\alpha$=20.8 & $\theta$=20
$\alpha$=25.9 & $\theta$=20
$\alpha$=30.0 & $\theta$=20
$\alpha$=35.1 & $\theta$=20

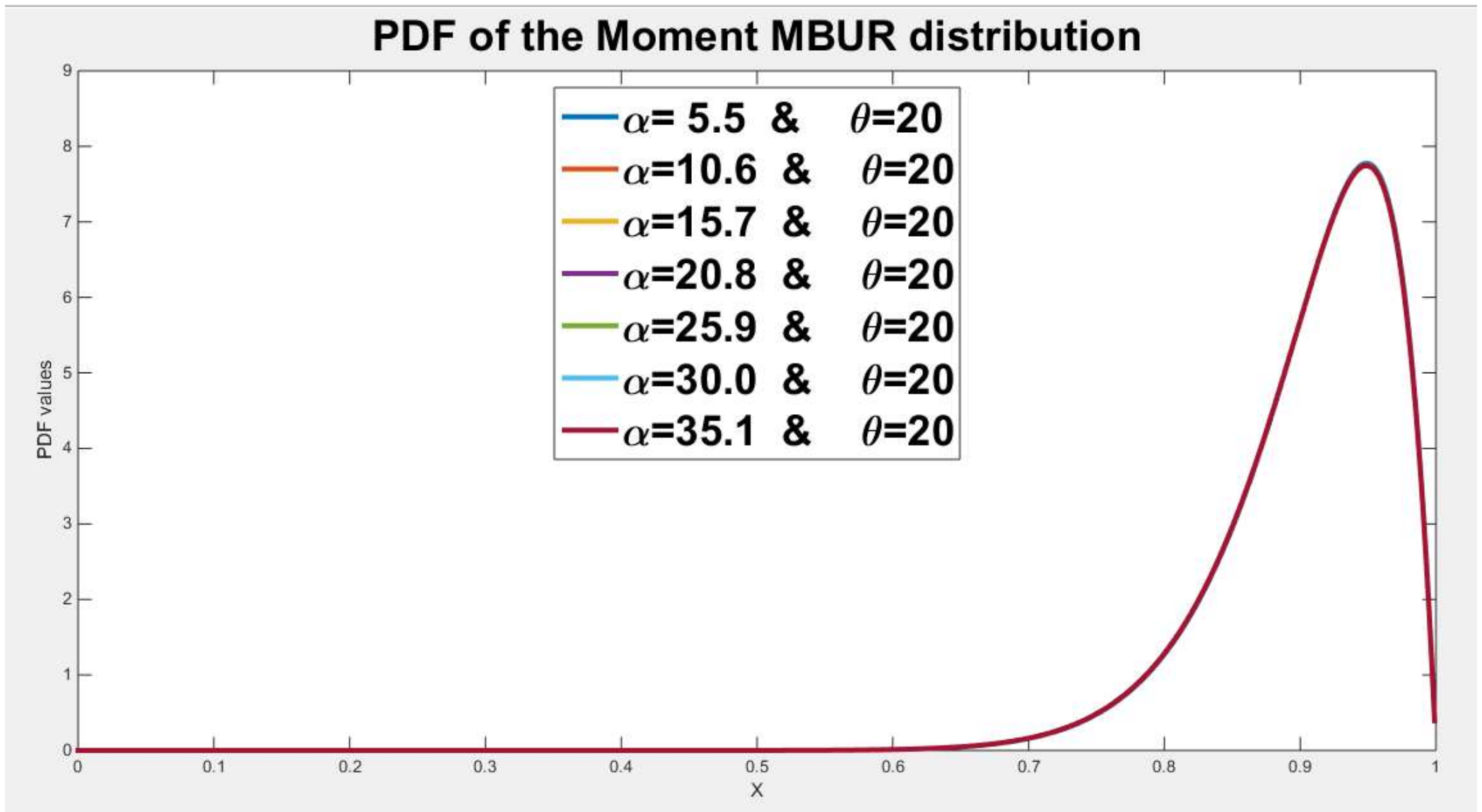

PDF of the Moment MBUR distribution
PDF values
X
$\alpha$= 5.5 & $\theta$=20
$\alpha$=10.6 & $\theta$=20
$\alpha$=15.7 & $\theta$=20
$\alpha$=20.8 & $\theta$=20
$\alpha$=25.9 & $\theta$=20
$\alpha$=30.0 & $\theta$=20
$\alpha$=35.1 & $\theta$=20

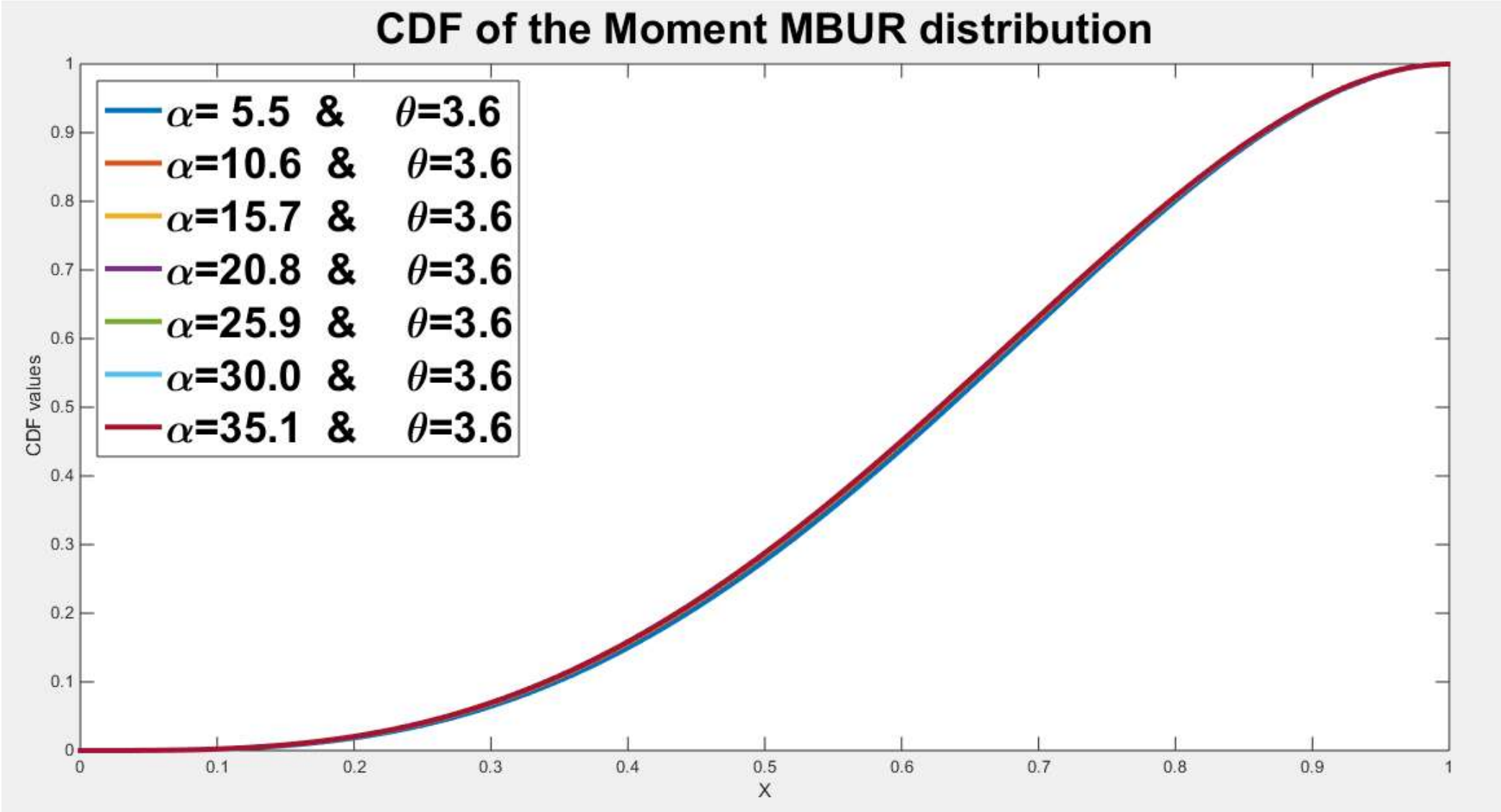

CDF of the Moment MBUR distribution
CDF values
X
$\alpha$= 5.5 & $\theta$=3.6
$\alpha$=10.6 & $\theta$=3.6
$\alpha$=15.7 & $\theta$=3.6
$\alpha$=20.8 & $\theta$=3.6
$\alpha$=25.9 & $\theta$=3.6
$\alpha$=30.0 & $\theta$=3.6
$\alpha$=35.1 & $\theta$=3.6
0 0.1 0.2 0.3 0.4 0.5 0.6 0.7 0.8 0.9 1
0 0.1 0.2 0.3 0.4 0.5 0.6 0.7 0.8 0.9 1

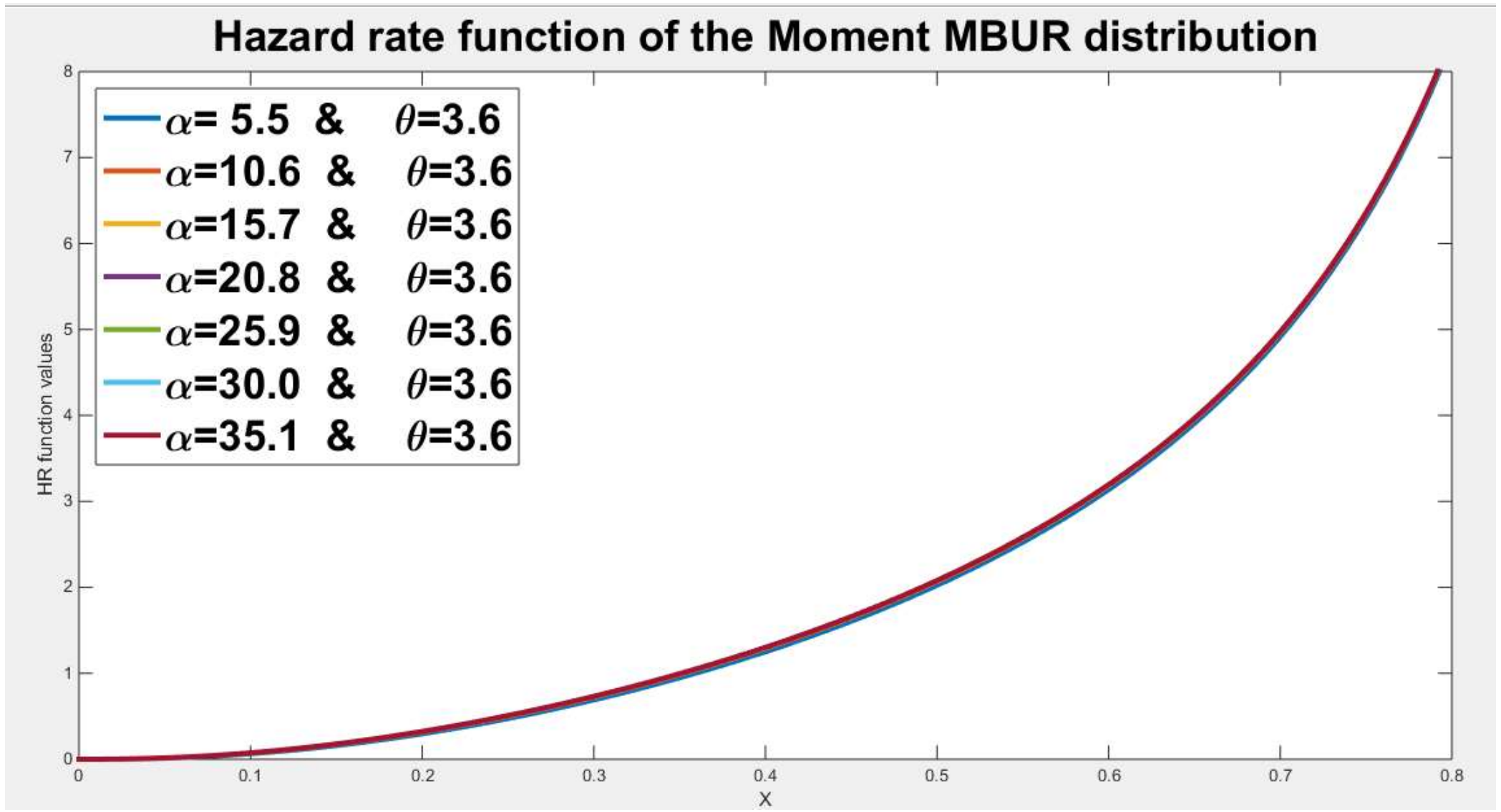

Hazard rate function of the Moment MBUR distribution
HR function values
X
$\alpha$= 5.5 & $\theta$=3.6
$\alpha$=10.6 & $\theta$=3.6
$\alpha$=15.7 & $\theta$=3.6
$\alpha$=20.8 & $\theta$=3.6
$\alpha$=25.9 & $\theta$=3.6
$\alpha$=30.0 & $\theta$=3.6
$\alpha$=35.1 & $\theta$=3.6
0 1 2 3 4 5 6 7 8
0 0.1 0.2 0.3 0.4 0.5 0.6 0.7 0.8

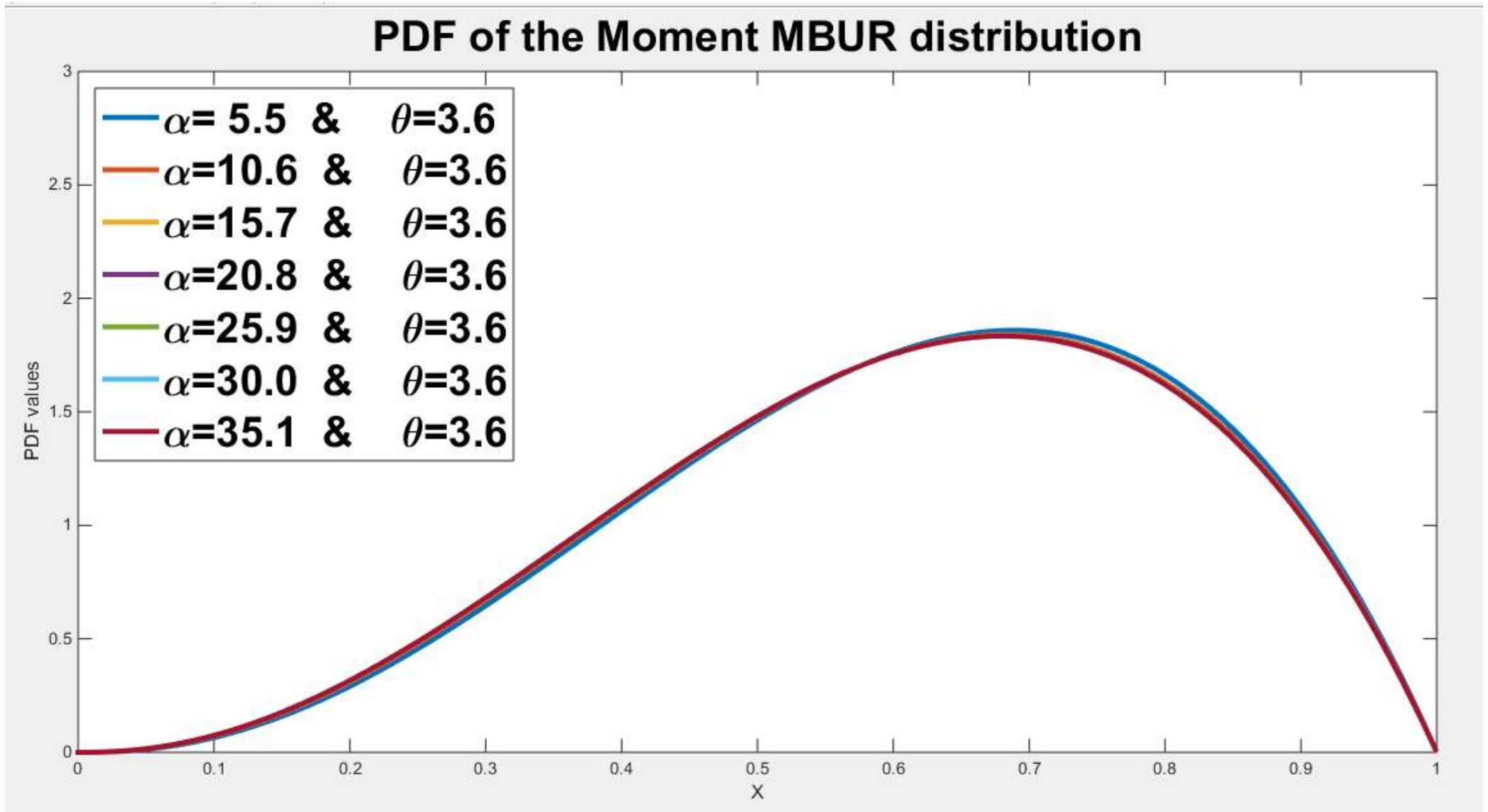

PDF of the Moment MBUR distribution
PDF values
X
$\alpha$= 5.5 & $\theta$=3.6
$\alpha$=10.6 & $\theta$=3.6
$\alpha$=15.7 & $\theta$=3.6
$\alpha$=20.8 & $\theta$=3.6
$\alpha$=25.9 & $\theta$=3.6
$\alpha$=30.0 & $\theta$=3.6
$\alpha$=35.1 & $\theta$=3.6
0 0.5 1 1.5 2 2.5 3
0 0.1 0.2 0.3 0.4 0.5 0.6 0.7 0.8 0.9 1

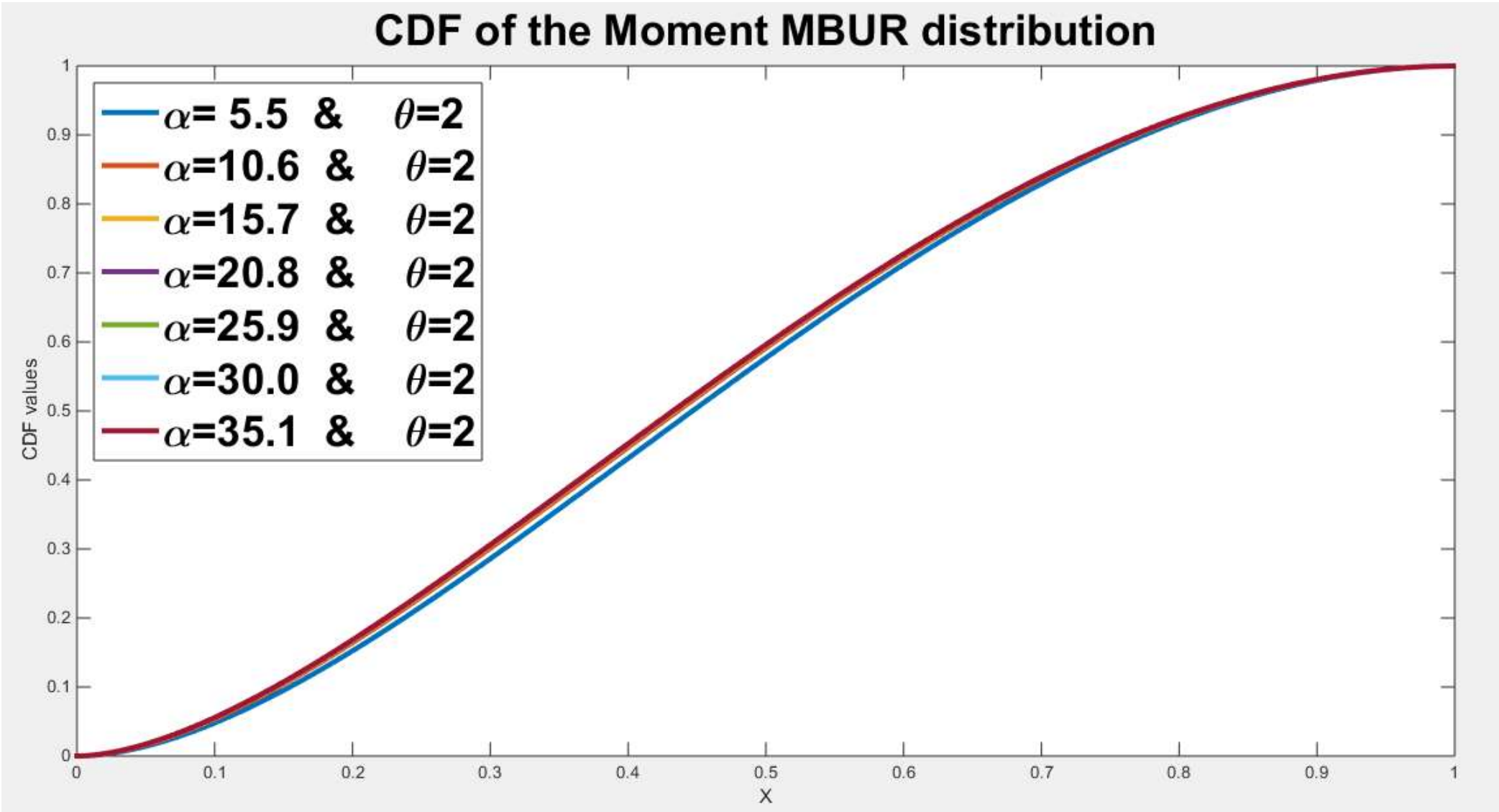

CDF of the Moment MBUR distribution
CDF values
X
α= 5.5 & θ=2
α=10.6 & θ=2
α=15.7 & θ=2
α=20.8 & θ=2
α=25.9 & θ=2
α=30.0 & θ=2
α=35.1 & θ=2
0 0.1 0.2 0.3 0.4 0.5 0.6 0.7 0.8 0.9 1

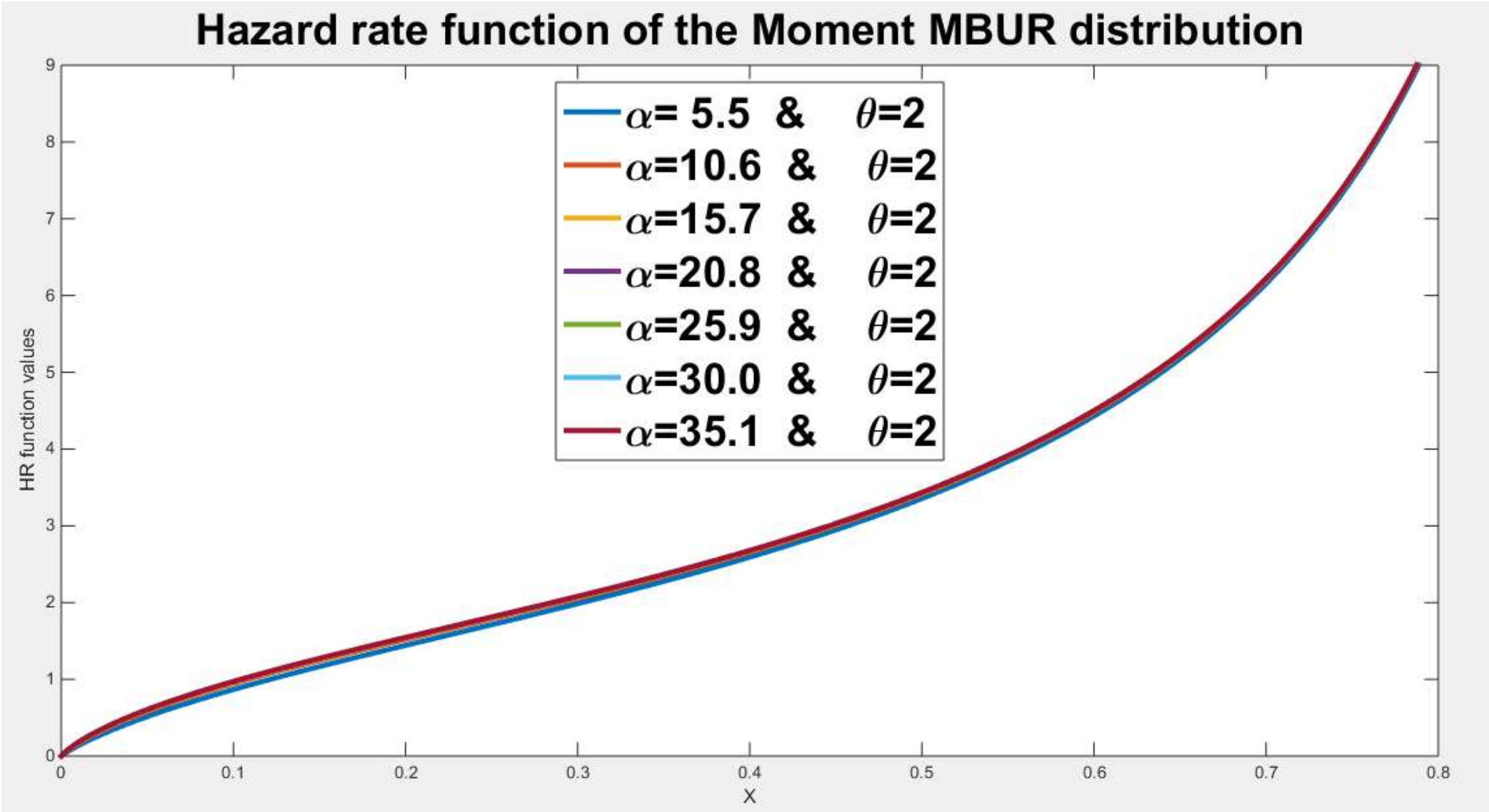

Hazard rate function of the Moment MBUR distribution
HR function values
X
α= 5.5 & θ=2
α=10.6 & θ=2
α=15.7 & θ=2
α=20.8 & θ=2
α=25.9 & θ=2
α=30.0 & θ=2
α=35.1 & θ=2
0 1 2 3 4 5 6 7 8 9
0 0.1 0.2 0.3 0.4 0.5 0.6 0.7 0.8

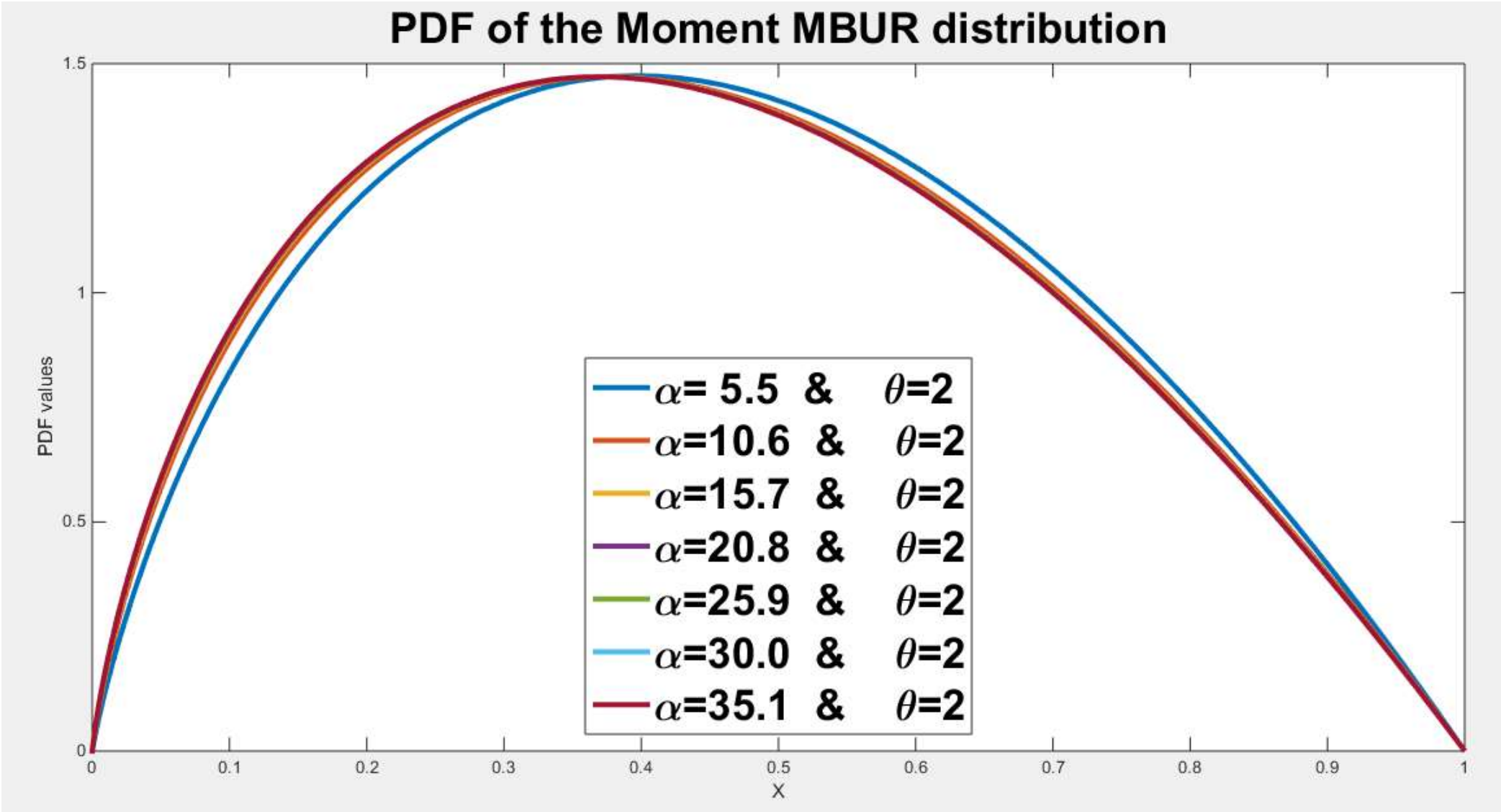

PDF of the Moment MBUR distribution
PDF values
X
α= 5.5 & θ=2
α=10.6 & θ=2
α=15.7 & θ=2
α=20.8 & θ=2
α=25.9 & θ=2
α=30.0 & θ=2
α=35.1 & θ=2
0 0.5 1 1.5
0 0.1 0.2 0.3 0.4 0.5 0.6 0.7 0.8 0.9 1

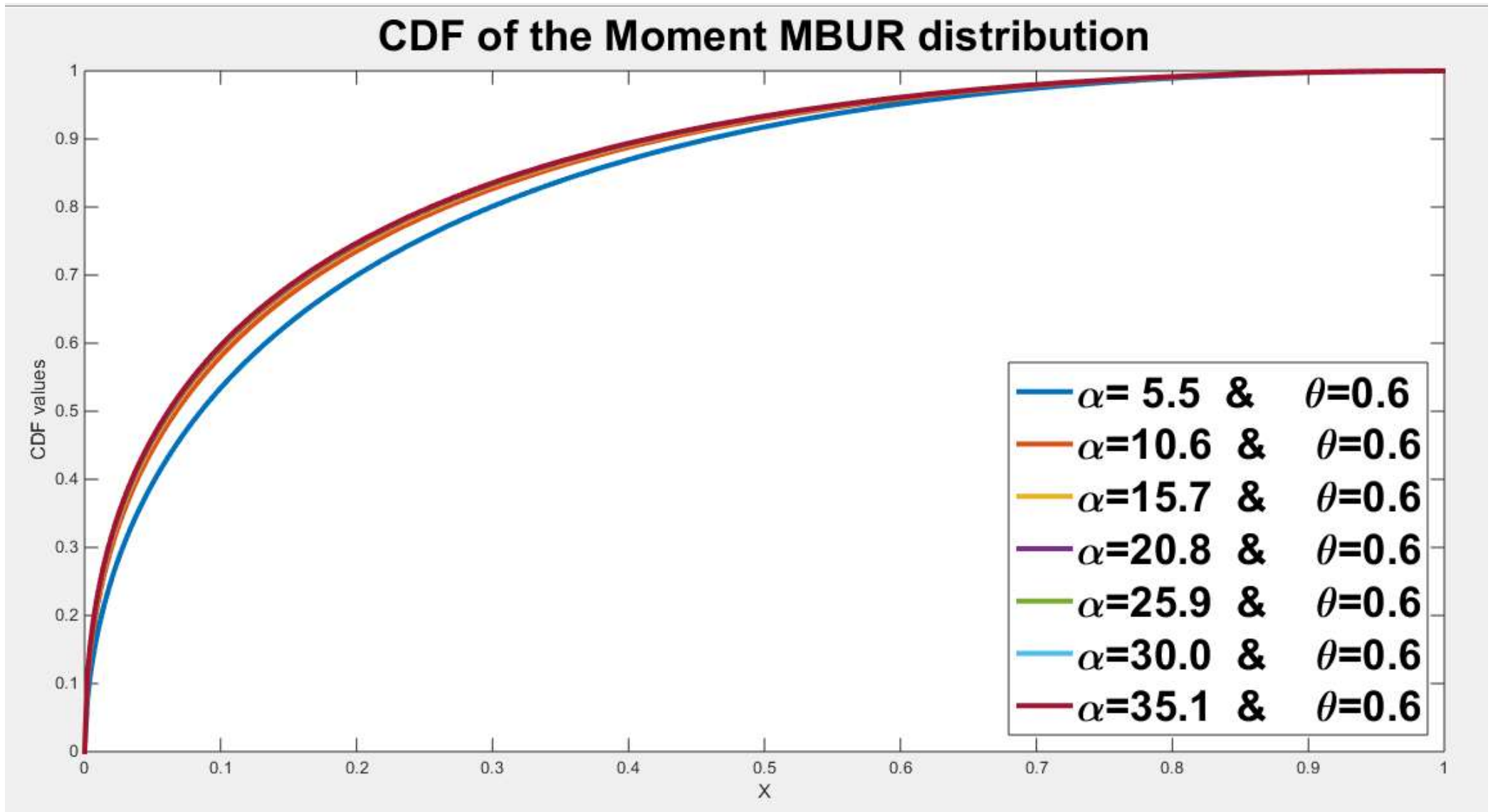

CDF of the Moment MBUR distribution
CDF values
0 0.1 0.2 0.3 0.4 0.5 0.6 0.7 0.8 0.9 1
$\alpha$= 5.5 & $\theta$=0.6
$\alpha$=10.6 & $\theta$=0.6
$\alpha$=15.7 & $\theta$=0.6
$\alpha$=20.8 & $\theta$=0.6
$\alpha$=25.9 & $\theta$=0.6
$\alpha$=30.0 & $\theta$=0.6
$\alpha$=35.1 & $\theta$=0.6
0 0.1 0.2 0.3 0.4 0.5 0.6 0.7 0.8 0.9 1
X

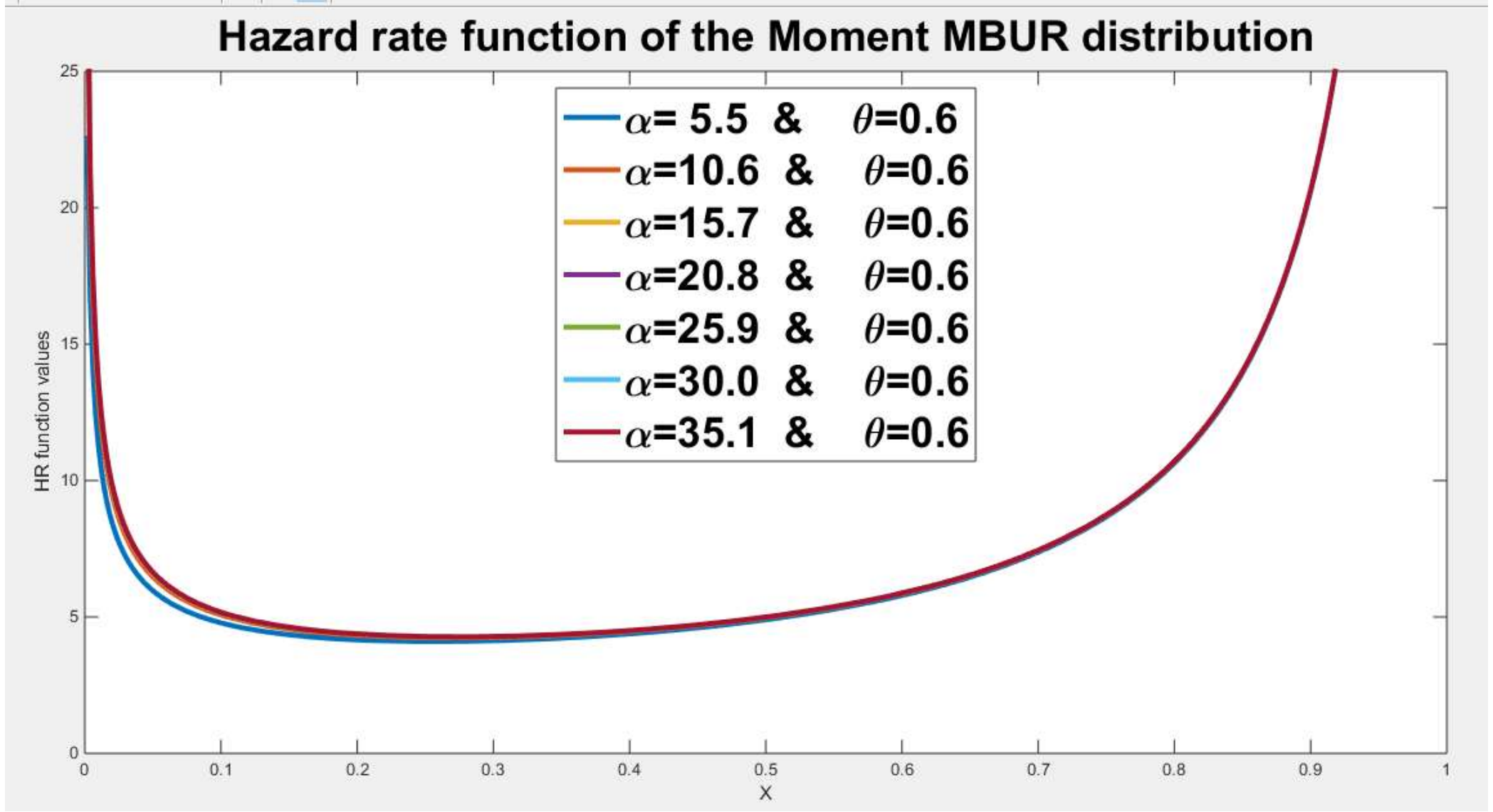

Hazard rate function of the Moment MBUR distribution
HR function values
0 5 10 15 20 25
$\alpha$= 5.5 & $\theta$=0.6
$\alpha$=10.6 & $\theta$=0.6
$\alpha$=15.7 & $\theta$=0.6
$\alpha$=20.8 & $\theta$=0.6
$\alpha$=25.9 & $\theta$=0.6
$\alpha$=30.0 & $\theta$=0.6
$\alpha$=35.1 & $\theta$=0.6
0 0.1 0.2 0.3 0.4 0.5 0.6 0.7 0.8 0.9 1
X

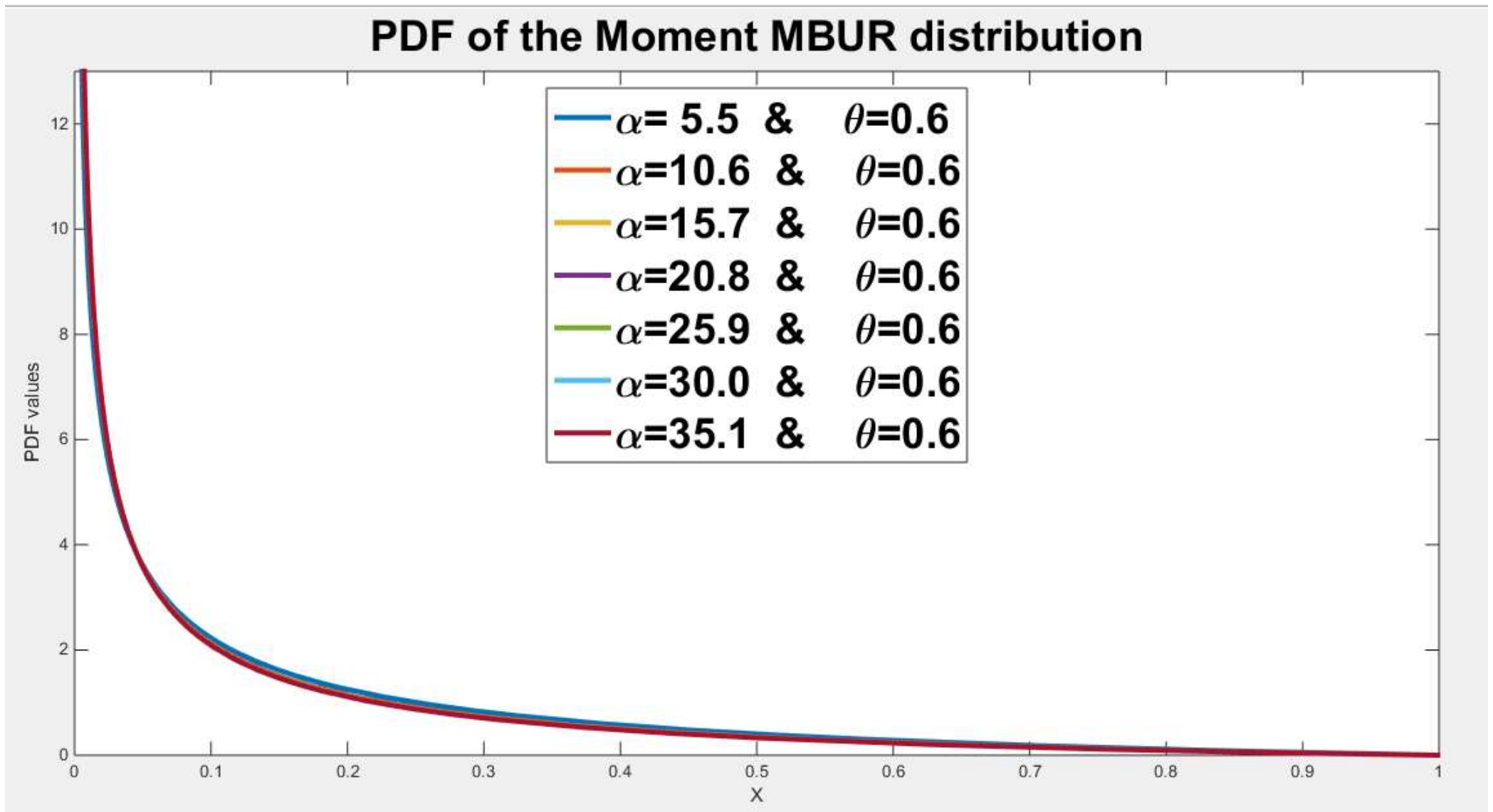

PDF of the Moment MBUR distribution
PDF values
0 2 4 6 8 10 12
$\alpha$= 5.5 & $\theta$=0.6
$\alpha$=10.6 & $\theta$=0.6
$\alpha$=15.7 & $\theta$=0.6
$\alpha$=20.8 & $\theta$=0.6
$\alpha$=25.9 & $\theta$=0.6
$\alpha$=30.0 & $\theta$=0.6
$\alpha$=35.1 & $\theta$=0.6
0 0.1 0.2 0.3 0.4 0.5 0.6 0.7 0.8 0.9 1
X

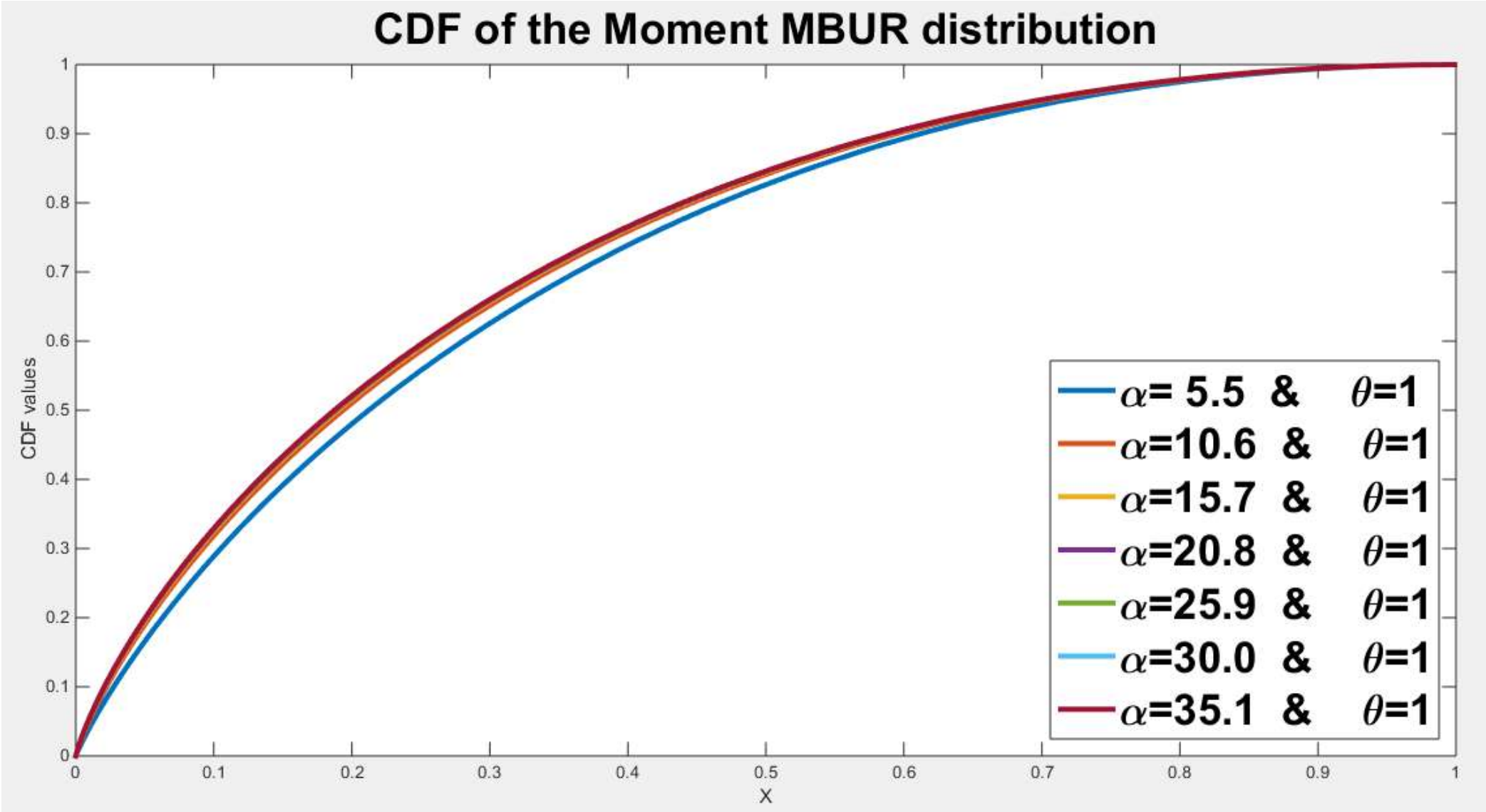

CDF of the Moment MBUR distribution
CDF values
X
α= 5.5 & θ=1
α=10.6 & θ=1
α=15.7 & θ=1
α=20.8 & θ=1
α=25.9 & θ=1
α=30.0 & θ=1
α=35.1 & θ=1

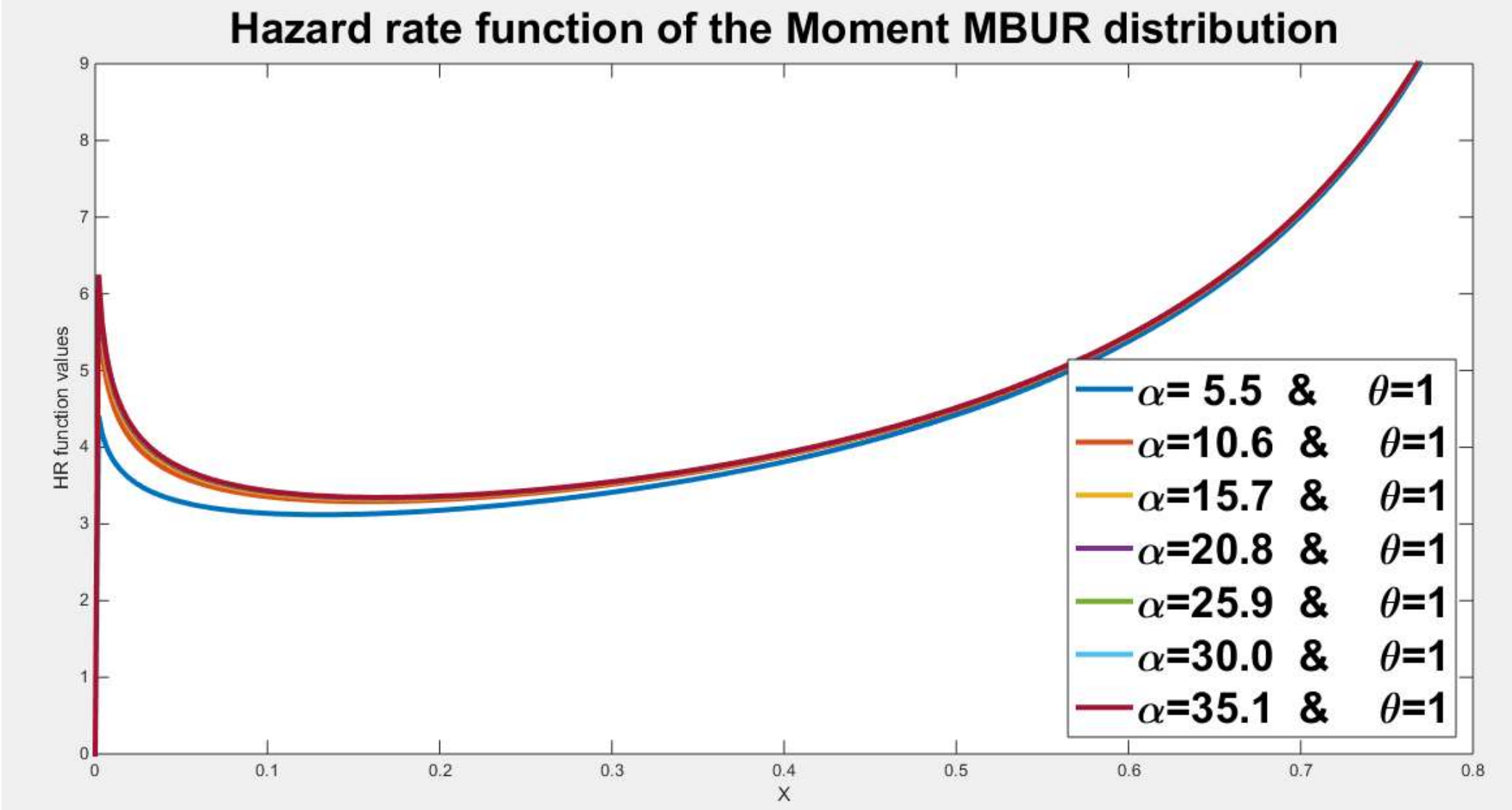

Hazard rate function of the Moment MBUR distribution
HR function values
X
α= 5.5 & θ=1
α=10.6 & θ=1
α=15.7 & θ=1
α=20.8 & θ=1
α=25.9 & θ=1
α=30.0 & θ=1
α=35.1 & θ=1

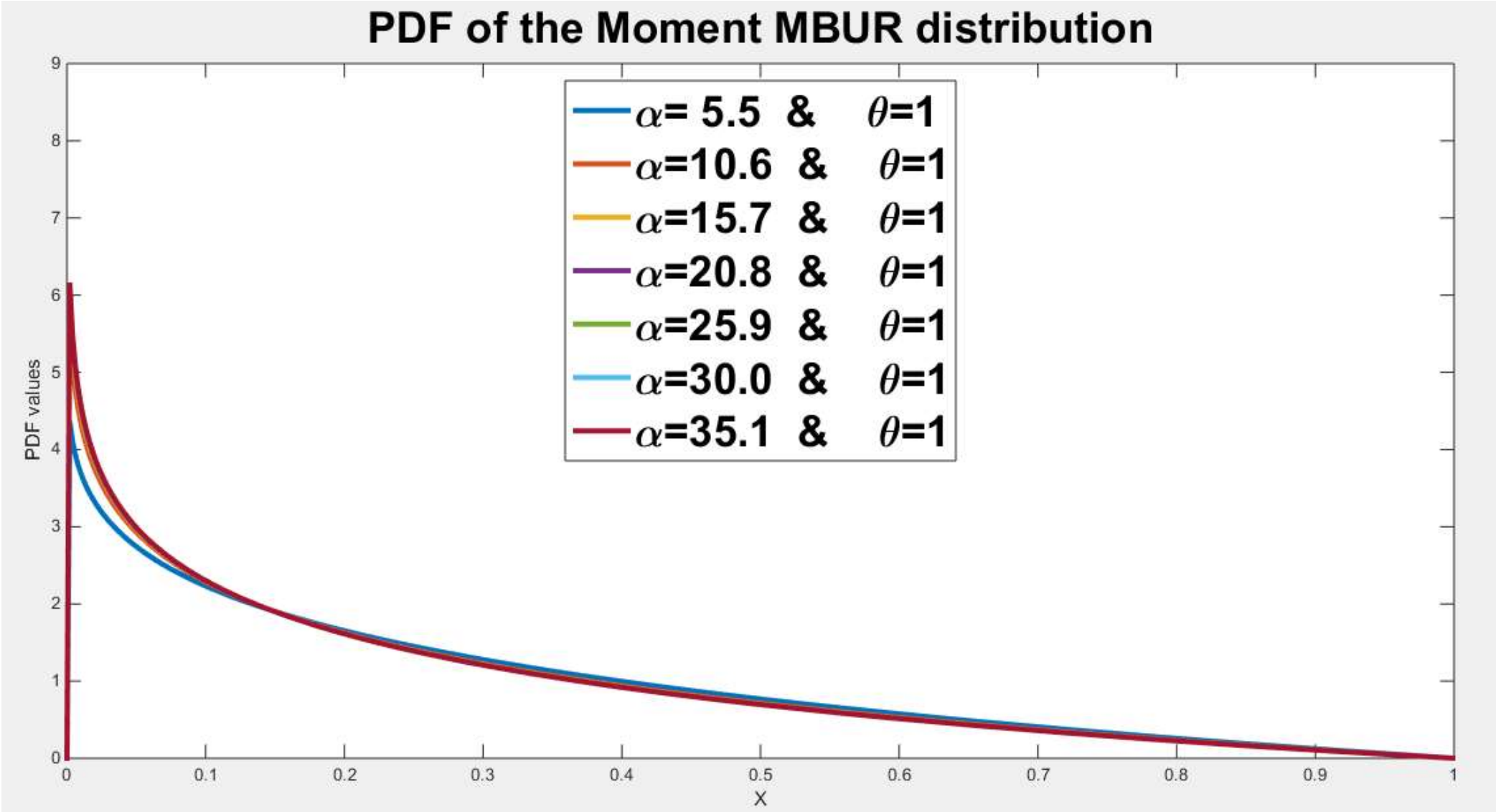

PDF of the Moment MBUR distribution
PDF values
X
α= 5.5 & θ=1
α=10.6 & θ=1
α=15.7 & θ=1
α=20.8 & θ=1
α=25.9 & θ=1
α=30.0 & θ=1
α=35.1 & θ=1

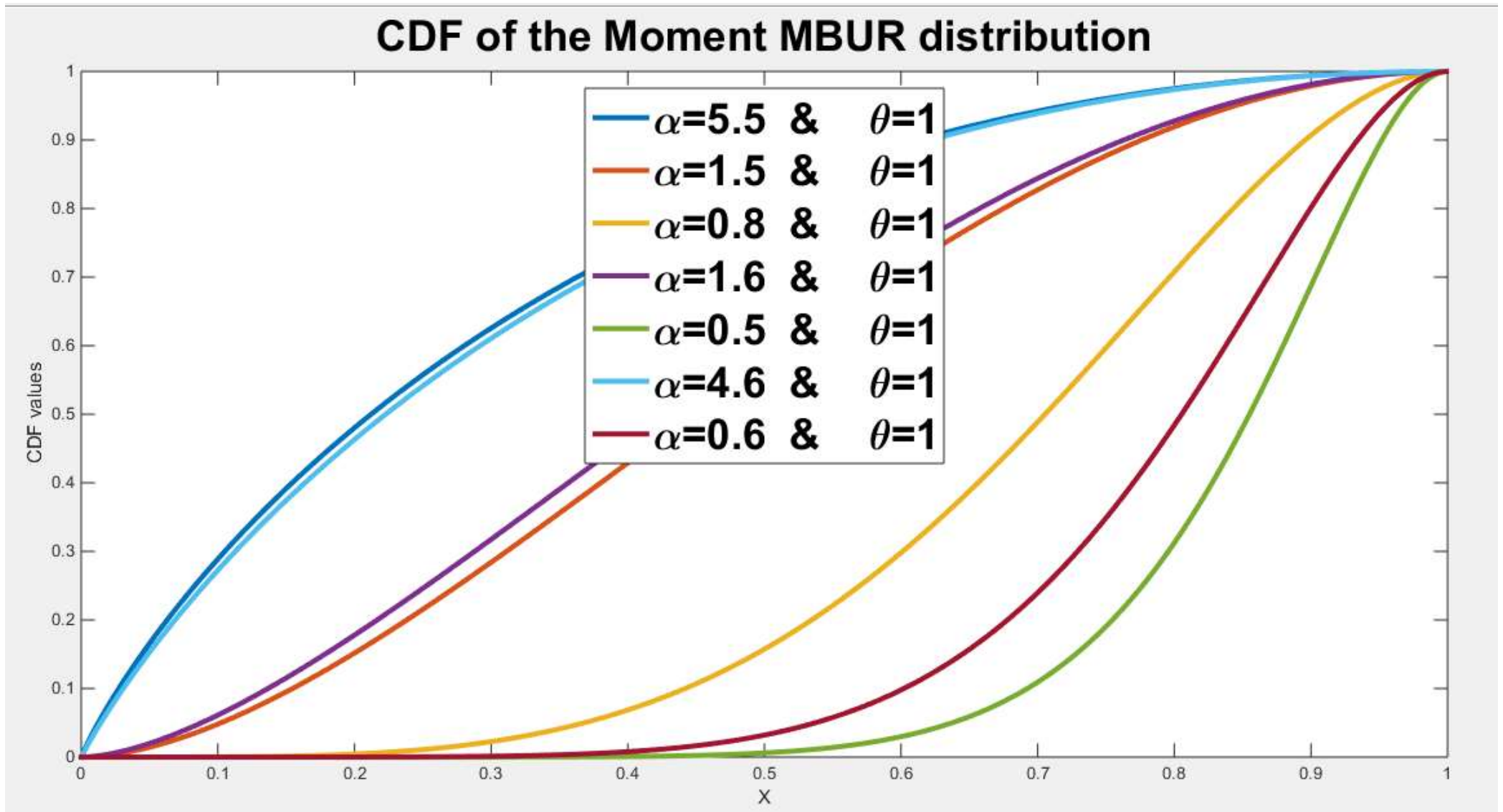

CDF of the Moment MBUR distribution
CDF values
X
α=5.5 & θ=1
α=1.5 & θ=1
α=0.8 & θ=1
α=1.6 & θ=1
α=0.5 & θ=1
α=4.6 & θ=1
α=0.6 & θ=1
0 0.1 0.2 0.3 0.4 0.5 0.6 0.7 0.8 0.9 1
0 0.1 0.2 0.3 0.4 0.5 0.6 0.7 0.8 0.9 1

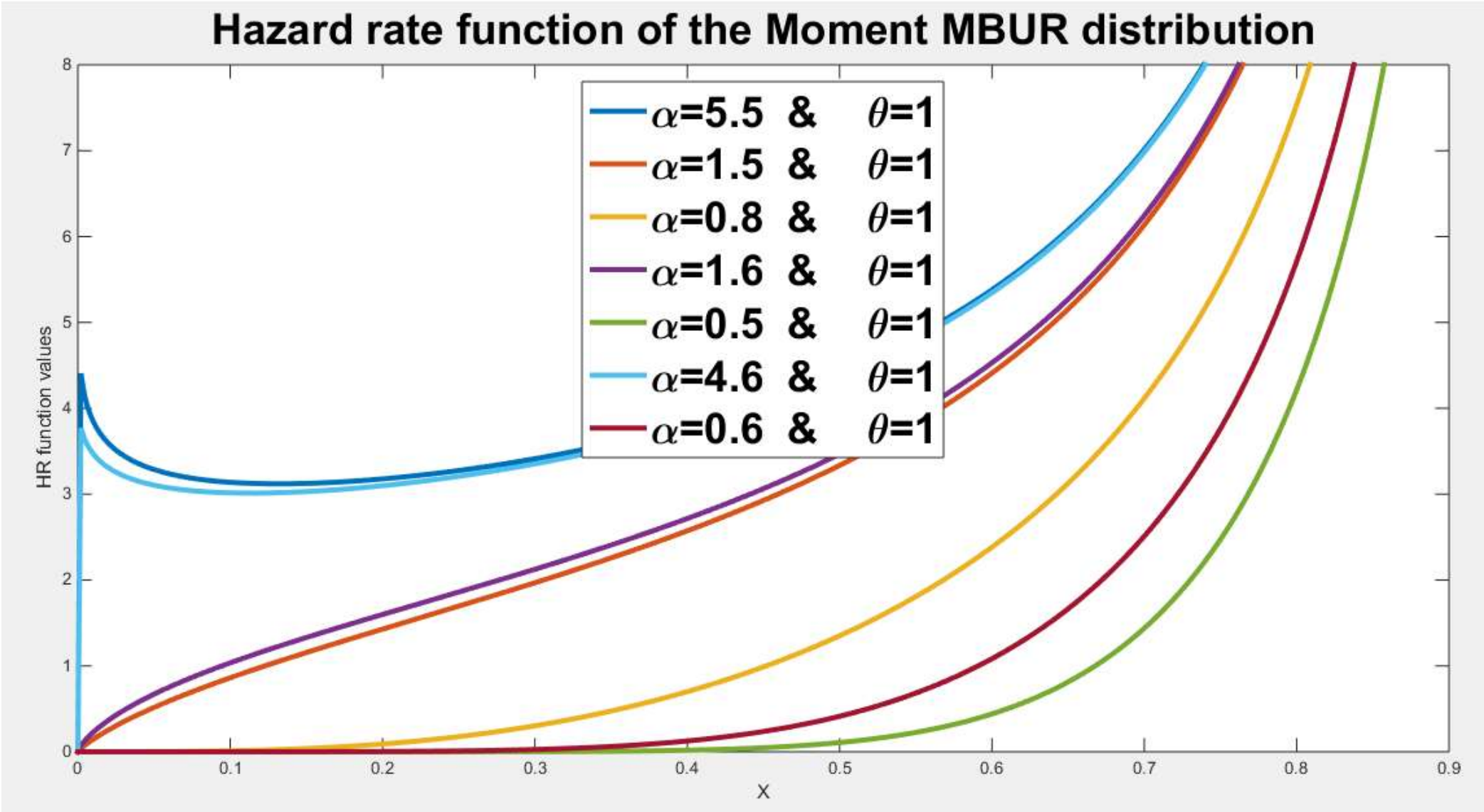

Hazard rate function of the Moment MBUR distribution
HR function values
X
α=5.5 & θ=1
α=1.5 & θ=1
α=0.8 & θ=1
α=1.6 & θ=1
α=0.5 & θ=1
α=4.6 & θ=1
α=0.6 & θ=1
0 1 2 3 4 5 6 7 8
0 0.1 0.2 0.3 0.4 0.5 0.6 0.7 0.8 0.9

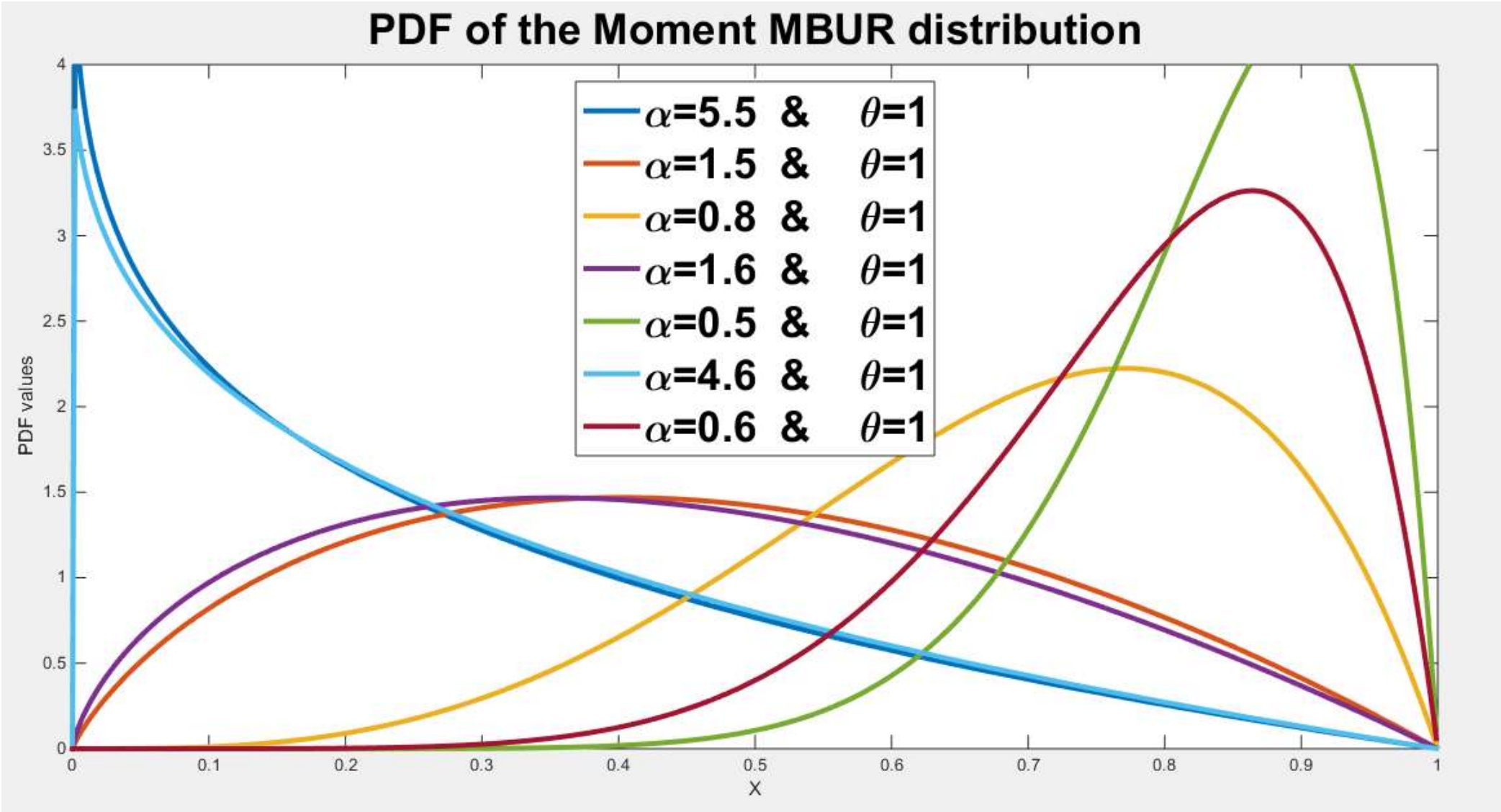

PDF of the Moment MBUR distribution
PDF values
X
α=5.5 & θ=1
α=1.5 & θ=1
α=0.8 & θ=1
α=1.6 & θ=1
α=0.5 & θ=1
α=4.6 & θ=1
α=0.6 & θ=1
0 0.5 1 1.5 2 2.5 3 3.5 4
0 0.1 0.2 0.3 0.4 0.5 0.6 0.7 0.8 0.9 1